\documentclass[aps,prx,reprint,superscriptaddress,nofootinbib,longbibliography]{revtex4-2}

\usepackage{amsmath,amssymb,bm}
\usepackage{graphicx}
\usepackage[hidelinks]{hyperref}
\usepackage{microtype}
\usepackage{cleveref}
\usepackage{comment}
\usepackage{booktabs}
\usepackage{multirow}
\usepackage{tikz}
\usepackage{algpseudocode}
\newcounter{algorithm}
\crefname{algorithm}{algorithm}{algorithms}
\Crefname{algorithm}{Algorithm}{Algorithms}
\usetikzlibrary{arrows.meta,calc,positioning}
\crefname{figure}{Fig.}{Figs.}
\Crefname{figure}{Figure}{Figures}

\crefname{equation}{Eq.}{Eqs.}
\Crefname{equation}{Equation}{Equations}
\crefname{table}{Table}{Tables}
\newcommand{\dd}{\mathrm{d}}

\renewcommand{\thesection}{\Roman{section}}

\begin{document}

\title{A Unified Dynamical Mean-Field Theory for Local Structures in Random Neural Networks}

\author{Nimrod Sherf}
\email[]{nsherf@andrew.cmu.edu}
\affiliation{Neuroscience Institute, Carnegie Mellon University, Pittsburgh, PA, USA}
\affiliation{Department of Mathematics, University of Houston, Houston, TX, USA}
\affiliation{Department of Physics, University of Houston, Houston, TX, USA}

\author{Kevin E. Bassler}
\email[]{bassler@uh.edu}
\affiliation{Department of Mathematics, University of Houston, Houston, TX, USA}
\affiliation{Department of Physics, University of Houston, Houston, TX, USA}
\affiliation{Texas Center for Superconductivity, University of Houston, Houston, TX, USA}

\author{Kre\v{s}imir Josi\'{c}}
\email[]{kresimir.josic@gmail.com}
\affiliation{Department of Mathematics, University of Houston, Houston, TX, USA}
\affiliation{Department of Biology and Biochemistry, University of Houston, Houston, TX, USA}
\affiliation{NSF-Simons National Institute for Theory and Mathematics in Biology, Chicago, IL, USA}

\author{Xaq Pitkow}
\email[]{xaq@cmu.edu}
\affiliation{Neuroscience Institute, Carnegie Mellon University, Pittsburgh, PA, USA}
\affiliation{Department of Machine Learning in the School of Computer Science, Carnegie Mellon University, Pittsburgh, PA, USA}
\affiliation{Department of Neuroscience, Baylor College of Medicine, Houston, TX, USA}
\affiliation{Departments of Electrical and Computer Engineering, and Computer Science, Rice University, Houston, TX, USA}
\affiliation{NSF AI Institute for Artificial and Natural Intelligence}

\begin{abstract}

Connectivity in the brain is far from random, showing organization from local motifs to interregional networks. Yet the dynamical consequences of local connectivity patterns remain difficult to predict. Here, we derive a unified dynamical mean-field theory for rate-based recurrent neural networks that describes how major families of local motifs shape collective dynamics. We identify the mechanisms by which each family acts in isolation and show how, when different families coexist, one can alter the dynamical effects of another. Cyclic motifs of arbitrary order feed past activity back to its source and can substantially vary the timescales of neuronal fluctuations compared to those in a network with independent connectivity weights. Acyclic transitive motifs correlate the inputs a neuron receives from the same source along direct and indirect paths, typically fine-tuning these timescales. Convergent motifs generate fluctuations in the population variance, while divergent motifs generate fluctuations in the population mean and correlate activity across neurons. These population fluctuations persist in the large-network limit and are realization-dependent, yielding non-self-averaging population statistics. Applying the framework to motif statistics from the larval zebrafish connectome, we predict distinct timescales of neuronal activity in models of the axial and oculomotor populations.
In both models, transitivity reduces the extent to which feedback from cyclic motifs prolongs correlations in neuronal activity. In the axial model, transitive motifs can shorten the correlation timescale by more
than half under conditions where the same motif strength slightly lengthens it in isolation. These findings show how the dynamical consequences of local motifs depend on their interactions and provide a systematic framework for relating measured connectivity statistics
to collective neural dynamics.

\end{abstract}

\maketitle

\section{Introduction}

A central challenge in theoretical neuroscience is to understand how connectivity shapes dynamics, and how those dynamics in turn constrain computation \cite{sompolinsky1988chaos,sommers1988spectrum,van1996chaos,rajan2006eigenvalue,rajan2010stimulus,zhao2011synchronization,kadmon2015transition,aljadeff2015transition,litwin2012slow,trousdale2012impact,hu2013motif,ocker2017statistics,rao2019dynamics,sherf2025chaos,clark2025connectivity,sherf2026complexity,dahmen2026strong}. This problem is difficult because biological neural networks are often large, heterogeneous, and exhibit structured connectivity across scales, from local connectivity motifs to long-range inter-areal pathways \cite{white1986structure,sporns2004motifs,song2005highly,bullmore2009complex,ko2011functional,levy2012spatial,yang2023cyclic,vishwanathan2024predicting,shan2025graph}. Despite major experimental and theoretical efforts, we still lack a general framework that maps this structural complexity onto network-level dynamics. 

This challenge is not unique to neuroscience. Diverse patterns of interactions shape the collective behavior of complex systems \cite{bassler1997three,larson2010numerical,demirel2014moment,roy2019numerical,castedo2025generalized,mezard2024spin,bairey2016high,battiston2020networks,bagherikalhor2024triadic}. 
However, many tractable theories address this problem by assuming uncorrelated
random couplings or by focusing on particular forms of structured
connectivity
\cite{sompolinsky1988chaos,mastrogiuseppe2018linking,marti2018correlations,landau2018coherent,roy2019numerical,berlemont2022glassy,shao2025impact,sherf2026complexity}.
In neural networks, accounting for local connectivity has helped
explain how motif statistics shape spike-train correlations and
the temporal responses of neuronal populations
\cite{trousdale2012impact,hu2013motif,hu2014local,recanatesi2019dimensionality,hu2018feedback,hu2022spectrum,nolte2020impact}. A key theoretical question is therefore how these diverse connectivity patterns can be understood individually and organized within a unified framework that also captures their mutual interactions when they coexist.



In neural circuits, recent experimental advances have made this question particularly timely. Studies of synaptic connectivity and connectomic reconstructions have revealed diverse, nonrandom local connectivity patterns, including reciprocal, convergent, divergent, transitive, and cyclic motifs \cite{song2005highly,dahmen2026strong,yang2023cyclic,lin2024network}. At the same time, physiological recordings reveal rich collective dynamics, including a broad range of intrinsic timescales across neurons and brain regions \cite{murray2014hierarchy,shi2025brain} and shared fluctuations in population activity \cite{cohen2011measuring,okun2015diverse}. Together, these advances make the relation between local structure and collective dynamics increasingly accessible experimentally.

Dynamical mean-field theory (DMFT) has emerged as one of the main analytical tools for studying nonlinear recurrent neural networks (RNNs) \cite{sompolinsky1988chaos,crisanti2018path,helias2020statistical,huang2021statistical,zou2024introduction,Marschall_2026}. In its classical form, DMFT reduces the dynamics of a large random network to the stochastic dynamics of a single representative neuron, with input statistics determined self-consistently. This provides a tractable description of macroscopic behavior and temporal statistics. Extensions beyond independent couplings have shown how reciprocal coupling
alters the timescales of chaotic activity~\cite{marti2018correlations}
and how low-rank structure shapes collective dynamics
\cite{mastrogiuseppe2018linking,landau2018coherent,landau2021macroscopic}.
More recent work has related the effective rank of connectivity to
the dimensionality of spontaneous activity~\cite{clark2025connectivity}
and shown how second-order synaptic motifs (patterns formed by two
synaptic connections) shape transitions between
dynamical regimes~\cite{yang2026nonlinear}.
However, it remains unclear how motifs of different orders and
topologies contribute to the single-neuron dynamics
and how their contributions interact when different motif families
coexist. 

\begin{figure*}[t]
\centering
\begin{tikzpicture}[
    x=1cm,y=1cm,
    >=Latex,
    font=\small,
    edge/.style={-Latex, semithick, black},
    panel/.style={
        draw=black!50,
        rounded corners=3.5pt,
        line width=0.75pt,
        fill=white
    },
    grouplabel/.style={font=\bfseries, fill=white, inner sep=2pt},
    sublabel/.style={font=\bfseries\small}
]

\colorlet{openclr}{blue!60!black}
\colorlet{opennodefill}{blue!10}
\colorlet{transclr}{green!45!black}
\colorlet{transnodefill}{green!10}
\colorlet{cycclr}{violet!65!black}
\colorlet{cycnodefill}{violet!10}

\tikzset{
    opennode/.style={
        circle, draw=openclr, fill=opennodefill,
        minimum size=7.5mm, inner sep=0pt
    },
    transnode/.style={
        circle, draw=transclr, fill=transnodefill,
        minimum size=7.5mm, inner sep=0pt
    },
    cycnode/.style={
        circle, draw=cycclr, fill=cycnodefill,
        minimum size=7.5mm, inner sep=0pt
    }
}


\draw[panel, draw=openclr] (0,0) rectangle (7.0,4.55);
\node[grouplabel, text=openclr] at (3.5,4.23)
    {Second-order open motifs};

\draw[densely dashed, gray!55] (3.5,0.55) -- (3.5,3.85);

\node[sublabel, text=openclr] at (1.75,3.55) {Convergent};
\node[sublabel, text=openclr] at (5.25,3.55) {Divergent};

\node[opennode] (cj) at (1.00,2.45) {$j$};
\node[opennode] (ck) at (2.50,2.45) {$k$};
\node[opennode] (ci) at (1.75,0.95) {$i$};

\draw[edge] (cj) -- (ci);
\draw[edge] (ck) -- (ci);

\node[opennode] (di) at (5.25,2.45) {$i$};
\node[opennode] (dj) at (4.45,0.95) {$j$};
\node[opennode] (dk) at (6.05,0.95) {$k$};

\draw[edge] (di) -- (dj);
\draw[edge] (di) -- (dk);

\draw[panel, draw=transclr] (7.5,0) rectangle (12.0,4.55);
\node[grouplabel, text=transclr, align=center] at (9.75,3.82)
    {Third-order transitive\\motif};

\node[transnode] (tk) at (8.45,2.15) {$k$};
\node[transnode] (tj) at (11.05,2.15) {$j$};
\node[transnode] (ti) at (9.75,0.90) {$i$};

\draw[edge] (tk) -- (tj);
\draw[edge] (tj) -- (ti);
\draw[edge] (tk) -- (ti);


\draw[panel, draw=cycclr] (0,-5.95) rectangle (12.0,-0.45);
\node[grouplabel, text=cycclr] at (6.0,-0.77) {Cyclic motifs};

\draw[densely dashed, gray!55] (4.0,-5.35) -- (4.0,-1.15);
\draw[densely dashed, gray!55] (8.0,-5.35) -- (8.0,-1.15);

\node[sublabel, text=cycclr, align=center] at (2.0,-1.55)
    {Reciprocal\\($\alpha=2$)};
\node[sublabel, text=cycclr, align=center] at (6.0,-1.55)
    {3-cycle\\($\alpha=3$)};
\node[sublabel, text=cycclr, align=center] at (10.0,-1.32)
    {\(\alpha\)-order cycle};

\node[cycnode] (ri) at (1.25,-3.55) {$i$};
\node[cycnode] (rj) at (2.75,-3.55) {$j$};

\draw[edge] (ri) to[out=35,in=145,looseness=1.05] (rj);
\draw[edge] (rj) to[out=-145,in=-35,looseness=1.05] (ri);

\node[cycnode] (u1) at (6.00,-2.55) {$i_1$};
\node[cycnode] (u2) at (5.10,-4.05) {$i_2$};
\node[cycnode] (u3) at (6.90,-4.05) {$i_3$};

\draw[edge] (u1) -- (u3);
\draw[edge] (u3) -- (u2);
\draw[edge] (u2) -- (u1);

\coordinate (aCenter) at (10.00,-3.65);

\node[cycnode] (a1) at ($(aCenter)+(90:1.35)$)
    {$i_1$};
\node[cycnode] (a2) at ($(aCenter)+(38.571429:1.35)$)
    {$i_2$};
\node[cycnode] (a3) at ($(aCenter)+(-12.857143:1.35)$)
    {$i_3$};
\node[cycnode] (a4) at ($(aCenter)+(-64.285714:1.35)$)
    {$i_4$};
\node[cycnode] (am) at ($(aCenter)+(-167.142857:1.35)$)
    {$i_{\alpha-1}$};
\node[cycnode] (aa) at ($(aCenter)+(141.428571:1.35)$)
    {$i_\alpha$};

\draw[edge] (a1) -- (a2);
\draw[edge] (a2) -- (a3);
\draw[edge] (a3) -- (a4);
\draw[edge] (am) -- (aa);
\draw[edge] (aa) -- (a1);

\coordinate (aGapBefore) at ($(aCenter)+(-100:1.35)$);
\coordinate (aGapAfter)  at ($(aCenter)+(-132:1.35)$);

\draw[edge,-{Latex[flex=.5]}]
    (a4) to[out=-154.285714,in=-10] (aGapBefore);

\draw[edge] (aGapAfter)
    arc[start angle=-132,end angle=-150.9,radius=1.35cm];

\node[text=cycclr,inner sep=0pt]
    at ($(aCenter)+(-109:1.35)$) {$\cdot$};
\node[text=cycclr,inner sep=0pt]
    at ($(aCenter)+(-116:1.35)$) {$\cdot$};
\node[text=cycclr,inner sep=0pt]
    at ($(aCenter)+(-123:1.35)$) {$\cdot$};

\end{tikzpicture}

\caption{
Schematic illustration of the local motif families considered in this work.
Top row: second-order open motifs (convergent and divergent) and the third-order transitive motif.
Bottom row: the cyclic family, shown for the reciprocal case (\(\alpha=2\)), the 3-cycle (\(\alpha=3\)), and a generic \(\alpha\)-order cycle.
These motif families form the structural building blocks of the unified DMFT developed in the main text.
}
\label{fig:motif_families}
\end{figure*}
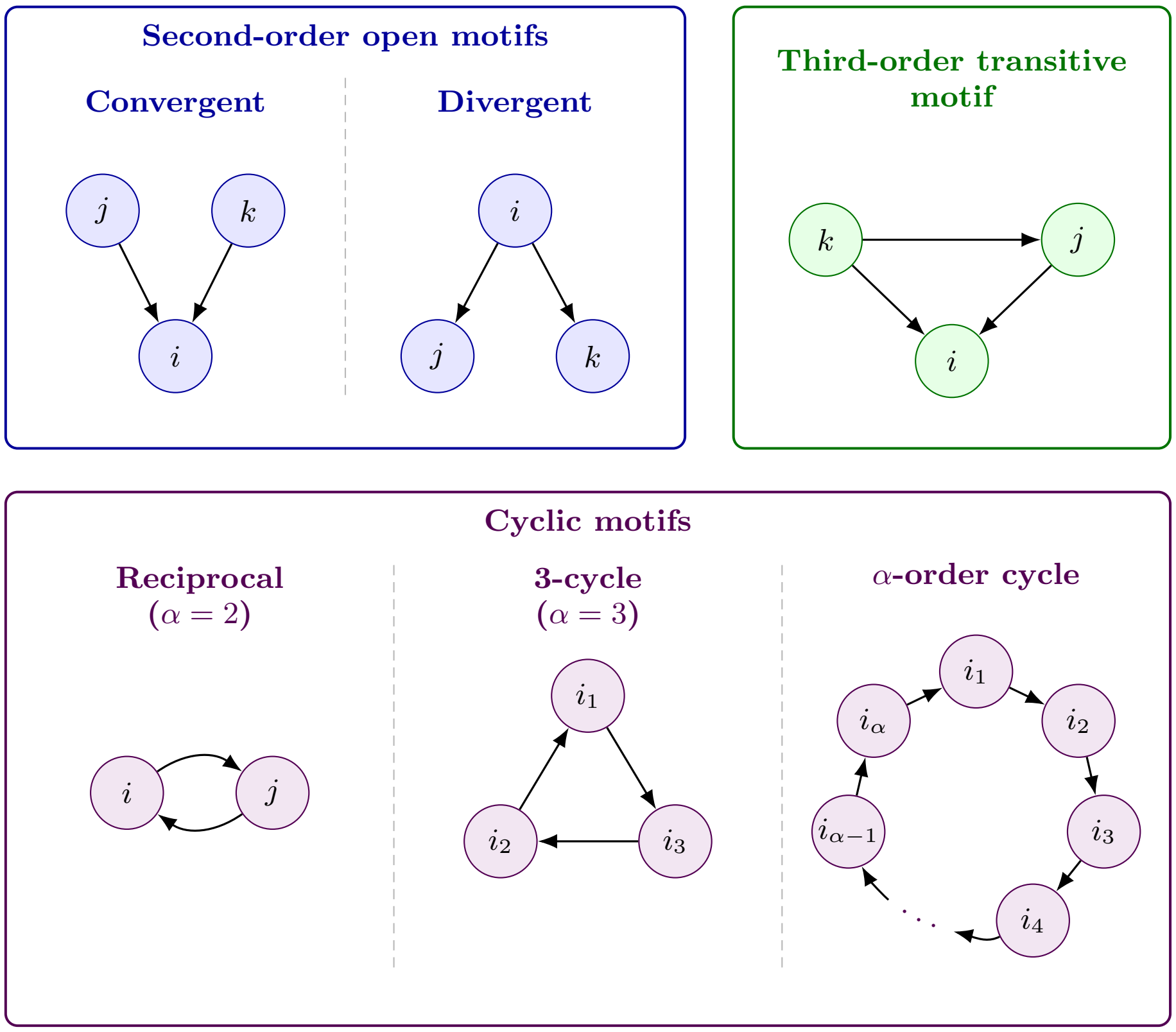

Here, we derive a unified DMFT in the large-$N$ limit for dense
recurrent neural networks with local connectivity structure
described by motifs. The resulting self-consistent equations form
the DMFT closure and show how each motif family shapes the dynamics
in isolation and how its effects change when other families are
present. We use this theory primarily to study the dynamics in the stationary chaotic
regime. We consider
second-order open motifs (convergent and divergent), the third-order
transitive motif, in which a source neuron connects to a target both
directly and through an intermediate neuron, and cyclic motifs of
arbitrary order $\alpha$ (\cref{fig:motif_families}). Our theory
recovers the known result for reciprocal connectivity (the second-order
cycle) and yields new expressions for how the remaining motifs enter
the effective single-neuron dynamics. The derivation is organized in
terms of joint connectivity cumulants, providing a systematic route
to incorporate additional local motifs (see Sec.~\ref{sec:derivation}
of the Supplemental Material).
Further, we find that connectivity ensembles with the same motif statistics,
defined by the joint cumulants that survive at large $N$, share the
same large-$N$ dynamics even when their microscopic weight distributions
differ. This provides a form of \emph{universality}
(see Sec.~\ref{sec:discussion}).


\usepgfmodule{bending}

Our theory reveals that cyclic motifs generate feedback from the neuron’s own history through memory kernels, which specify how its past activity contributes to the present input. Third-order transitive motifs instead reshape temporal input correlations by linking fluctuations arriving directly with those propagated through intermediate neurons, allowing past network activity to shape present input statistics. This produces a motif-dependent form of \emph{stochastic memory}. Open motifs generate collective fluctuations that do not vanish as $N\to\infty$: convergent structure produces fluctuations in the variance of activity across neurons, whereas divergent structure produces fluctuations in their mean activity. In the divergent case, these fluctuations are accompanied by nonvanishing average cross-correlations between neurons. These mechanisms provide a dynamical classification of local connectivity motifs.

In what follows, we first present the unified DMFT closure
(Sec.~\ref{subsec:unified_theory}). We then use it to identify the mechanisms by which open, transitive,
and cyclic motifs shape network activity and to study how each motif
family, in isolation, affects population dynamics
(Secs.~\ref{subsec:open_motifs}--\ref{subsec:cyclic}).
To connect these dynamical mechanisms with measured circuit structure,
we apply our theory to motif statistics from the larval zebrafish
brainstem connectome (Sec.~\ref{subsec:connectome}). In the resulting models, coexisting motifs have
nonadditive effects on correlation timescales and the distribution of
spectral power. In particular, cyclic structure can amplify or even
reverse the effects of transitivity observed in isolation. These findings highlight the importance of a unified theory that accounts for motif interactions when predicting dynamics from connectivity.


\section{Results}
\subsection{Model and unified theory}
\label{subsec:unified_theory}

We consider the rate model of a recurrent network with $N$ neurons,
\begin{equation}
\left(\partial_t+1\right)x_i(t)
=
\sum_{j=1}^{N}W_{ij}\phi\!\left(x_j(t)\right),
\label{eq:model_full}
\end{equation}
where the coupling $W_{ij}$ is the weight of the synaptic connection from neuron $j$ to neuron $i$ (with $W_{ii}=0$), and satisfies
\begin{equation}
\left\langle W_{ij}\right\rangle_W=0,
\qquad
\left\langle W_{ij}^{2}\right\rangle_W=\frac{g^2}{N},
\quad (i\ne j).
\label{eq:weight_statistics}
\end{equation}
Here, $g$ is the coupling gain and $\langle\cdot\rangle_W$ denotes
the ensemble average over the distribution of $W$. Our derivation does not require specifying the functional form of the nonlinearity $\phi$;
for the stationary regimes studied here, we consider smooth, bounded,
odd transfer functions (see Sec.~\ref{sec:supp_collective_histories} of the Supplemental Material) and use $\phi(x)=\tanh x$
in the numerical simulations. 
For the finite-network simulation methods and realization selection
criteria, see Sec.~\ref{sec:supp_finite_simulations} of the
Supplemental Material.
The main notation and parameter definitions used throughout this paper are summarized in
Table~\ref{tab:supp_notation} of the Supplemental Material.

We represent local connectivity motifs through correlations among the synaptic weights forming the directed patterns shown in \cref{fig:motif_families}. Here, we focus on convergent, divergent, transitive, and cyclic
motifs, allowing several of these families to coexist in the
same connectivity ensemble. For mutually distinct $i,j,k$ and mutually distinct $i_1,\ldots,i_\alpha$, we define the motif strengths by
\begin{equation}
\begin{aligned}
\left\langle W_{ij}W_{ik}\right\rangle_W
&=\frac{g^2}{N}\rho_{\mathrm{conv}},
\\
\left\langle W_{ji}W_{ki}\right\rangle_W
&=\frac{g^2}{N}\rho_{\mathrm{div}},
\\
\left\langle W_{ij}W_{jk}W_{ik}\right\rangle_W
&=\frac{g^3}{N^2}\rho_{\triangle},
\\
\left\langle
\prod_{\ell=1}^{\alpha}W_{i_\ell i_{\ell+1}}
\right\rangle_W
&=\frac{g^\alpha}{N^{\alpha-1}}
\rho_{(\alpha,\circ)},
\qquad \alpha\geq2,
\end{aligned}
\label{eq:motif_moments_unified}
\end{equation}
where $i_{\alpha+1}=i_1$. The dimensionless parameters
$\rho_{\mathrm{conv}}$, $\rho_{\mathrm{div}}$, and $\rho_{\triangle}$
denote the convergent, divergent,
and transitive motif strengths, while $\rho_{(\alpha,\circ)}$ denotes the strength of cyclic motifs of order $\alpha$.
The cyclic family includes reciprocal connections ($\alpha=2$)
and three-neuron cycles ($\alpha=3$).
In our numerical study of the stationary chaotic regime, we focus
primarily on weak motif strengths. Open-motif strengths must be nonnegative
in the large-$N$ limit. The constraints on motif strengths are
discussed in Secs.~\ref{subsec:open_motifs} and~\ref{subsec:transitive}
and in Sec.~\ref{sec:supp_finite_ensembles} of the Supplemental
Material.



The central theoretical result of this paper is the unified DMFT
closure, described by an effective equation for a representative
neuron's activity $x_U(t)$ (see Sec.~\ref{sec:derivation} of the Supplemental Material for the derivation).
The dynamics are driven by a private Gaussian input $\eta(t)$ whose
temporal covariance depends on transitive motifs, a collective input
$\mathcal I^{\mathrm{open}}_U(t)$ generated by open motifs, and a
feedback term with memory kernel $M(t,s)$ generated by cyclic motifs.
This kernel weights the contribution of the neuron's earlier output
$\phi(x_U(s))$ to its input at time $t$. The neuronal activity then obeys
\begin{equation}
\begin{aligned}
\left(\partial_t+1\right)x_U(t)
&=\eta(t)+\mathcal I^{\mathrm{open}}_U(t)\\
&+\int_0^t\dd s\,M(t,s)\phi\!\left(x_U(s)\right).
\end{aligned}
\label{eq:effective_process}
\end{equation}

The open-motif input is
\begin{equation}
\begin{aligned}
\mathcal I^{\mathrm{open}}_U(t)
&=AUY(t)+BS(t),\\
A&=g\sqrt{\rho_{\mathrm{conv}}},
\qquad B=g\sqrt{\rho_{\mathrm{div}}}.
\end{aligned}
\label{eq:open_input}
\end{equation}
Here $Y(t)$ and $S(t)$ are \emph{collective fields} generated by
the population activity through convergent and divergent motifs,
respectively. Neuronal outputs contribute with equal weight to the convergent
field $Y(t)$. Each neuron receives this shared field weighted by $AU$, where the quenched coefficient
$U\sim\mathcal N(0,1)$ is drawn once per neuron. The divergent
field $S(t)$ is a normalized sum of neuronal outputs weighted by
each source neuron's fixed outgoing coefficient. The resulting
input $BS(t)$ is identical for all neurons.

Divergent motifs can generate $O(1)$ fluctuations in the instantaneous
population-mean output. When both open motif families are present,
these fluctuations feed back through the convergent motifs and can
produce an input that grows with network size under the scaling in
\cref{eq:motif_moments_unified}. We therefore retain at most one open
motif family per population to keep the collective input of order one
as $N\to\infty$ (see Sec.~\ref{sec:supp_open_scaling} of the
Supplemental Material).

For either family, the collective field is generated by the same
population that it drives. To express this self-consistency,
consider a fixed network and initial state, and drive the neurons
with a trial time course of $Y$ or $S$. At each time step, we can
compute the collective output from the neuronal states reached in
response to earlier values of the trial field. The trial history
is self-consistent if this output reproduces the trial field at
every step. The resulting history can differ across realizations
even as $N\to\infty$, so the closure also determines its probability
law (see Sec.~\ref{sec:supp_collective_histories} of the
Supplemental Material).

The averages below are taken at fixed collective history, so the
output correlation $C(t,t')$ can differ across realizations through
its dependence on the history of $Y$ or $S$.
The private input $\eta(t)$ is a centered Gaussian field,
independent of $U$ and the initial state $x_U(0)=x^0$ drawn
from $p_0$. Its mean and covariance satisfy
\begin{equation}
\left\langle\eta(t)\right\rangle_\eta=0,
\qquad
\left\langle\eta(t)\eta(t')\right\rangle_\eta=Q(t,t'),
\label{eq:private_field_statistics}
\end{equation}
where
\begin{equation}
Q(t,t')
=g^2\left(1-\rho_{\mathrm{conv}}-\rho_{\mathrm{div}}\right)
C(t,t')+T(t,t').
\label{eq:private_field_covariance}
\end{equation}
Here $T(t,t')$ is the transitive contribution to the input
covariance, defined below. The output mean $m(t)$ and the
two-time output correlation $C(t,t')$ are
\begin{equation}
\begin{aligned}
m(t)
&=\left\langle
\phi\!\left(x_U(t)\right)
\right\rangle_{U,x^0,\eta},\\
C(t,t')
&=\left\langle
\phi\!\left(x_U(t)\right)\phi\!\left(x_U(t')\right)
\right\rangle_{U,x^0,\eta}.
\end{aligned}
\label{eq:output_statistics}
\end{equation}
The average $\langle\cdot\rangle_\eta$ is over realizations of the
private Gaussian input, while $\langle\cdot\rangle_{U,x^0,\eta}$
also averages over the coefficient $U$ and initial states
$x^0\sim p_0$. Self-consistency requires the correlation generated
by the neuronal outputs in \cref{eq:output_statistics} to reproduce
the $C(t,t')$ entering the input covariance in
\cref{eq:private_field_covariance}.

\begin{table*}[t]
\centering
\caption{
Summary of the motif families and their contributions to the
unified DMFT. Here $C$ and $R$ are the output correlation and
response at specified collective input, and $Y$ and $S$ are
the collective fields generated by convergent and divergent
structure, respectively. The connectivity statistics follow
\cref{eq:motif_moments_unified}. We write
$RC\equiv(RC)(t,t')=\int_0^t\dd s\,R(t,s)C(s,t')$;
the transpose, $(RC)^{\mathsf T}$, exchanges the two time arguments.
$R^{\star n}$ denotes the $n$-fold causal convolution of $R$.
Reciprocity is the $\alpha=2$ member of the cyclic family.
}
\label{tab:motif_summary_compact}
\scriptsize
\renewcommand{\arraystretch}{1.2}
\setlength{\tabcolsep}{3pt}
\resizebox{\textwidth}{!}{%
\begin{tabular}{p{2.3cm} p{4.0cm} p{4.6cm} p{4.4cm}}
\toprule
\textbf{Motif} &
\textbf{Connectivity statistic} &
\textbf{DMFT contribution} &
\textbf{Impact on dynamics} \\
\midrule

\begin{tabular}{@{}c@{}}
\begin{tikzpicture}[
    scale=0.55,
    baseline=(current bounding box.center)
]
\node[circle, draw, inner sep=1pt]
    (j) at (-0.5,0.4) {\(\scriptstyle j\)};
\node[circle, draw, inner sep=1pt]
    (k) at (0.5,0.4) {\(\scriptstyle k\)};
\node[circle, draw, inner sep=1pt]
    (i) at (0,-0.45) {\(\scriptstyle i\)};
\draw[->] (j) -- (i);
\draw[->] (k) -- (i);
\end{tikzpicture}\\[2mm]
Convergent
\end{tabular}
&
\(
\langle W_{ij}W_{ik}\rangle_W
=
\frac{g^2}{N}\rho_{\rm conv}
\)
&
\(
g\sqrt{\rho_{\rm conv}}\,U\,Y(t)
\)
&
Fluctuations in population variance. \\
\midrule

\begin{tabular}{@{}c@{}}
\begin{tikzpicture}[
    scale=0.55,
    baseline=(current bounding box.center)
]
\node[circle, draw, inner sep=1pt]
    (i) at (0,0.5) {\(\scriptstyle i\)};
\node[circle, draw, inner sep=1pt]
    (j) at (-0.5,-0.4) {\(\scriptstyle j\)};
\node[circle, draw, inner sep=1pt]
    (k) at (0.5,-0.4) {\(\scriptstyle k\)};
\draw[->] (i) -- (j);
\draw[->] (i) -- (k);
\end{tikzpicture}\\[2mm]
Divergent
\end{tabular}
&
\(
\langle W_{ji}W_{ki}\rangle_W
=
\frac{g^2}{N}\rho_{\rm div}
\)
&
\(
g\sqrt{\rho_{\rm div}}\,S(t)
\)
&
Fluctuations in population mean and correlations between neurons. \\
\midrule

\begin{tabular}{@{}c@{}}
\begin{tikzpicture}[
    scale=0.55,
    baseline=(current bounding box.center)
]
\node[circle, draw, inner sep=1pt]
    (k) at (-0.55,0.45) {\(\scriptstyle k\)};
\node[circle, draw, inner sep=1pt]
    (j) at (0.55,0.45) {\(\scriptstyle j\)};
\node[circle, draw, inner sep=1pt]
    (i) at (0,-0.45) {\(\scriptstyle i\)};
\draw[->] (k) -- (j);
\draw[->] (j) -- (i);
\draw[->] (k) -- (i);
\end{tikzpicture}\\[2mm]
Transitive
\end{tabular}
&
\(
\begin{gathered}
\langle W_{ij}W_{jk}W_{ik}\rangle_W\\
=\frac{g^3}{N^2}\rho_\triangle
\end{gathered}
\)
&
\(
T=g^3\rho_\triangle
\big[RC+(RC)^{\mathsf T}\big]
\)
&
Stochastic memory: reshapes temporal input covariance. \\
\midrule

\begin{tabular}{@{}c@{}}
\begin{tikzpicture}[
    scale=0.55,
    baseline=(current bounding box.center)
]
\node[circle, draw, inner sep=1pt]
    (1) at (90:0.65) {\(\scriptstyle 1\)};
\node[circle, draw, inner sep=1pt]
    (2) at (210:0.65) {\(\scriptstyle 2\)};
\node[circle, draw, inner sep=1pt]
    (3) at (330:0.65) {\(\scriptstyle 3\)};
\draw[->] (2) -- (1);
\draw[->] (3) -- (2);
\draw[->] (1) -- (3);
\end{tikzpicture}\\[2mm]
Cyclic
\end{tabular}
&
\(
\begin{gathered}
\langle W_{i_1i_2}\cdots W_{i_\alpha i_1}\rangle_W\\
=\frac{g^\alpha}{N^{\alpha-1}}\rho_{(\alpha,\circ)}
\end{gathered}
\)
&
\(
M_{\alpha}
=g^\alpha\rho_{(\alpha,\circ)}
R^{\star(\alpha-1)}
\)
&
Deterministic memory: feeds a neuron's past activity
back into its input. \\
\bottomrule
\end{tabular}%
}
\end{table*}

To determine the memory kernel $M$ and the transitive contribution
$T$ to the input covariance, we need the response of the mean
neuronal output to a weak input. Changes in the outputs of
intermediate neurons feed back to the source along a cycle or
contribute to the target's input along the indirect path of a
transitive motif. We therefore add a perturbation $h(t)$ to
the representative neuron in Eq.~\eqref{eq:effective_process}, holding the collective input and kernels $Q,M$ fixed. The response is therefore 
\begin{equation}
R(t,s)=
\left.
\frac{\delta
m(t)}
{\delta h(s)}
\right|_{h=0}.
\label{eq:response_definitionsR}
\end{equation}
It measures how an infinitesimal input at time $s$ changes the
mean output at time $t$ and vanishes for $t<s$.

\begin{figure}[!t]
\centering
\includegraphics[width=\columnwidth]{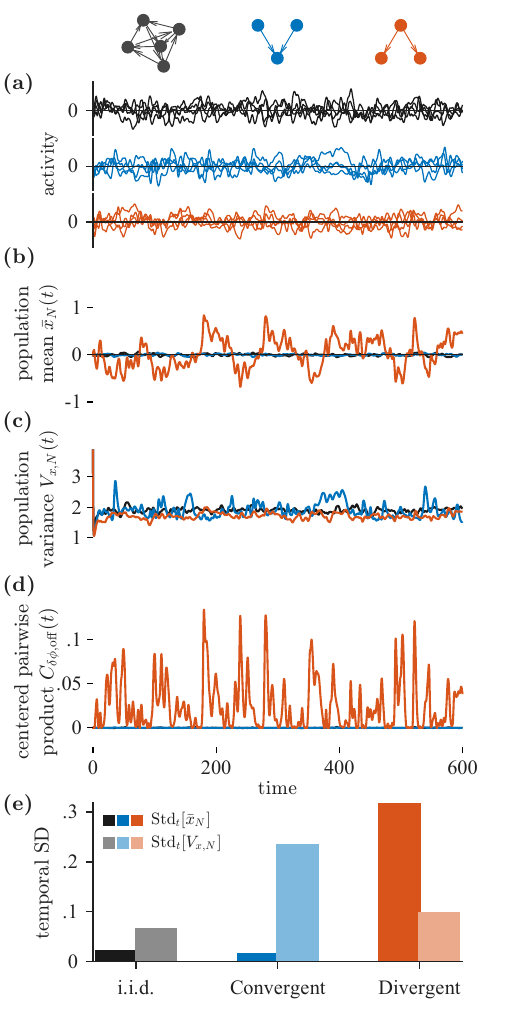}
\caption{
Activity and finite-size collective fluctuations for i.i.d.\ (black),
convergent (blue, $\rho_{\mathrm{conv}}=0.1$), and divergent
(orange, $\rho_{\mathrm{div}}=0.1$) networks, as depicted by top schematics.
(a) Four representative solutions of the corresponding system given by \cref{eq:model_full} are shown from top to bottom.
(b--d) Time series of the population mean $\bar{x}_N(t)$ (b),
the population variance $V_{x,N}(t)$ (c), and the centered pairwise product $C_{\delta\phi,\mathrm{off}}(t)$ (d).
(e) Amplitude of fluctuations measured as the temporal standard deviations $\mathrm{Std}_t[\bar{x}_N]$
(dark color) and $\mathrm{Std}_t[V_{x,N}]$ (light color), for the data shown in (b) and (c).
In all panels $N=3200$ and $g=2$.
}
\label{fig:fig2}
\end{figure}

We now use this response to specify the cyclic and transitive
contributions to the closure. For cyclic motifs, the memory kernel is
\begin{equation}
\begin{aligned}
M(t,s)
&=\sum_{\alpha\ge2}M_{\alpha}(t,s),\\
M_{\alpha}(t,s)
&=g^\alpha\rho_{(\alpha,\circ)}
R^{\star(\alpha-1)}(t,s).
\end{aligned}
\label{eq:cyclic_memory_kernel}
\end{equation}
For two causal response kernels $K$ and $L$, the two-time convolution
$\star$ combines successive responses through an intermediate time $r$:
\begin{equation}
(K\star L)(t,s)
=\int_s^t\dd r\,K(t,r)L(r,s).
\label{eq:causal_kernel_product}
\end{equation}
Here $R^{\star n}$ denotes the $n$-fold convolution of $R$,
with $R^{\star1}=R$. An $\alpha$-cycle returns activity to its
source through $\alpha-1$ other neurons, giving $\alpha-1$
response factors, $R$, and $\alpha-2$ integrations over intermediate
times. In particular,
\begin{equation}
\begin{aligned}
M_{2}(t,s)
&=g^2\rho_{(2,\circ)}R(t,s),\\
M_{3}(t,s)
&=g^3\rho_{(3,\circ)}
\int_s^t\dd r\,R(t,r)R(r,s).
\end{aligned}
\label{eq:cyclic_memory_examples}
\end{equation}
For $\alpha=2$, we recover the known memory kernel for reciprocal
connections~\cite{marti2018correlations,zou2024introduction}.

The transitive motif contributes to the input covariance in
Eq.~\eqref{eq:private_field_covariance} through
\begin{equation}
\begin{aligned}
T(t,t')
=g^3\rho_\triangle\Bigg[
&\int_0^t\dd s\,R(t,s)C(s,t')\\
&+\int_0^{t'}\dd s\,R(t',s)C(t,s)
\Bigg].
\end{aligned}
\label{eq:transitive_covariance}
\end{equation}
Each term correlates input arriving directly with input propagated
through an intermediate neuron. The two terms exchange the roles
of $t$ and $t'$, ensuring the symmetry of the covariance.

Thus, open motifs contribute to the dynamics through the collective input
$\mathcal I^{\mathrm{open}}$, cyclic motifs through the memory
kernel $M$, and the transitive motif through the covariance
correction $T$. The neuronal correlations and response are
determined self-consistently by all motifs present, so varying
one motif strength can also alter the effects of others.
The terms contributed by the motifs to the unified closure and their main dynamical effects are
summarized in \cref{tab:motif_summary_compact}.




\begin{figure}[!t]
\centering
\includegraphics[width=\columnwidth]{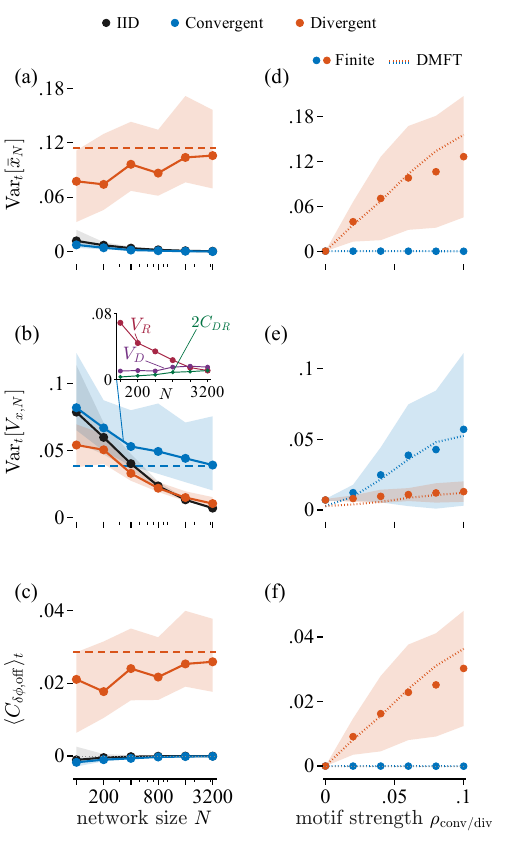}
\vspace{-10mm}
\caption{
Collective observables for networks with convergent and divergent motifs,
with colors indicating connectivity structure.
(a--c) Across-realization medians of the temporal variance of the population
mean, $\operatorname{Var}_t[\bar{x}_N]$, the temporal variance of the population
variance, $\operatorname{Var}_t[V_{x,N}]$, and the time-averaged off-diagonal
output covariance, $\langle C_{\delta\phi,\mathrm{off}}\rangle_t$, respectively,
as functions of network size $N$ at motif strength $\rho=0.1$, with i.i.d.\
connectivity shown for comparison. Shaded regions show interquartile ranges.
The orange dashed lines in (a,c) and the blue dashed line in (b) show the
corresponding divergent and convergent DMFT medians at $\rho=0.1$. For finite convergent networks, the inset in (b) shows the medians of the temporal variances of the field term ($V_D$) and the remainder ($V_R$), and of twice their temporal
covariance ($2C_{DR}$).
(d--f) The same observables as functions of motif strength $\rho$ at $N=3200$.
Filled circles and dotted curves show finite-network and DMFT means,
respectively; shaded regions show the across-realization standard deviation
of the finite-network results. The covariance is temporally centered for
each neuron and is not normalized to a correlation coefficient.
In all panels, $g=2$.
}
\label{fig:fig4}
\end{figure}

\begin{figure}[t]
    \centering
    \includegraphics[width=\columnwidth]
    {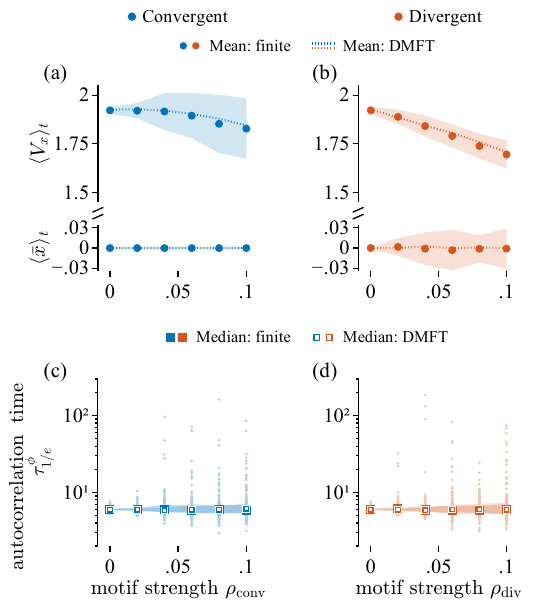}
   \caption{
Population statistics and correlation times for networks with open
motifs at $g=2$, with $N=3200$ for the finite networks.
(a,b) Time-averaged population mean, $\langle\bar{x}\rangle_t$,
and population variance, $\langle V_x\rangle_t$, for convergent
(blue) and divergent (orange) motifs, respectively, as functions
of motif strength $\rho$. Filled circles and dotted curves show
finite-network and DMFT means, respectively. Shading indicates
one standard deviation across finite-network realizations.
The broken vertical axes separate the near-zero population mean
from the $O(1)$ population variance.
(c,d) Corresponding output autocorrelation times $\tau_{1/e}^{\phi}$
on a logarithmic scale. Each dot shows the timescale of one finite-network
realization, averaged over its accepted initial conditions
(see Sec.~\ref{sec:supp_finite_simulations} of the Supplemental Material). Filled and open squares show
the finite-network and DMFT medians, respectively, and the shaded
bands show their interquartile ranges across realizations.
}
    \label{fig:open_motif_meanvar}
\end{figure}


\subsection{Second-order open motifs: convergent and divergent structure}
\label{subsec:open_motifs}
Here, we study how collective fluctuations arise from second-order
open motifs, whose strengths are defined in
\cref{eq:motif_moments_unified}. We use DMFT to predict the
resulting population statistics.
Convergent structure
correlates weights entering the same neuron, whereas divergent
structure correlates weights leaving the same neuron.
Covariance positivity requires these motif strengths to be
nonnegative in the large-$N$ limit (see Sec.~\ref{sec:derivation} of the Supplemental Material).
To study each family separately, we set all other motif strengths
to zero. Our numerical comparisons focus on
stationary chaotic dynamics with near-zero temporal means
of the population activity
(see Sec.~\ref{sec:supp_finite_simulations} of the Supplemental
Material).

\Cref{fig:fig2}(a) shows representative neuronal activity traces
obtained by numerically solving \cref{eq:model_full} for finite
networks with independent, convergent, and divergent connectivity.
Although the individual traces appear qualitatively similar in
these examples, population statistics reveal distinct collective
fluctuations [\cref{fig:fig2}(b--e)].
To quantify these fluctuations, we define the instantaneous population mean
$\bar{x}_N(t)=N^{-1}\sum_i x_i(t)$
and variance
$V_{x,N}(t)=N^{-1}\sum_i[x_i(t)-\bar{x}_N(t)]^2$.
The divergent network produces pronounced fluctuations in the
population mean, while the mean remains close to zero in
the independent and convergent networks
[\cref{fig:fig2}(b)]. Convergent structure instead produces
pronounced fluctuations in the population variance, reflecting
changes in the spread of activity across neurons
[\cref{fig:fig2}(c)].

These differences also appear in the average centered product
of outputs from distinct neuron pairs,
$C_{\delta\phi,\mathrm{off}}(t)
=[N(N-1)]^{-1}\sum_{i\ne j}\delta\phi_i(t)\delta\phi_j(t)$,
where
$\delta\phi_i(t)=\phi(x_i(t))-\langle\phi(x_i)\rangle_t$
denotes the deviation of each neuron's output from its own
temporal mean. This pairwise average satisfies
\begin{equation}
C_{\delta\phi,\mathrm{off}}(t)
=
\delta\bar\phi_N(t)^2+O(N^{-1}),
\label{eq:div_mean_cross_covariance}
\end{equation}
where $\bar\phi_N(t)=N^{-1}\sum_i\phi(x_i(t))$ and
$\delta\bar\phi_N(t)=\bar\phi_N(t)-\langle\bar\phi_N\rangle_t$.
Thus, at large $N$, the pairwise average tracks the squared
fluctuations of the population-mean output. It remains close
to zero in the independent and convergent examples, but
fluctuates strongly in the divergent network
[\cref{fig:fig2}(d)].
 \Cref{fig:fig2}(e) quantifies the amplitudes of the population
fluctuations through the temporal standard deviations of
$\bar x_N$ and $V_{x,N}$, summarizing the differences visible
in \cref{fig:fig2}(b--c).

The dependence on network size distinguishes these effects
from ordinary finite-size fluctuations.
\Cref{fig:fig4}(a--c) shows across-realization medians and
interquartile ranges for networks exhibiting stationary
chaotic dynamics.
As $N$ increases, the temporal variance of the population mean
decreases toward zero in independent and convergent networks
and approaches a nonzero level in divergent networks
[\cref{fig:fig4}(a)].
For convergent networks, the temporal variance of the population
variance decreases with $N$ but appears to approach a nonzero level
[\cref{fig:fig4}(b)].
The corresponding fluctuations decrease toward zero for
independent connectivity, with a similar decay observed in
divergent networks over the simulated size range. To examine the convergent trend here, we decompose the population variance
of each finite network into the field term
$D(t)\equiv g^2\rho_{\mathrm{conv}}\,\widetilde Y_N(t)^2$ and the
remainder $V_{x,N}(t)-D(t)$. The form of $D$ is motivated by the DMFT result
in \cref{eq:open_population_statistics} below. Here $\widetilde Y_N$
is the network's own exponentially filtered  collective output $N^{-1/2}\sum_j\phi(x_j)$. Writing $V_D=\operatorname{Var}_t[D]$ and
$V_R=\operatorname{Var}_t[V_{x,N}-D]$ for the temporal variances
of the field term and the remainder, and
$C_{DR}=\operatorname{Cov}_t(D,V_{x,N}-D)$ for their covariance,
we have $\operatorname{Var}_t[V_{x,N}]=V_D+V_R+2C_{DR}$
(see Sec.~\ref{sec:supp_finite_simulations} of the Supplemental
Material for details).
The inset in \cref{fig:fig4}(b) shows that the median $V_R$
decreases strongly with $N$. The median $V_D$ varies little
from $N=800$ to $3200$, and the median $C_{DR}$ is positive
and increases over the sampled range. Together, these trends
are consistent with a nonzero limit for
$\operatorname{Var}_t[V_{x,N}]$.

\Cref{fig:fig4}(c) shows the average over time of the centered pairwise product,
$\langle C_{\delta\phi,\mathrm{off}}\rangle_t$,
 as a function of the network size.
This quantity increases overall with $N$ toward a positive value
in divergent networks and approaches zero in the other
two ensembles.  

In addition to these temporal fluctuations, the collective
statistics vary between network realizations.
The interquartile ranges narrow with $N$ for independent
connectivity but remain broad for the motif-induced effects
over the simulated size range.
Thus, increasing network size does not eliminate the observed
differences between realizations.
The dashed lines show the corresponding DMFT medians,
derived below, which the finite-network results approach.


To explain these collective fluctuations, we use Gaussian
connectivity ensembles that satisfy the open-motif correlations
in \cref{eq:motif_moments_unified}:
\begin{equation}
\begin{aligned}
W_{ij}^{\mathrm{conv}}
&=\frac{g}{\sqrt N}
\left[
\sqrt{1-\rho_{\mathrm{conv}}}\,Z_{ij}
+\sqrt{\rho_{\mathrm{conv}}}\,U_i
\right],\\
W_{ij}^{\mathrm{div}}
&=\frac{g}{\sqrt N}
\left[
\sqrt{1-\rho_{\mathrm{div}}}\,Z_{ij}
+\sqrt{\rho_{\mathrm{div}}}\,V_j
\right],
\end{aligned}
\label{eq:open_finite}
\end{equation}
for $i\ne j$, with $W_{ii}=0$.
Here $Z_{ij}$, $U_i$, and $V_j$ are independent standard Gaussian
variables, drawn once and held fixed throughout the dynamics.
In the convergent ensemble, connections entering neuron $i$
share $U_i$. In the divergent ensemble, connections leaving
neuron $j$ share $V_j$.
Both ensembles are jointly Gaussian, so all joint connectivity
cumulants of order three and higher vanish, isolating the
second-order open structure.
The construction allows
$0\leq\rho_{\mathrm{conv}},\rho_{\mathrm{div}}\leq1$.
Our numerical analysis focuses on motif strengths up to
$0.10$ (see Table~\ref{tab:supp_simulation_parameters} of the Supplemental Material).

The shared terms in the connectivity produce collective inputs
from population activity. Writing
$A=g\sqrt{\rho_{\mathrm{conv}}}$,
$B=g\sqrt{\rho_{\mathrm{div}}}$, and
$\phi_j(t)=\phi(x_j(t))$, we define
\begin{equation}
Y_N(t)=\frac{1}{\sqrt N}\sum_j\phi_j(t),
\qquad
S_N(t)=\frac{1}{\sqrt N}\sum_jV_j\phi_j(t),
\label{eq:open_collective_fields}
\end{equation}
using the activity in the corresponding network. Since the variance of $\phi(x)$ is of order $1$, even for uncorrelated outputs, the sum fluctuates by order $\sqrt N$.
Thus, for convergence, $Y_N(t)=\sqrt N\,\bar\phi_N(t)$, so fluctuations
of order $N^{-1/2}$ in the population-average output can
produce a collective field of order one.
The input $I_i(t)=\sum_jW_{ij}\phi_j(t)$ then separates
exactly into
\begin{equation}
\begin{aligned}
I_i^{\mathrm{conv}}(t)
&=\xi_i^{\mathrm{conv}}(t)
+AU_iY_N(t)-\frac{AU_i}{\sqrt N}\phi_i(t),\\
I_i^{\mathrm{div}}(t)
&=\xi_i^{\mathrm{div}}(t)
+BS_N(t)-\frac{BV_i}{\sqrt N}\phi_i(t),
\end{aligned}
\label{eq:open_network_input}
\end{equation}
where
\[
\xi_i^a(t)=
\frac{g\sqrt{1-\rho_a}}{\sqrt N}
\sum_{j\ne i}Z_{ij}\phi_j(t),
\qquad
a\in\{\mathrm{conv},\mathrm{div}\}
\]
is the input from the independent component of the connectivity.
The convergent term $AU_iY_N$ contains a shared signal with
amplitudes that vary across neurons. The divergent term
$BS_N$ is identical across neurons.
The subtraction terms enforce $W_{ii}=0$.
These diagonal terms vanish from the leading single-neuron equation, but
their collective contribution is retained in the history law
(see Sec.~\ref{sec:supp_collective_histories} of the Supplemental Material).

To determine how these inputs shape population activity,
we now turn to the DMFT description of each isolated open motif
family.
Since cyclic and transitive motifs are absent, $M=T=0$.
We denote the large-$N$ collective fields corresponding to $Y_N$
and $S_N$ by $Y$ and $S$, respectively. At a prescribed collective history, the DMFT represents
$\xi_i^a(t)$ by a centered Gaussian field $\eta_a(t)$ with
covariance $Q_a(t,t')=g^2(1-\rho_a)C_a(t,t')$,
where $C_a$ is determined self-consistently for each ensemble. We denote the activity of the representative neuron by
$x_U^{\mathrm{conv}}(t)$ in the convergent network and
$x^{\mathrm{div}}(t)$ in the divergent network. Integrating \cref{eq:effective_process}
then gives
\begin{equation}
\begin{aligned}
x_U^{\mathrm{conv}}(t)
&=z_{\mathrm{conv}}(t)+AU\,\widetilde Y(t),\\
x^{\mathrm{div}}(t)
&=z_{\mathrm{div}}(t)+B\,\widetilde S(t),
\end{aligned}
\label{eq:open_state_decomposition}
\end{equation}
where
\[
\widetilde F(t)=\int_0^t\dd s\,e^{-(t-s)}F(s),
\qquad
z_a(t)=e^{-t}x^0+\widetilde\eta_a(t).
\]
Here $F$ stands for $Y$, $S$, or $\eta_a$.
The term $z_a$ combines the decaying initial state with
the filtered Gaussian input.

At a prescribed collective history, $z_a(t)$ has zero mean because
both $x^0$ and $\eta_a$ are centered. In the convergent case,
$U$ is independent of $z_{\mathrm{conv}}(t)$, so their covariance
vanishes. Averaging then gives the population mean $\mu_x(t)$ and
variance $V_x(t)$:
\begin{equation}
\begin{aligned}
\mu_x^{\mathrm{conv}}(t)
&=0,\\
V_x^{\mathrm{conv}}(t)
&=\operatorname{Var}[z_{\mathrm{conv}}(t)]
+A^2\widetilde Y(t)^2,\\
\mu_x^{\mathrm{div}}(t)
&=B\widetilde S(t),\\
V_x^{\mathrm{div}}(t)
&=\operatorname{Var}[z_{\mathrm{div}}(t)].
\end{aligned}
\label{eq:open_population_statistics}
\end{equation}
The averages are over $x^0$ and $\eta_a$, with an additional
average over $U$ in the convergent case.
These are the DMFT counterparts of the finite-network
population mean $\bar x_N$ and variance $V_{x,N}$.
In both ensembles, $\mathrm{Var}[z_a(t)]$ can depend on the
collective history through $C_a(t,t')$. Thus, the convergent
remainder in \cref{fig:fig4}(b) can contain both collective
and finite-size fluctuations.

The structure of the terms shown in \cref{eq:open_population_statistics} reveals why fluctuations emerge when open motifs are present in a network.
Convergent structure couples the population variance
to the squared, temporally filtered collective field.
Divergent structure instead shifts the population mean.
Because this shift is identical across neurons, it does
not directly change the variance across neurons, although
it can change that variance through the self-consistent
Gaussian input (see Sec.~\ref{sec:supp_collective_histories} of the Supplemental Material). 


The DMFT closure also relates the average output cross-covariance
to fluctuations of the population-mean output $m_a(t)$,
defined in \cref{eq:output_statistics} for each ensemble.
Using the large-$N$ relation $\bar\phi_N(t)\to m_a(t)$ in
\cref{eq:div_mean_cross_covariance} and averaging over time gives
\begin{equation}
\left\langle C_{\delta\phi,\mathrm{off}}\right\rangle_t
\xrightarrow[N\to\infty]{}
\operatorname{Var}_t[m_a].
\label{eq:open_output_covariance_dmft}
\end{equation}
For convergent structure, the distribution of
$z_{\mathrm{conv}}+AU\widetilde Y$ remains symmetric at each
prescribed history. Since $\phi$ is odd,
$m_{\mathrm{conv}}(t)=0$.
For divergent structure,
\[
m_{\mathrm{div}}(t)=
\left\langle
\phi\!\left(z_{\mathrm{div}}(t)+B\widetilde S(t)\right)
\right\rangle_{x^0,\eta_{\mathrm{div}}},
\]
which can fluctuate with the common input, producing
nonvanishing average output cross-covariance. 


Previous studies identified collective fluctuations and
persistent realization dependence in related structured
networks \cite{landau2018coherent,yang2026nonlinear}.
Here, we determine the probability law of the collective
histories self-consistently for the two open-motif ensembles.
In each realization, the field must equal the collective output
of the population it drives.
Across realizations, the values of the collective field at
different times need not be jointly Gaussian, even as $N\to\infty$
(see Sec.~\ref{sec:supp_collective_histories} of the Supplemental
Material for the derivation).

Numerically evaluating this closure using the scheme described
in Sec.~\ref{sec:supp_numerical_algorithm} of the Supplemental
Material yields DMFT predictions that closely match the
finite-network results as motif strength varies
[\cref{fig:fig4}(d--f)].
Increasing divergent motif strength enhances fluctuations
of the population mean [\cref{fig:fig4}(d)], while increasing
convergent motif strength enhances fluctuations of the
population variance [\cref{fig:fig4}(e)].
The average output cross-covariance also increases with
divergent motif strength [\cref{fig:fig4}(f)], consistent
with the fluctuations of the population-mean output.

\Cref{fig:open_motif_meanvar}(a--b) compares the temporal means
of the population mean and variance with the DMFT predictions.
Despite the wider spread across realizations in
\cref{fig:open_motif_meanvar}(b), the time-averaged population
mean remains close to zero in both ensembles, while the
time-averaged population variance decreases with motif strength,
more steeply for divergent structure.
The independent component of the finite-network weights has
variance $g^2(1-\rho_a)/N$ [\cref{eq:open_finite}], giving the
factor $1-\rho_a$ in the DMFT input covariance
$Q_a=g^2(1-\rho_a)C_a$. At fixed $C_a$, increasing motif strength
therefore reduces the private-input contribution to the population
variance. The divergent field shifts all neurons equally, while
the coupling $AU$ to the convergent field varies across neurons.
The convergent field thus adds $A^2\widetilde Y(t)^2$ to the
population variance [\cref{eq:open_population_statistics}],
consistent with the weaker decline for convergent structure.

\Cref{fig:open_motif_meanvar}(c--d) shows the output
autocorrelation timescale $\tau_{1/e}^{\phi}$, defined as the first
lag at which the normalized connected output autocorrelation
falls to $1/e$. Although a few finite-network realizations have unusually long
correlation times, the median remains nearly constant over the
range examined in both ensembles.
Hence, motif structure changes both the time-averaged population
variance and the amplitudes of collective fluctuations while
leaving the typical autocorrelation timescale nearly unchanged.


Thus, in the stationary chaotic regime studied here,
convergent and divergent motifs generate $O(1)$ temporal fluctuations
in the population variance and population mean, respectively,
with divergent structure also producing a nonvanishing average
output cross-covariance.
These fluctuations arise from the self-consistent collective
fields $Y$ and $S$, which remain random as $N\to\infty$.
Consequently, these population statistics remain realization
dependent even in the large-network limit.
The DMFT therefore describes a distribution of collective
histories and their associated population statistics, rather
than the deterministic population statistics of the classical stationary
i.i.d.\ network.



\subsection{Third-order transitive motifs}
\label{subsec:transitive}

We next examine how third-order transitive motifs shape the amplitude
and temporal structure of network activity.
In a third-order transitive motif, the output of neuron $k$ reaches
neuron $i$ both directly ($k\to i$) and through an intermediate
neuron ($k\to j\to i$). The two paths form the simplest closed acyclic motif. For mutually distinct $i,j,k$, its strength
$\rho_\triangle$ is defined by
\begin{equation}
\left\langle W_{ij}W_{jk}W_{ik}\right\rangle_W
=\frac{g^3}{N^2}\rho_\triangle.
\label{eq:transitive_def}
\end{equation}
When all other motif strengths are set to zero, the corresponding
DMFT closure is
\begin{equation}
(\partial_t+1)x(t)=\eta(t),
\qquad
\langle\eta(t)\rangle=0,
\label{eq:transitive_effective_process}
\end{equation}
with input covariance $Q(t,t')=\langle\eta(t)\eta(t')\rangle$ given by
\begin{equation}
\begin{aligned}
Q(t,t')
={}&g^2C(t,t')
\\
&+g^3\rho_{\triangle}\Bigg[
\int_0^t\dd s\,R(t,s)C(s,t')
\\
&\hspace{24mm}+
\int_0^{t'}\dd s\,R(t',s)C(t,s)
\Bigg].
\end{aligned}
\label{eq:Dtriangle_subsection}
\end{equation}
Here $C(t,t')=\langle\phi(x(t))\phi(x(t'))\rangle$ is the
autocorrelation, and $R(t,s)$ is the causal response of the output to an
additive perturbation, as defined in \cref{eq:response_definitionsR}.

The motif contribution to the covariance couples inputs arriving through the
direct and indirect paths. In the first integral, $R(t,s)$ describes the intermediate
neuron's response at time $t$ to input received at time $s$,
while $C(s,t')$ correlates neuron $k$'s output driving this
response at time $s$ with its output reaching neuron $i$
directly at time $t'$.
The second integral exchanges the roles of the two
observation times. Transitive structure therefore reshapes
the temporal covariance of the input through the overlap
between the response and source-activity correlations,
weighted by the motif strength $\rho_{\triangle}$.

To understand how this covariance structure shapes the power spectrum in the
stationary chaotic regime, we examine its frequency dependence.
For an isolated transitive motif, $M=0$, so the response decays exponentially with time (see Eqs.~\eqref{eq:supp_single_neuron_consistency}
and~\eqref{eq:supp_effective_tangent_equation} of the Supplemental
Material)
\begin{equation}
R(\tau)=\mu e^{-\tau}\Theta(\tau),
\qquad
\mu=\langle\phi'(x(t))\rangle_{\eta},
\label{eq:pure_transitive_response}
\end{equation}
where $\Theta$ is the Heaviside step function, and the average of the local slope $\phi'(x(t))$ is over the
Gaussian input. Stationarity makes $\mu$ independent of $t$,
and $\mu>0$ for $\phi(x)=\tanh x$.
Substituting this response into
Eq.~\eqref{eq:Dtriangle_subsection} and Fourier transforming gives
\begin{equation}
\begin{aligned}
S_\eta(\omega)
&=g^2 S_{\phi}(\omega)F_{\triangle}(\omega),
\\
F_{\triangle}(\omega)
&=1+\frac{2g\rho_{\triangle}\mu}{1+\omega^2},
\end{aligned}
\label{eq:transitive_spectral_factor}
\end{equation}
where $S_\eta$ and $S_\phi$ are the stationary power spectra of
$\eta$ and $\phi(x)$. The first term in $F_\triangle$ is unity
and gives the baseline input power $g^2S_\phi(\omega)$ already
present in the case of the i.i.d.\ connectivity weights. The second term arises from the
covariance between inputs from the same source arriving along
the direct and indirect paths. It is proportional to the real
part of the intermediate neuron's response in the frequency domain,
$\operatorname{Re}\widehat R(\omega)=\mu/(1+\omega^2)$.
Thus, inputs arriving along the two paths reinforce each other for
$\rho_\triangle>0$ and suppress each other for $\rho_\triangle<0$,
with the strongest relative effect at low frequencies.

The input spectral factor $F_\triangle$ also constrains the
admissible stationary solutions. At frequencies with nonzero
output power, $S_\phi(\omega)>0$, nonnegativity of the input
spectrum requires $F_\triangle(\omega)\geq0$.
For $\rho_\triangle\geq0$, this condition is automatically
satisfied within the isolated-transitive closure.
For $\rho_\triangle<0$, $F_\triangle$ is minimized at $\omega=0$.
The bound $\rho_\triangle\geq-(2g\mu)^{-1}$ ensures nonnegativity
at all frequencies and is necessary for covariance positivity
when $S_\phi(0)>0$.

To understand the effects of the competing direct and indirect paths on the target neuron, we consider its power spectrum $S_x(\omega)=S_\eta(\omega)/(1+\omega^2)$. Combining
this relation with \cref{eq:transitive_spectral_factor} gives
\begin{equation}
S_x(\omega)=g^2S_\phi(\omega)
\left[
\frac{1}{1+\omega^2}
+\frac{2g\rho_\triangle\mu}{(1+\omega^2)^2}
\right].
\label{eq:transitive_activity_spectrum}
\end{equation}
The target neuron's leak, $-x$, attenuates high frequencies in both terms, where
the transitive term contains a second factor of $(1+\omega^2)^{-1}$.

\begin{figure}[t]
\centering
\includegraphics[width=\columnwidth]{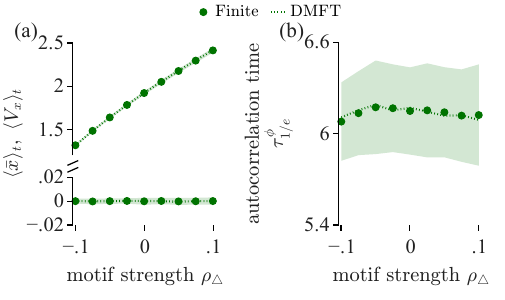}
\caption{
Finite-network and DMFT results for networks with third-order transitive
motifs. (a) Temporal mean of the population activity,
$\langle\bar{x}\rangle_t$, and temporal mean of the population variance,
$\langle V_x\rangle_t$, as functions of $\rho_{\triangle}$.
The broken vertical axis separates the near-zero population mean from
the $O(1)$ population variance. 
(b) Output autocorrelation time $\tau_{1/e}^{\phi}$ as a function
of $\rho_{\triangle}$.
Finite-network means are shown by filled circles and DMFT predictions
by dotted curves. Shaded regions indicate the across-realization
standard deviation of the finite-network results.
Both panels use $g=2$, with $N=3200$ for the finite-size networks.
}
\label{fig:transitive_meanvar_tau}
\end{figure}

To connect $S_x(\omega)$ to activity variance one needs to integrate
the stationary spectrum $S_x$ over frequency. Thus, the second term in
\cref{eq:transitive_activity_spectrum} contributes directly to
the variance, positively for $\rho_\triangle>0$ and negatively
for $\rho_\triangle<0$. 
At $g=2$, the finite-network simulations
confirm the DMFT prediction that the time-averaged population
variance increases with $\rho_\triangle$ over the range examined
[\cref{fig:transitive_meanvar_tau}(a)]. The time-averaged population
mean in the simulations remains close to zero, as expected from
\cref{eq:transitive_effective_process}, since the centered input
gives zero mean activity in stationarity.
The increase in population variance is accompanied by only a modest
change in the autocorrelation time $\tau_{1/e}^{\phi}$
[\cref{fig:transitive_meanvar_tau}(b)]. As $\rho_\triangle$
increases from $-0.10$, the mean timescale across realizations
initially rises slightly and then varies little over the rest of
the sampled range. The DMFT captures this weak dependence, and
the changes in the finite-network mean are small compared with
the across-realization standard deviation.

\begin{figure}[t]
   \centering
   \includegraphics[width=\columnwidth]{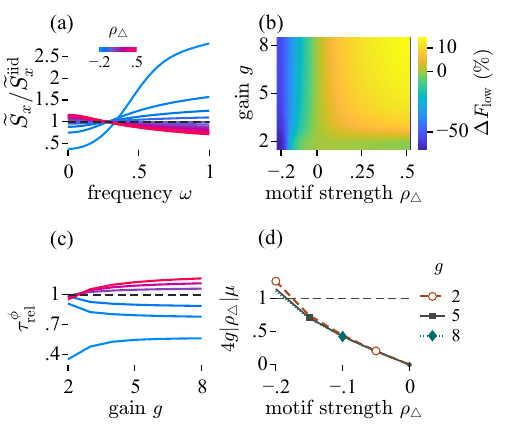}
  \caption{
   Spectral redistribution and correlation timescales induced by
   third-order transitive motifs. (a) Ratio of the normalized activity power spectra,
   $\widetilde S_x(\omega;\rho_{\triangle})/
   \widetilde S_x(\omega;0)$, at $g=5$ for different motif strengths.
   Here $\widetilde S_x(\omega)
   =S_x(\omega)/\int_0^\infty S_x(\omega')\,\dd\omega'$.
   (b) Relative percentage change in the low-frequency power fraction,
   $\Delta F_{\mathrm{low}}
   =100[F_{\mathrm{low}}(g,\rho_{\triangle})/
   F_{\mathrm{low}}(g,0)-1]$,
   where $F_{\mathrm{low}}
   =\int_0^{0.1}\widetilde S_x(\omega)\,\dd\omega$.
   The $g=5$ slice quantifies the low-frequency redistribution
   associated with the spectra in (a).
   The color field is linearly interpolated between computed DMFT
   grid points for visualization.
   Colors use the mapping
   $\operatorname{asinh}(\Delta F_{\mathrm{low}}/10)$.
   Colorbar labels report the untransformed relative percentage changes.
   (c) Relative autocorrelation timescale,
   $\tau_{\mathrm{rel}}^{\phi}(g,\rho_{\triangle})
   =\tau_{1/e}^{\phi}(g,\rho_{\triangle})/\tau_{1/e}^{\phi}(g,0)$.
  Curves show $\rho_\triangle=-0.20,\,-0.15,\,-0.10,\,0.10,\,0.25,\,0.50$,
with colors matching (a). The horizontal dashed lines in (a) and (c)
indicate the i.i.d.\ reference.
(d) $4g|\rho_\triangle|\mu$ for $g=2,5,8$. Above the dashed line
at unity, the ratio $S_x(\omega)/(g^2S_\phi(\omega))$ peaks
at a positive frequency.
}
   \label{fig:transitive_frequency_redistribution}
\end{figure}

To examine how the effects of transitivity vary with gain $g$ and
motif strength $\rho_\triangle$, we next consider the redistribution
of spectral power predicted by the DMFT
(Sec.~\ref{sec:supp_deterministic_transitive} of the Supplemental
Material), including motif strengths beyond those accessible to our
finite-network construction (Sec.~\ref{sec:supp_finite_ensembles}).
\Cref{fig:transitive_frequency_redistribution}(a) shows the ratio
of each normalized activity spectrum to the normalized i.i.d.\
spectrum at $g=5$. We normalize each spectrum by its total power,
$\widetilde S_x(\omega)=
S_x(\omega)/\int_0^\infty S_x(\omega')\,d\omega'$,
to isolate changes in spectral shape from changes in overall
fluctuation amplitude. At this gain, positive transitivity shifts
relative power toward low frequencies, while increasingly negative
motif strengths suppress low-frequency weight and shift relative
power toward higher frequencies.

\Cref{fig:transitive_frequency_redistribution}(b) tracks this
redistribution across gains by showing the relative change in the
low-frequency power fraction. For positive motif strengths,
low-frequency enhancement becomes more pronounced at larger gains.
At $g=2$, however, the low-frequency fraction varies only weakly
and nonmonotonically with positive motif strength, falling slightly
below the i.i.d.\ reference at sufficiently strong transitivity.

Having seen how transitivity redistributes power in the activity,
we now ask how it connects to the autocorrelation time.
\Cref{fig:transitive_frequency_redistribution}(c) shows
$\tau_{\mathrm{rel}}^\phi(g,\rho_\triangle)
=\tau_{1/e}^\phi(g,\rho_\triangle)/\tau_{1/e}^\phi(g,0)$,
which compares each correlation time with the i.i.d.\ reference
at the same gain. For the positive motif strengths shown,
correlation times are slightly shorter than in the i.i.d.\ network at
$g=2$ but longer at the larger sampled gains. For all negative
motif strengths shown, correlations shorten throughout the sampled gain
range, much more strongly at $-0.20$.

The stronger shortening at $\rho_\triangle=-0.20$ is consistent
with the greater loss of relative low-frequency activity power
in \cref{fig:transitive_frequency_redistribution}(a,b).
To understand this suppression, consider the ratio
$S_x(\omega)/(g^2S_\phi(\omega))$ in
\cref{eq:transitive_activity_spectrum}. For negative transitivity,
the response of the intermediate neuron gives the negative motif
term an extra factor of $(1+\omega^2)^{-1}$ relative to the
baseline, so the suppression is strongest at low frequencies.
For $4g|\rho_\triangle|\mu\leq1$, the ratio peaks at zero.
Above this threshold, the suppression eases fast enough that the
ratio initially rises with frequency. At higher frequencies the
baseline dominates and the ratio falls, giving it a single maximum
at positive frequency (see Sec.~\ref{sec:supp_deterministic_transitive} of the
Supplemental Material).
At every sampled gain, $4g|\rho_\triangle|\mu$ is below unity at
$\rho_\triangle=-0.15$ and above unity at $\rho_\triangle=-0.20$ (see
\cref{fig:transitive_frequency_redistribution}(d) for three
representative gains).

Transitive motifs thus alter fluctuations through correlations
between inputs arriving directly and those arriving through an
intermediate neuron. The response $R$ describes how the
intermediate neuron carries the influence of earlier activity
into these input correlations. We refer to this additional
response-dependent contribution to the covariance as
\emph{stochastic memory}. The term identifies the contribution
of propagation history, beyond the temporal correlations
already present for i.i.d.\ connectivity.
This stochastic memory reshapes the power spectrum, with
gain-dependent changes in correlation time that are typically
a few percent to order $10\%$ relative to the i.i.d.\
reference in the parameter regime studied here. Variations in the timescale are more pronounced at the most negative motif strength
in the extended DMFT scan ($\rho_\triangle=-0.20$), where the
activity spectrum peaks at a nonzero frequency.
The cyclic motif family considered next generates explicit feedback
from the neuron's own past activity. Particularly, higher-order cycles typically
produce much stronger timescale variations in the regimes
examined below.


\subsection{Cyclic motifs}
\label{subsec:cyclic}
We next examine how cycle order and motif strength shape recurrent
feedback and the correlation time of neuronal fluctuations. Activity
propagating around a directed cycle returns to its source, so a
neuron's past output contributes to its present input. For cyclic
motifs of order $\alpha\geq2$, with $\rho_{(\alpha,\circ)}$ as the
only nonzero motif strength [\cref{eq:motif_moments_unified}], the
effective process is
\begin{equation}
\begin{aligned}
(\partial_t+1)x(t)
&=\eta(t)+\int_0^t\dd s\,M_\alpha(t,s)\phi(x(s)),\\
\langle\eta(t)\eta(t')\rangle&=g^2C(t,t'),
\end{aligned}
\label{eq:cyclic_effective_process}
\end{equation}
where
\begin{equation}
M_\alpha(t,s)
=
g^\alpha\rho_{(\alpha,\circ)}
R^{\star(\alpha-1)}(t,s).
\label{eq:M_alpha_cycle}
\end{equation}
The $\alpha-1$ response factors describe propagation through the
intermediate neurons along the return path. Reciprocally connected neurons form the shortest
cycle, $M_2=g^2\rho_{(2,\circ)}R$, while third- and fourth-order cycles
involve two and three response factors, respectively. These terms retain
the influence of past activity through an explicit retarded
self-interaction, which we refer to as \emph{deterministic memory}.

\begin{figure}[t]
\centering
\includegraphics[width=\columnwidth]{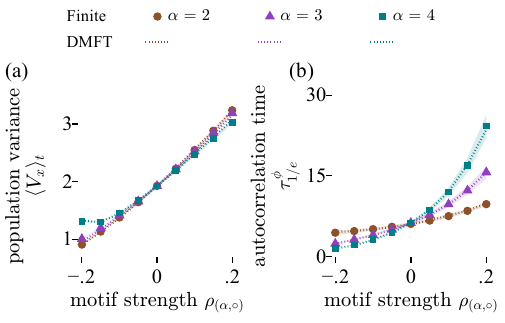}
\caption{
Finite-network and DMFT results for cyclic motifs of order
$\alpha=2,3,4$. Both panels show results as a function of the motif
strength $\rho_{(\alpha,\circ)}$.
(a) Temporal mean of the population variance, $\langle V_x\rangle_t$.
(b) Correlation timescale $\tau_{1/e}^{\phi}$.
Filled symbols show finite-network means and dotted curves show DMFT
predictions. Shaded regions indicate $\pm 1$ standard deviation
across finite-network realizations.
Both panels use $g=2$, with $N=3200$ for the finite-size networks.
}
\label{fig:cyclic_meanvar_tau_cyclic}
\end{figure}

\Cref{fig:cyclic_meanvar_tau_cyclic} compares the DMFT
predictions with finite-network simulations for
$\alpha=2,3,4$ at $g=2$.
The two agree closely for all three cycle orders.
The time-averaged population variance generally increases
with $\rho_{(\alpha,\circ)}$ and varies relatively little
across cycle orders, with a weak flattening and upturn
at the most negative strengths for the fourth-order cycle
[\cref{fig:cyclic_meanvar_tau_cyclic}(a)].
Cycle order has a much stronger effect on the autocorrelation
time $\tau_{1/e}^{\phi}$ [\cref{fig:cyclic_meanvar_tau_cyclic}(b)].
At matched motif strength, higher-order cycles produce
longer correlation times for positive $\rho_{(\alpha,\circ)}$
and shorter times for negative $\rho_{(\alpha,\circ)}$
over the range studied.
This strong dependence on motif strength, particularly for
higher-order cycles, contrasts with the weaker timescale
variations typically observed for open and transitive motifs across
the parameter ranges examined
[\cref{fig:open_motif_meanvar}(c--d),
\cref{fig:transitive_meanvar_tau}(b), and
\cref{fig:transitive_frequency_redistribution}(c)].

\begin{figure}[t]
    \centering
    \includegraphics[width=\columnwidth]{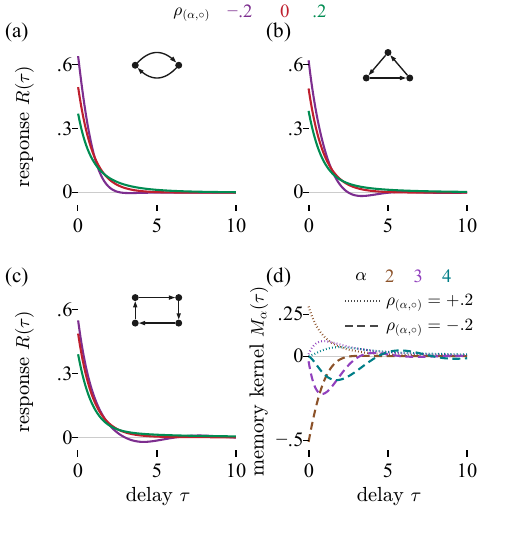}
\caption{
Causal responses and memory kernels for isolated cyclic motifs.
(a--c) Stationary DMFT output response $R(\tau)$ for
$\alpha=2,3,4$, respectively, at
$\rho_{(\alpha,\circ)}=-0.2,0,0.2$.
(d) Memory kernels $M_\alpha(\tau)$ for the three cycle orders at
$\rho_{(\alpha,\circ)}=0.2$ (dotted line), and $\rho_{(\alpha,\circ)}=-0.2$ (dashed line). For $\alpha=2,3,4$, the positive-$\rho_{(\alpha,\circ)}$ maxima occur at
$\tau\approx0,0.95,1.95$, respectively, and the negative-$\rho_{(\alpha,\circ)}$
minima at $\tau\approx0,0.85,1.75$. In all panels, $g=2$.
}
    \label{fig:cyclic_motif_R_M}
\end{figure}

The response and memory kernels reveal how this temporal
dependence arises. Positive cyclic correlations prolong
the response, while negative correlations shorten its
initial decay time and can produce negative lobes
[\cref{fig:cyclic_motif_R_M}(a--c)].
For positive motif strength, the memory peak moves to
larger delays and the kernel broadens as $\alpha$ increases
[\cref{fig:cyclic_motif_R_M}(d)].
The initial buildup follows from the convolution structure.
At short delays, $R(\tau)\approx\mu e^{-\tau}$, where
$\mu=\langle\phi'(x)\rangle_{\eta}$.
Approximating each response factor by this exponential gives
\begin{equation}
M_\alpha(\tau)\approx
g^\alpha\rho_{(\alpha,\circ)}\mu^{\alpha-1}
\frac{\tau^{\alpha-2}e^{-\tau}}{(\alpha-2)!}.
\label{eq:cyclic_short_time_kernel}
\end{equation}
The reciprocal kernel ($\alpha=2$) therefore approaches a finite
value as $\tau\to0^+$, whereas higher-order kernels start from
zero with leading behavior proportional to $\tau^{\alpha-2}$.
Consistent with the numerical kernels, each additional
step around the cycle shifts the dominant feedback to
later times, producing progressively deeper temporal memory.
Using this exponential approximation for finite delays 
gives an extremum at $\tau=\alpha-2$: a maximum for positive
and a minimum for negative motif strength.
For $\alpha=2,3,4$, the resulting estimates
$\tau\approx0,1,2$ agree well with the numerical extrema.
Thus, this simple approximation captures the increase in
the delay of the dominant feedback with cycle order.
The full self-consistent response determines the later
shape of $M_\alpha(\tau)$.

To characterize this temporal depth, we consider the mean memory
delay. For a nonnegative response, the mean response and memory delays
are related by
\begin{equation}
T_{M_\alpha}=(\alpha-1)T_R,
\qquad
T_f\equiv
\frac{\int_0^\infty\dd\tau\,\tau f(\tau)}
     {\int_0^\infty\dd\tau\,f(\tau)}.
\end{equation}
Thus, the $\alpha-1$ response factors contribute additively to the
mean return time. The memory delay $T_{M_\alpha}$ is the average time for activity to return to the neuron along the feedback path and thus measures
the temporal depth of the memory.
$T_R$ itself changes with cycle order and motif strength.

The sign of the feedback determines how this history acts on the
neuron. When activity varies slowly over the range of memory delays,
the memory input
$\mathcal M_\circ(t)=\int_0^\infty\dd s\,M_\alpha(s)\phi(x(t-s))$
is approximately
\begin{equation}
\mathcal M_\circ(t)\approx\widehat M_\alpha(0)\,\phi(x(t)),
\qquad
\widehat M_\alpha(0)=g^\alpha\rho_{(\alpha,\circ)}r^{\alpha-1},
\label{eq:cyclic_quasistatic_memory}
\end{equation}
where
$r=\widehat R(0)=\int_0^\infty R(\tau)\,\dd\tau$. 
For $r>0$, $\widehat M_\alpha(0)$ has the sign of $\rho_{(\alpha,\circ)}$. Since $\tanh x$ has the same sign as $x$, positive memory
produces an input in the same direction as the current activity and
therefore counteracts the leak term $-x$, reducing the effective
restoring tendency and prolonging the autocorrelation timescale.
Negative memory instead acts in the same direction as the leak-driven
restoring force, increasing this tendency and shortening the
autocorrelation timescale. This quasistatic limit therefore explains
the direction of the low-frequency feedback and is consistent with the
slower and faster decorrelation observed for positive and negative
motif strengths, respectively [\cref{fig:cyclic_meanvar_tau_cyclic}(b)].

The actual feedback is delayed, however, and this introduces an
additional effect. Negative feedback generated by earlier activity can
remain active after the present activity crosses zero, producing
overshoot and subsequent reversals. These mechanisms are consistent
with earlier findings of faster chaotic fluctuations under negative
reciprocity and oscillatory regimes under negative higher-order cyclic
correlations \cite{sherf2026complexity,sherf2025chaos}, as well as
slower or fixed-point dynamics for positive higher-order cyclic
correlations \cite{sherf2025chaos}.

\begin{figure*}[t]
    \centering
    \includegraphics[width=\textwidth]{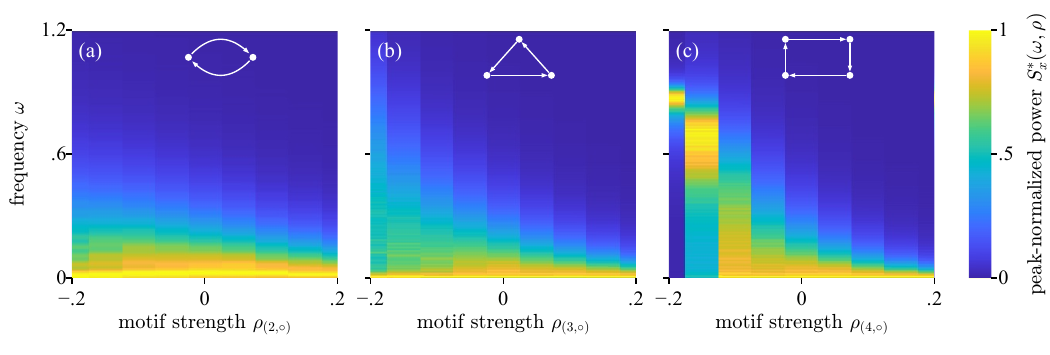}
    \caption{
    Cycle order controls the frequency dependence of cyclic feedback.
    Peak-normalized DMFT spectra
    $S_x^*(\omega,\rho)
    =S_x(\omega,\rho)/\max_{\omega'}S_x(\omega',\rho)$
    across cyclic motif strength for
    (a) reciprocal,
    (b) third-order cyclic, and
    (c) fourth-order cyclic correlations at $g=2$.
    Positive cyclic correlations concentrate spectral weight near zero
    frequency, while negative correlations redistribute power toward
    higher frequencies, with the effect becoming stronger as the cycle
    order increases. For sufficiently negative fourth-order correlations,
    the spectral maximum shifts to a finite frequency, indicating a
    preferred fluctuation frequency generated by delayed negative feedback.
    }
    \label{fig:cyclic_spectral_map}
\end{figure*}

The same delayed feedback acts differently at different frequencies.
\Cref{fig:cyclic_spectral_map} shows the peak-normalized spectrum predicted by the DMFT,
\[
S_x^*(\omega,\rho)
\equiv
\frac{S_x(\omega,\rho)}
{\max_{\omega'}S_x(\omega',\rho)},
\]
across motif strength and cycle order. Positive cyclic correlations produce spectra increasingly concentrated near zero frequency. For negative correlations, the spectra extend to higher frequencies, with a stronger dependence on cycle order. The reciprocal and third-order spectra remain largest near zero, whereas sufficiently negative fourth-order correlations produce a finite-frequency maximum. Thus, the shorter $\tau_{1/e}^{\phi}$ can accompany the emergence of a preferred fluctuation frequency.

This frequency dependence can be understood directly from the
stationary DMFT. Recalling that $S_x$ and $S_\phi$ are the stationary power spectra of
$x$ and $\phi(x)$, respectively, we write the Fourier-transformed response as
$\widehat R(\omega)=|\widehat R(\omega)|e^{i\theta(\omega)}$,
where $\theta(\omega)$ is its phase, and define
$\lambda(\omega)=g|\widehat R(\omega)|$. Using
$S_\eta=g^2S_\phi$, the cyclic memory kernel, and Gaussian integration
by parts gives the exact stationary DMFT identity
\begin{equation}
\begin{aligned}
S_x(\omega)
={}&
\frac{g^2S_\phi(\omega)}{1+\omega^2}
\Big[
1
+2\rho_{(\alpha,\circ)}\lambda^\alpha
\cos(\alpha\theta)
\\
&\hspace{28mm}
+\rho_{(\alpha,\circ)}^2
\lambda^{2\alpha-2}
\Big],
\end{aligned}
\label{eq:cyclic_spectrum_compact}
\end{equation}
where $\lambda$ and $\theta$ are evaluated at $\omega$
(see Sec.~\ref{sec:supp_stationary_spectral} of the Supplemental Material for the derivation). The three bracketed terms correspond to the Gaussian input,
the cross term between the Gaussian and memory inputs,
and the nonnegative memory-input power, respectively,
all filtered by the intrinsic leak, $(1+\omega^2)^{-1}$.

At zero frequency, $\widehat R(0)=r>0$ implies
$\theta(0)=0$, so for $\rho_{(\alpha,\circ)}>0$ the cross
term is positive and enhances slow fluctuations, while
for $\rho_{(\alpha,\circ)}<0$ the cross term is negative
and suppresses slow fluctuations.
For $\omega>0$, the factor $\cos(\alpha\theta)$ can change
sign, with increasing sensitivity to the response phase
as $\alpha$ grows. When this factor is negative, a negative
motif coefficient makes the cross term positive and
enhances power. Delayed negative feedback can therefore
suppress low-frequency fluctuations while reinforcing
power at higher frequencies.
The full spectrum also includes the nonnegative memory-input
power, with both $S_\phi$ and $R$ determined self-consistently.
The combined dependence of these contributions on motif
strength can produce a nonmonotonic variance,
$V_x=C_x(0)=\int_{-\infty}^{\infty}
S_x(\omega)\,\dd\omega/(2\pi)$,
consistent with the weak fourth-order turnover near
$\rho_{(4,\circ)}=-0.15$
in \cref{fig:cyclic_meanvar_tau_cyclic}(a).


Cyclic motifs therefore shape the variability and temporal
aspects of fluctuations through both the sign and the delay
of recurrent feedback. In the regimes studied, positive
feedback prolongs persistence and concentrates activity
toward lower frequencies, while negative feedback shortens
correlation times and, when sufficiently delayed, can produce
spectral peaks at nonzero frequencies. Increasing cycle order shifts the feedback
to later times and strengthens these frequency-selective
effects. Thus, cyclic motifs provide a structural mechanism
for tuning network dynamics by retaining past activity over
characteristic timescales that depend on cycle length.
\subsection{Coexisting motifs in connectome-derived networks}
\label{subsec:connectome}

So far, different motifs were studied in isolation in order to identify
their individual dynamical effects. This separation is useful for
theoretical understanding, but biological networks are not expected to
be characterized by a single overrepresented motif. Rather, multiple
local structures can coexist within the same neuronal population, and
their dynamical effects can interact through the nonlinear,
self-consistent DMFT closure. A central purpose of the unified theory is
therefore to predict how a given combination of motif statistics is
translated into network dynamics.

\begin{figure*}[t]
\centering
\includegraphics[width=\linewidth]{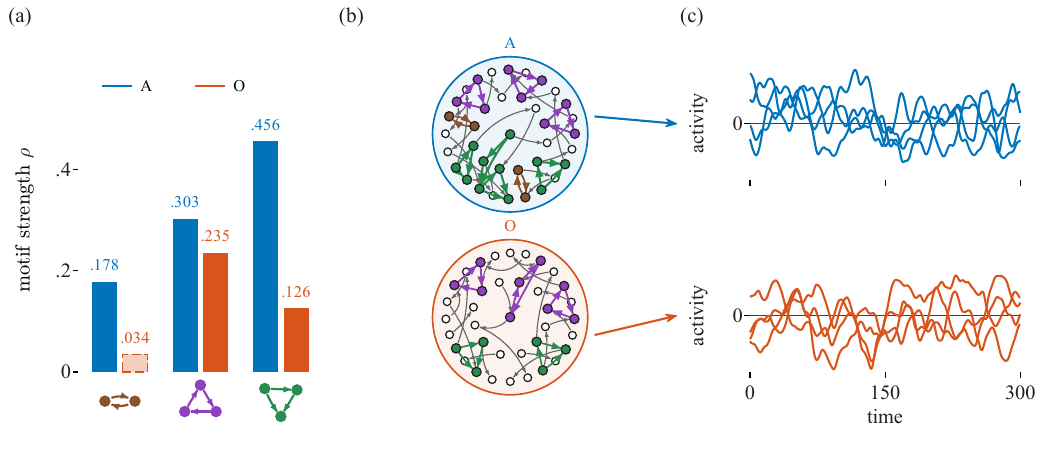}
\caption{
Connectome-derived motif structure and the corresponding network dynamics.
(a) Motif coefficients measured in the axial (\textbf{A}, blue) and oculomotor (\textbf{O}, orange) modules of the zebrafish connectome for reciprocal, third-order cyclic, and transitive motifs. The weak reciprocal motif in module \textbf{O} is neglected throughout the simulations.
(b) Network schematics illustrating the retained motif composition of each module. Reciprocal, third-order cyclic, and transitive motifs are shown in brown, purple, and green, respectively.
(c) Representative stationary activity trajectories generated by the full motif mixture of the axial and oculomotor modules using cavity DMFT at gain $g=1.5$. Four representative single-unit trajectories are shown for each module.
}
\label{fig:bio_structure}
\end{figure*}

We consider the axial (\textbf{A}) and oculomotor (\textbf{O}) modules
of a reconstructed larval zebrafish brainstem connectome, associated
with body and eye movements, respectively~\cite{vishwanathan2024predicting}.
The reported overrepresentation of three-neuron cycles in both
modules~\cite{yang2023cyclic} motivated us to examine how cyclic
motifs interact with transitivity in these circuits.
Using unsigned synapse counts as weights and the normalization in
\cref{eq:motif_moments_unified}, we estimate the reciprocal,
third-order cyclic, and transitive coefficients
(see Sec.~\ref{sec:supp_connectome_methods} of the Supplemental Material):
\begin{equation}
\begin{aligned}
\boldsymbol\rho_{\mathbf A}
&\simeq(0.178,\,0.303,\,0.456),\\
\boldsymbol\rho_{\mathbf O}
&\simeq(0.034,\,0.235,\,0.126)
\\
&\approx(0,\,0.235,\,0.126).
\end{aligned}
\label{eq:bio_motif_profiles}
\end{equation}
These moments of the centered weights enter the DMFT directly,
without subtraction of a null-model expectation. We use the
measured coefficients to parameterize a separate model for each
population. In the \textbf{O} model, we set the small measured reciprocal
coefficient ($\rho_{(2,\circ)}\approx 0.034$) to zero, leaving
only the third-order cyclic term in the memory kernel. \Cref{fig:bio_structure} shows the measured coefficients,
schematics of the retained motifs, and representative activity
generated by the two models.

We use the same gain $g$ for all retained motifs, so the anatomical
data determine their coefficients while $g$ controls the overall
coupling strength. In stationarity, the effective dynamics are
\begin{equation}
\begin{aligned}
(\partial_t+1)x(t)&=\eta(t)+\mathcal M_\circ(t),\\
\mathcal M_\circ(t)&=\int_0^\infty\dd \tau \,M(\tau)\phi(x(t-\tau)),
\end{aligned}
\label{eq:bio_effective_process}
\end{equation}
with deterministic memory kernel
\begin{equation}
M(\tau)=g^2\rho_{(2,\circ)}R(\tau)
+g^3\rho_{(3,\circ)}(R \star R)(\tau).
\label{eq:bio_memory_kernel}
\end{equation}
Here $R$ is the causal output response defined in
\cref{eq:response_definitionsR}, and $\star$ denotes causal convolution.
The zero-mean Gaussian field $\eta$ has covariance
\begin{equation}
Q(\tau)=g^2C(\tau)+T(\tau),
\label{eq:bio_noise_covariance}
\end{equation}
where $C$ is the autocorrelation and $T$ is given by
\cref{eq:transitive_covariance}. Solving the connectome-derived DMFT directly allows us to isolate the selected motif combinations and explore strengths beyond those accessible to our finite-network ensembles, without the additional cumulants that particular matrix constructions can introduce.

\begin{figure}[t]
\centering
\includegraphics[width=\columnwidth]{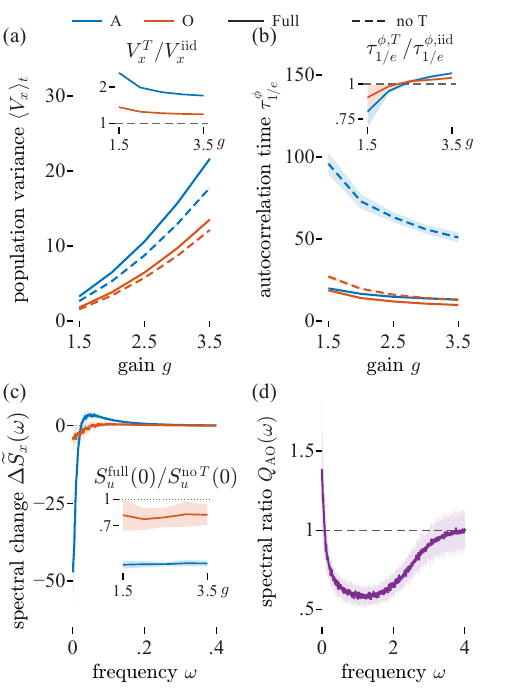}
\caption{
Transitivity changes temporal correlations and spectral
power in connectome-derived networks.
(a) Time-averaged population variance
$\langle V_x\rangle_t$ versus gain $g$ for the axial
(\textbf{A}; blue) and oculomotor (\textbf{O}; orange) populations.
Solid and dashed curves show each full motif mixture
and its no-transitive condition, respectively.
(b) Autocorrelation time $\tau_{1/e}^{\phi}$
for the same conditions.
The insets in (a) and (b) show the corresponding
transitivity-only/i.i.d.\ ratios at the same gain $g$,
$V_x^{T}/V_x^{\mathrm{iid}}$ and
$\tau_{1/e}^{\phi,T}/\tau_{1/e}^{\phi,\mathrm{iid}}$, respectively.
The transitivity-only condition retains the transitive
motif coefficient of the corresponding population while
setting the other motif coefficients to zero.
The horizontal dashed lines denote unity.
(c) Change in the normalized state spectrum at
$g=2.5$,
$\Delta\widetilde S_x=
\widetilde S_x^{\mathrm{full}}-
\widetilde S_x^{\mathrm{no}\,T}$.
Inset: full-to-no-transitivity ratio of the zero-frequency
total-input power,
$S_u^{\mathrm{full}}(0)/S_u^{\mathrm{no}\,T}(0)$,
versus $g$, estimated by integrating the total-input
autocovariance over the common retained lag window.
(d) Ratio of the normalized state spectra
for the full mixtures,
$Q_{\mathbf{AO}}=\widetilde S_x^{\mathbf{A},\mathrm{full}}/\widetilde S_x^{\mathbf{O},\mathrm{full}}$,
at $g=2.5$.
Differences and ratios are computed within matched
realization pairs before averaging.
Throughout, curves show means and shaded regions denote
$\pm1$ sample standard deviation across realizations.
}
\label{fig:bio_context}
\end{figure}

The DMFT solutions reveal distinct dynamics in the two motif mixtures:
the axial population has larger activity variance and longer correlation
times than the oculomotor population. To examine the role of transitivity,
we compare each full mixture of retained motifs with a no-transitive
condition ($\rho_\triangle=0$) at the same gain $g$ and with the same reciprocal and third-order
cyclic coefficients. Throughout the studied gain range, adding
transitivity increases the activity variance but shortens the output
autocorrelation time $\tau_{1/e}^{\phi}$ in both models
[\cref{fig:bio_context}(a--b)].
At $g=2.5$, it also shifts relative spectral weight away from
the slowest fluctuations toward intermediate frequencies
[\cref{fig:bio_context}(c)].

To assess how cyclic structure modifies these effects, we
compare, for each population, a model retaining only its
measured transitive coefficient with an i.i.d.\ reference
at the same gain [\cref{fig:bio_context}(a--b), insets].
Transitivity increases the activity variance in both settings,
with a larger fractional increase in isolation. At the lower
sampled gains ($g\leq 2$), it shortens correlation times both in isolation
and in the mixtures, with stronger shortening in the mixtures.
At the higher gains  ($g \geq 2.5$), transitivity lengthens correlations in
isolation but continues to shorten them in the mixtures.
At $g=2.5$, for example, the axial transitive coefficient
modestly lengthens $\tau_{1/e}^{\phi}$ in isolation and shortens
it by approximately $80 \%$ when added to the axial cyclic motifs.
This reversal demonstrates a nonadditive
interaction between cyclic and transitive motifs.

\begin{figure*}[t]
\centering
\includegraphics[width=\textwidth]{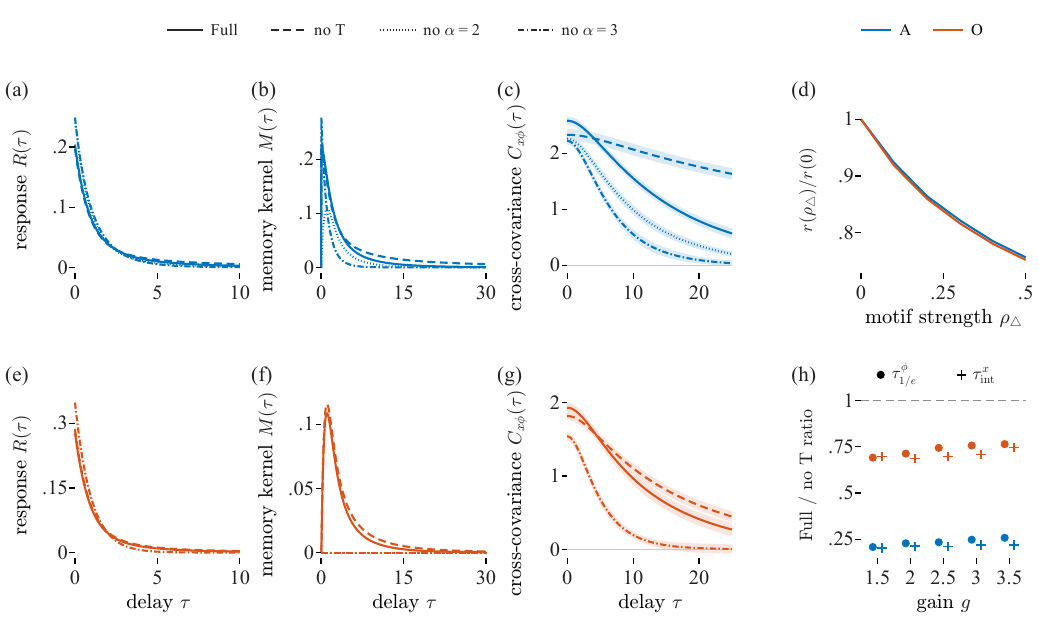}
\caption{
Response, memory, and temporal correlations in
connectome-derived motif mixtures.
(a--c) Stationary response $R(\tau)$,
deterministic memory kernel $M(\tau)$, and state--output
cross-covariance $C_{x\phi}(\tau)$, respectively, for the
axial population (\textbf{A}, blue).
(e--g) Corresponding quantities for the
oculomotor population (\textbf{O}, orange).
These panels use $g=2.5$ and compare the full mixtures with
conditions obtained by removing transitive motifs (no T),
reciprocal motifs (no $\alpha=2$), or third-order cyclic
motifs (no $\alpha=3$).
The reduced \textbf{O} model contains no reciprocal contribution.
(d) Integrated-response ratio
$r(\rho_\triangle)/r(0)$ at $g=2$, with reciprocal and
cyclic coefficients fixed at their respective population values.
(h) Full-to-no-transitivity ratios of the output $1/e$
correlation time $\tau_{1/e}^{\phi}$ (dots) and the integrated
state correlation time $\tau_{\mathrm{int}}^{x}$ (plus signs)
versus gain $g$. The symbols are offset horizontally for
visibility, and the dashed line marks unity.
In the first three columns, curves show means across matched
realizations and shading denotes $\pm1$ sample standard deviation.
Panels (d) and (h) show means of ratios computed within matched
realization pairs before averaging.
}
\label{fig:bio_response_memory}
\end{figure*}

We next examine the variance difference between the full axial
and oculomotor mixtures [\cref{fig:bio_context}(a)] by separating
the contributions of the Gaussian input and cyclic memory in
each model. Multiplying \cref{eq:bio_effective_process} by $x(t)$
and averaging in the stationary state gives
\begin{equation}
V_x
=
C_{x\eta}(0)
+
\int_0^\infty\dd s\,M(s)C_{x\phi}(s).
\label{eq:Vx_connectome}
\end{equation}
Here $C_x(\tau)=\langle x(t)x(t-\tau)\rangle$,
$C_{x\eta}(0)=\langle x(t)\eta(t)\rangle$, and
$C_{x\phi}(\tau)=\langle x(t)\phi(x(t-\tau))\rangle$,
with $V_x=C_x(0)$ in the zero-mean stationary state considered here.
The memory integral is positive in both full mixtures, as
illustrated by the memory kernels $M(\tau)$ and state--output
covariances $C_{x\phi}(\tau)$ in
\cref{fig:bio_response_memory}(b--c) and (f--g).
In addition to the third-order cyclic contribution present in
both models, model \textbf{A} has a positive reciprocal term in its
variance balance. This term partly explains the larger activity
variance in \textbf{A}. The net variance difference also depends
on how the third-order cyclic contribution and $C_{x\eta}(0)$
change self-consistently with motif composition. Within each
model, adding transitivity increases $C_{x\phi}$ at short
delays while reducing its long-delay tail
[\cref{fig:bio_response_memory}(c) and (g)].

The coexistence of increased variance and shorter correlation timescales induced by the addition of transitive motifs can be understood by comparing the total activity power with its zero-frequency spectral density. Writing the total recurrent input as
$u=\eta+\mathcal M_\circ$, we have $S_x(0)=S_u(0)$.
Thus, the integrated state-correlation time is
\begin{equation}
\tau_{\mathrm{int}}^{x}
\equiv
\int_0^\infty\dd\tau\,
\frac{C_x(\tau)}{C_x(0)}
=
\frac{S_u(0)}{2V_x}.
\label{eq:bio_tau_identity}
\end{equation}
The integrated state correlation time shortens when the
zero-frequency input spectral density falls relative to the
activity variance. This relation lets us trace the effect of
adding transitivity to a cyclic background through changes
in these two quantities. Adding transitivity shortens $\tau_{\mathrm{int}}^{x}$ and
$\tau_{1/e}^{\phi}$ in both populations at every sampled gain
[\cref{fig:bio_response_memory}(h)].
Since adding transitivity increases $V_x$,
we next ask whether a decrease in $S_u(0)$ also contributes
to this shortening.

The zero-frequency input power can be decomposed as
\begin{equation}
S_u(0)
=
S_\eta(0)
+
S_{\mathcal M_\circ}(0)
+
J_\circ(0),
\label{eq:bio_input_budget}
\end{equation}
where $J_\circ(0)\equiv
2\operatorname{Re}S_{\eta,\mathcal M_\circ}(0)$ is the cross
term between the Gaussian and memory inputs. Transitivity
contributes directly to the Gaussian input covariance, giving
the spectrum
\begin{equation}
S_\eta(\omega)
=
g^2S_\phi(\omega)
\left[
1+2g\rho_\triangle
\operatorname{Re}\widehat R(\omega)
\right].
\label{eq:bio_spectral_factor}
\end{equation}
The response $R$ that enters the Gaussian input spectrum also
determines the cyclic memory kernel. At zero frequency, the
kernel depends on the integrated response $r$ through
\begin{equation}
\widehat M(0)
=
g^2\rho_{(2,\circ)}r
+
g^3\rho_{(3,\circ)}r^2,
\qquad
r=\widehat R(0).
\label{eq:bio_memory_dc}
\end{equation}
Transitivity can therefore change $S_u(0)$ directly through
the Gaussian input spectrum and indirectly through its effect
on $R$, which can modify cyclic memory even when the cyclic
motif strengths are held fixed.


Indeed, adding transitive motifs to both populations reduces the area and shortens the tail of
$R$ [\cref{fig:bio_response_memory}(a)
and (e)]. To examine how the integrated response changes,
we vary $\rho_\triangle$ at $g=2$, holding the reciprocal and
third-order cyclic motif strengths fixed at their respective  \textbf{A}
and  \textbf{O} values. The integrated response $r=\int_0^\infty\dd t\,R(t)$ decreases
with $\rho_\triangle$ by nearly the same fraction in both populations [\cref{fig:bio_response_memory}(d)].
By \cref{eq:bio_memory_dc}, this reduction in $r$ weakens the
zero-frequency memory in both populations. In  \textbf{A}, the reciprocal
term scales as $r$ and the third-order cyclic term as $r^2$.
Only the quadratic term is present in the \textbf{O} model. The same fractional
decrease in $r$ therefore produces a larger fractional decrease
in $\widehat M(0)$ in  \textbf{O} than in  \textbf{A}. Note that \cref{fig:bio_response_memory}(d) compares the fractional changes in integrated
response at equal transitive strength, whereas \cref{fig:bio_response_memory}(h) shows the
timescale changes at each population's measured transitive strength
($\rho_\triangle=0.456$ in  \textbf{A} and $\rho_\triangle=0.126$ in  \textbf{O}).

We relate the cross term $J_{\circ}(0)$ to the integrated memory by applying Gaussian integration
by parts to the correlation between the neuronal output and
the Gaussian input (see Sec.~\ref{sec:supp_stationary_spectral} of the Supplemental Material). This gives
\begin{equation}
\begin{aligned}
\frac{J_\circ(0)}{S_\eta(0)}
&=2r\widehat M(0)\\
&=2g^2\rho_{(2,\circ)}r^2
 +2g^3\rho_{(3,\circ)}r^3.
\end{aligned}
\label{eq:bio_cross_power}
\end{equation}
In both populations, the decrease in $r$ therefore weakens the
constructive cross term relative to the Gaussian input power.
The net change in $S_u(0)$ also depends on the absolute
Gaussian and memory-input powers, which vary self-consistently
with motif composition.

The full-to-no-transitivity ratios show a reduction in
zero-frequency input power, $S_u(0)$, in both populations
[\cref{fig:bio_context}(c), inset], while the activity variance
increases [\cref{fig:bio_context}(a)].
Therefore, both changes reduce the integrated state correlation
time $\tau_{\mathrm{int}}^{x}$ through
\cref{eq:bio_tau_identity}.
Since the total activity power
$V_x=\int_{-\infty}^{\infty}S_x(\omega)\,\dd\omega/(2\pi)$
increases while $S_x(0)=S_u(0)$ decreases, power must increase
over some range of nonzero frequencies. At $g=2.5$, the
differences between the normalized state spectra show that
relative power increases at intermediate frequencies. This
enhancement is larger and peaks at a lower frequency in  \textbf{A}
than in  \textbf{O} [\cref{fig:bio_context}(c)].

The axial and oculomotor populations differ both in how transitivity
redistributes spectral power and in the spectral profiles of
their full motif mixtures. To compare these profiles independently
of the difference in activity variance, we take the ratio of
the normalized state spectra at $g=2.5$
[\cref{fig:bio_context}(d)],
\begin{equation}
Q_{\mathbf{AO}}(\omega)=
\frac{\widetilde S_x^{\mathrm{ \mathbf{A},full}}(\omega)}
     {\widetilde S_x^{\mathrm{ \mathbf{O},full}}(\omega)},
\label{eq:bio_full_spectral_ratio}
\end{equation}
where each spectrum is normalized by its total power.
At the lowest frequencies, $Q_{ \mathbf{A} \mathbf{O}}(\omega)>1$,
indicating that these frequencies carry a larger fraction of
the total activity power in  \textbf{A} than in  \textbf{O}. The ratio falls below
unity at intermediate frequencies, where  \textbf{O} has relatively more
power, and rises toward unity at the upper end of the plotted
range. 


Taken together, these results show that the dynamical effect of a motif cannot in general be inferred from its action in isolation. At the lower gains studied, transitivity shortens output correlation times more strongly in the connectome-derived mixtures than in isolation. At higher gains, it lengthens correlations in isolation but shortens them in both mixtures. In these mixtures, transitivity modifies the covariance of the Gaussian input and reduces the integrated response, thereby weakening the memory generated by cyclic motifs. The increase in activity variance is accompanied by a decrease in zero-frequency input power and a redistribution of spectral weight across frequencies.

Although transitivity shortens correlations in both population models, their full motif mixtures produce distinct temporal and spectral dynamics. At each sampled gain, the axial model has a larger activity variance and longer output correlation times than the oculomotor model. At $g=2.5$, its memory kernel also has a longer tail, and slow fluctuations account for a larger fraction of its activity variance. Thus, the motif statistics measured in the two populations predict differences in activity variance, output correlation times, and spectral shape.


\section{Discussion}
\label{sec:discussion}
Connecting local network structure to collective dynamics requires understanding how individual motifs act and how their effects change when they coexist. Here, we derived a unified dynamical mean-field theory that addresses both questions, relating motif topology to distinct dynamical mechanisms and capturing their self-consistent interplay.

Across the motif families studied, we identify three distinct mechanisms: collective fluctuations, modifications of the stochastic input covariance, and retarded self-interactions. In the stationary chaotic regimes studied here, the collective fields generated by open motifs continue to fluctuate as $N\to\infty$, so the theory describes a distribution of collective histories. Convergent structure produces fluctuations in the population variance, while divergent structure produces fluctuations in the population mean and a nonvanishing average cross-covariance between neuronal outputs. The distinction between the other two mechanisms is apparent even for motifs with the same number of synapses. In a transitive triangle, activity from the same source reaches a neuron along both a direct and an indirect path, encoding propagation history in the temporal covariance of its input. In a three-cycle, activity returns to its source, so the neuron's own past output contributes to its present input through an explicit memory kernel (see \cref{tab:motif_summary_compact} for a summary).

These mechanisms have markedly different consequences for temporal dynamics. Cyclic motifs generally produce substantially larger changes in correlation times than open or isolated transitive motifs, and these correlation times become more sensitive to motif strength as cycle order increases. Higher-order cycles also shift recurrent feedback toward longer delays. By comparison, open motifs generate pronounced
collective fluctuations with only modest changes in the typical
correlation time, while isolated transitive motifs primarily reshape
fluctuation amplitudes and spectral weight. Their effects on
correlation time are modest for positive or weakly negative
transitivity, but strong negative transitivity can substantially
shorten correlations.

The unified framework also shows that the dynamical effects of coexisting motifs are not generally additive. In the connectome-derived mixtures, the presence of transitive motifs leads to changes in output correlation timescale that, depending on gain, can be substantially stronger than or opposite in direction to those observed in isolation. This interplay arises because transitivity modifies the stochastic input covariance and, through the neuronal response, also weakens the memory generated by cyclic motifs. Capturing these interactions therefore requires treating the coexisting motifs within a single self-consistent theory.

The mechanisms revealed by the theory suggest possible functional
roles for local connectivity structure. The feedback generated by cyclic motifs could widen or narrow the time window over which successive inputs influence neuronal activity together. The connectome-derived models suggest that transitive motifs could fine-tune this window through their effect on that feedback. At the population
level, the common activity component generated by divergent
structure could coordinate fluctuations across neurons and set
a floor on the variability of downstream readouts that average
over them. For example, in a model of the songbird vocal circuit,
shared premotor input correlates the firing of motor neurons,
producing fluctuations in the drive to vocal muscles that could
support motor exploration~\cite{darshan2017canonical}. In
convergent networks, fluctuations in population variance may
modulate output sensitivity through changes in saturation, with
stronger saturation reducing local sensitivity even when mean
activity remains near zero.

The theory also provides a direct route from measured connectivity to testable dynamical predictions. Comparing predicted population observables with those measured in neural recordings would test how well local motif statistics capture the collective dynamics of a circuit. Conversely, joint measurements of spontaneous activity and network responses may help constrain the underlying motif statistics. If different motif profiles produce similar spontaneous fluctuations, their responses to weak perturbations could help distinguish them.

Here we focused primarily on stationary chaotic dynamics, which allowed
the distinct effects of the motif classes to be isolated within a common
dynamical regime. More broadly, the same motif-dependent dynamical
mechanisms are expected to reshape the boundaries between dynamical
states, including nontrivial fixed points, oscillatory regimes, and
potentially more complex multistable or glassy dynamics \cite{sherf2025chaos,sherf2026complexity,berlemont2022glassy,yang2026nonlinear}. An open theoretical problem is to map this broader phase structure and determine how coexistence of different motif classes shapes transitions between these states.

The present theory describes a single densely connected population without distinguishing excitatory and inhibitory neurons. Extending it to sparse circuits with distinct cell types and interacting populations could allow closer comparisons with neural recordings and reveal new dynamical regimes. Such models could clarify how a motif’s dynamical effect depends on the cell types it connects and whether it lies within one population or spans several.

Finally, our theory reveals a precise form of \emph{universality}. At leading order in the large-$N$ limit, the effective dynamics depend only on the connectivity cumulants whose contributions survive in the action. Ensembles sharing these cumulants therefore generate the same effective DMFT description, even when their microscopic weight distributions differ. For neural circuits, the immediate question is which features of synaptic connectivity must be measured to predict collective dynamics. Extending this approach to other disordered systems could reveal whether this universality principle holds more broadly and whether the same local connectivity motifs play similar dynamical roles.


\bibliographystyle{apsrev4-2}
\bibliography{MainPaper}

\clearpage
\setcounter{section}{0}\setcounter{equation}{0}
\setcounter{figure}{0}\setcounter{table}{0}
\renewcommand{\thesection}{S\arabic{section}}
\renewcommand{\theequation}{S\arabic{equation}}
\renewcommand{\thefigure}{S\arabic{figure}}
\renewcommand{\thetable}{S\arabic{table}}
\renewcommand{\thealgorithm}{S\arabic{algorithm}}
\renewcommand{\theHsection}{S\arabic{section}}
\renewcommand{\theHequation}{S\arabic{equation}}
\renewcommand{\theHfigure}{S\arabic{figure}}
\renewcommand{\theHtable}{S\arabic{table}}

\onecolumngrid
\begin{center}
{\large\bfseries Supplemental Material for ``A Unified Dynamical Mean-Field
Theory for Local Structures in Random Neural Networks''}
\end{center}
\twocolumngrid

\begin{table}[t]
\centering
\caption{
Frequently used notation.
When an open motif is present, local effective-process averages are taken with the collective history held fixed.
}
\label{tab:supp_notation}
\small
\renewcommand{\arraystretch}{1.12}
\setlength{\tabcolsep}{4pt}
\begin{tabular}{@{}ll@{}}
\toprule
\textbf{Symbol} & \textbf{Meaning} \\
\midrule
$N$, $g$
& Network size and coupling gain \\

$W_{ij}$
& Synaptic weight from $j$ to $i$ \\

$x$, $\phi(x)$
& Neuronal state and neuronal output \\

$\rho_{\mathrm{conv}}$, $\rho_{\mathrm{div}}$
& Convergent and divergent motif strengths \\

$\rho_\triangle$, $\rho_{(\alpha,\circ)}$
& Transitive and cyclic motif strengths \\

$\alpha$
& Cycle order \\

$U$
& Quenched Gaussian coefficient \\

$Y$, $S$
& Convergent and divergent collective fields \\

$\eta$
& Gaussian input \\

$Q$
& Gaussian input covariance \\

$m$
& Mean neuronal output \\

$C$
& Uncentered output correlation \\

$G_U$
& Trajectory state response \\

$R$
& Averaged output response \\

$M$
& Cyclic memory kernel \\

$T$
& Transitive covariance contribution \\

$\mu$
& Mean transfer-function slope \\

$\bar x_N$, $V_{x,N}$
& Population state mean and variance \\

$S_x$, $S_\phi$
& State spectrum and output spectrum \\

$\tau_{1/e}^{\phi}$ & Output autocorrelation time (first $1/e$ crossing) \\
$\tau_{\mathrm{int}}^{x}$ & Integrated state autocorrelation time \\
\midrule
$\langle\cdot\rangle_W$
& Average over connectivity ensemble \\

$\langle\cdot\rangle_\eta$
& Average over Gaussian input \\


$\langle\cdot\rangle_{U,x^0,\eta}$
& Local effective-process average \\

$\langle\cdot\rangle_t$
&  Average over time \\
\bottomrule
\end{tabular}
\end{table}

\section{DMFT derivation}
\label{sec:derivation}

\subsection{Overview}
Dynamical mean-field theory (DMFT) provides a way to study collective dynamics in systems with many interacting degrees of freedom. Here, it replaces $N$ coupled neuronal equations by an effective stochastic process for a representative neuron, together with conditions that determine its statistics. This reduction relies on the statistical equivalence of neurons in the network ensemble, even though their individual trajectories differ within a realization.
 The combined influence of the other neurons on the representative neuron is realized by a fluctuating input and, when required, a feedback term that depends on the neuron's past activity. The effective process generates the correlation and response functions that determine this input and feedback. This self-consistency closes the description without tracking all neurons individually.

We begin at finite $N$ by writing a path integral over the possible activity traces $x_i(t)$ of all $N$ neurons. We enforce each neuron's equation of motion at every time using a delta-function constraint. For fixed weights and initial conditions, these constraints select the set of $N$ activity traces generated by the coupled equations, i.e., the solutions of the finite-size equations for the dynamics. Writing the constraints in exponential form collects all dependence on the synaptic weights into a single factor. We can then average this factor over connectivity while holding the candidate paths fixed. This expresses the influence of connectivity through its joint cumulants without first solving the dynamics of each network realization.

Introducing population correlation and response functions allows the path integral to factorize over neurons. The exponent of the remaining integral scales with $N$, so its leading behavior is determined by a saddle point whose equations give the self-consistency conditions. Under the scaling assumptions used here, these conditions depend only on the surviving connectivity cumulants, providing the basis for the universality discussed in the main text. Around a regular saddle point, fluctuations of population averages about their predicted values vanish as $N$ grows. For open motifs, this self-averaging holds at a prescribed collective history, while the collective field itself can remain random as $N\to\infty$. We therefore retain its fluctuations and determine the distribution of physical histories by requiring the field to equal the collective output it generates.


\subsection{Generating functional}
\label{sec:supp_generating_functional}
The dynamics follow the rate model
\begin{equation}
\begin{aligned}
(\partial_t+1)x_i(t)
&=\sum_{j\ne i}W_{ij}\phi(x_j(t))+h_i(t),\\
x_i(0)&=x_i^0.
\end{aligned}
\label{eq:supp_driven_network}
\end{equation}
We set $W_{ii}=0$ and use $h_i(t)$ as a weak perturbation to measure the neuronal response. All motif families enter through the joint distribution $P_N(W)$ of the connectivity matrix. 
We take the initial states to be independent draws from a normalized
distribution $p_0$, and write
$P_0(\mathbf x^0)=\prod_i p_0(x_i^0)$. 
Let $\langle\cdot\rangle_0$ denote the average over initial
conditions at fixed $W$ and prescribed input $h$, and let
$\phi_i(t)=\phi(x_i(t))$. Henceforth, we suppress the subscript
$0$, and bare angular
brackets denote this initial-condition average.

Next, we introduce sources
$\psi_i(t)$ coupled to the neuronal outputs and define the
generating functional
\begin{equation}
Z_W[\psi,h]
=
\left\langle
\exp\left[
\sum_i\int_0^T dt\,\psi_i(t)\phi_i(t)
\right]
\right\rangle .
\label{eq:supp_Z_definition}
\end{equation}
We use the sources $\psi$ to generate the observables
\begin{equation}
\begin{aligned}
\left.\frac{\delta Z_W}{\delta\psi_i(t)}\right|_{\psi=0}
&=\langle\phi_i(t)\rangle,\\
\left.\frac{\delta^2 Z_W}
{\delta\psi_i(t)\delta\psi_j(s)}\right|_{\psi=0}
&=\langle\phi_i(t)\phi_j(s)\rangle.
\end{aligned}
\label{eq:supp_source_moments}
\end{equation}
At $\psi=0$, the exponential equals one. Since $P_0$ is
normalized, it follows that
\begin{equation}
Z_W[0,h]=1
\label{eq:supp_Z_normalization}
\end{equation}
for every $W$ and $h$.

Using the standard Martin--Siggia--Rose--Janssen--De Dominicis
(MSRJD) construction \cite{martin1973statistical,janssen1976lagrangean,de1978dynamics}, the generating functional can be written as 
\begin{equation}
\begin{aligned}
Z_W[\psi,h]
={}&
\int\mathcal D_0[x,\widetilde x]\,
e^{-\mathcal S_W[x,\widetilde x;h]}\\
&\times
\exp\left[
\sum_i\int_0^Tdt\,
\psi_i(t)\phi_i(t)
\right].
\end{aligned}
\label{eq:supp_Z_path_integral}
\end{equation}
Here $\widetilde x_i(t)$ is an auxiliary response field.
Integrating this field along the imaginary axis enforces the
equation of motion for neuron $i$. The action is
\begin{equation}
\begin{aligned}
\mathcal S_W
={}&
\sum_i\int_0^Tdt\,
\widetilde x_i(t)
\left[(\partial_t+1)x_i(t)-h_i(t)\right]\\
&-\sum_{i\ne j}\int_0^Tdt\,
\widetilde x_i(t)W_{ij}\phi_j(t).
\end{aligned}
\label{eq:supp_network_action}
\end{equation}
Here
\begin{equation}
\int\mathcal D_0[x,\widetilde x]\,(\cdots)
\equiv
\int d\mathbf x^0\,P_0(\mathbf x^0)
\int_{\mathbf x(0)=\mathbf x^0}
\mathcal D x\,\mathcal D\widetilde x\,(\cdots).
\label{eq:supp_path_measure}
\end{equation}
Henceforth, we remove the zero notation from $\mathcal D_0$, and $\mathcal D$ includes integration over initial conditions. At $\psi=0$ we denote the
corresponding normalized path average by
\begin{equation}
\langle A[x,\widetilde x]\rangle_{\mathcal S_W}
\equiv
\int\mathcal D[x,\widetilde x]\,
A[x,\widetilde x]\,
e^{-\mathcal S_W[x,\widetilde x;h]},
\label{eq:supp_path_average}
\end{equation}
which is normalized by Eq.~\eqref{eq:supp_Z_normalization}.

The response field is directly related to the physical response.
We define
\begin{equation}
G_{ij}(t,s)
=
\frac{\delta x_i(t)}{\delta h_j(s)},
\label{eq:supp_trajectory_response}
\end{equation}
where the derivative is taken at fixed $W$ and $\mathbf x^0$.
Since $-\delta\mathcal S_W/\delta h_j(s)=\widetilde x_j(s)$,
differentiating $Z_W$ with respect to the output source $\psi_i(t)$ and
the perturbation $h_j(s)$ gives
\begin{equation}
\begin{aligned}
\left.\frac{\delta^2 Z_W}
{\delta\psi_i(t)\delta h_j(s)}\right|_{\psi=0}
&=
\langle\phi_i(t)\widetilde x_j(s)
\rangle_{\mathcal S_W}\\
&=
\left\langle
\phi'(x_i(t))G_{ij}(t,s)
\right\rangle .
\end{aligned}
\label{eq:supp_response_insertion}
\end{equation}
Causality gives $G_{ij}(t,s)=0$ for $t<s$, and a unit impulse
in $h_j$ at time $s$ gives $G_{ij}(s^+,s)=\delta_{ij}$.

\subsection{Connectivity average and cumulant expansion}
\label{sec:supp_connectivity_average}

The quenched disorder is contained entirely in the connectivity-dependent
part of the action. Defining
\begin{equation}
\mathcal B_{ij}
=
\int_0^Tdt\,
\widetilde x_i(t)\phi_j(t),
\label{eq:supp_edge_functional}
\end{equation}
we have
$\mathcal S_W=\mathcal S_0-\sum_{i\ne j}W_{ij}\mathcal B_{ij}$,
where $\mathcal S_0$ is independent of $W$. We denote averages over the connectivity ensemble $P_N(W)$ by
\begin{equation}
\langle A(W)\rangle_W
=
\int dW\,P_N(W)A(W).
\end{equation}
The disorder-averaged generating functional is therefore
\begin{equation}
\begin{aligned}
\overline  Z[\psi,h]
&\equiv\langle Z_W[\psi,h]\rangle_W\\
&=\int\mathcal D[x,\widetilde x]\,
e^{-\mathcal S_0+\sum_i\int_0^Tdt\,\psi_i\phi_i}\\
&\qquad\times
\left\langle
e^{\sum_{i\ne j}W_{ij}\mathcal B_{ij}}
\right\rangle_W .
\end{aligned}
\label{eq:supp_joint_disorder_average}
\end{equation}

To average over the disorder in the connectivity, we write the cumulant-generating functional as a formal series in the edge variables $\mathcal B_{ij}$,
\begin{equation}
\begin{aligned}
\mathcal K[\mathcal B]
&\equiv
\log\left\langle
e^{\sum_{i\ne j}W_{ij}\mathcal B_{ij}}
\right\rangle_W\\
&=
\sum_{n\ge2}\frac{1}{n!}
\sum_{e_1,\ldots,e_n}
\kappa(e_1,\ldots,e_n)
\prod_{a=1}^n\mathcal B_{e_a},
\end{aligned}
\label{eq:supp_cumulant_expansion}
\end{equation}
where $e_a=(i_a,j_a)$ denotes an off-diagonal directed edge and
$\kappa(e_1,\ldots,e_n)$ is the corresponding connected cumulant under
the disorder average $\langle\cdot\rangle_W$. The first cumulant vanishes because
$\langle W_{ij}\rangle_W=0$.

For example, for independent couplings with variance $g^2/N$,
\begin{equation}
\kappa\!\left((i,j),(k,l)\right)
=
\left\langle W_{ij}W_{kl}\right\rangle_W
=
\frac{g^2}{N}\delta_{ik}\delta_{jl},
\end{equation}
which gives
\begin{equation}
\mathcal K^{(2)}
=
\frac{g^2}{2N}
\sum_{i\ne j}\mathcal B_{ij}^2 .
\end{equation}
Convergent structure introduces the additional covariance
\begin{equation}
\kappa\!\left((i,j),(i,k)\right)
=
\left\langle W_{ij}W_{ik}\right\rangle_W
=
\frac{g^2\rho_{\rm conv}}{N},
\qquad j\ne k,
\end{equation}
and therefore couples edge functionals sharing the same postsynaptic
neuron. Similarly, the transitive third-order motif is specified by
\begin{equation}
\kappa\!\left((i,j),(j,k),(i,k)\right)
=
\left\langle W_{ij}W_{jk}W_{ik}\right\rangle_W
=
\frac{g^3\rho_\triangle}{N^2},
\end{equation}
for distinct $i,j,k$, and contributes
\begin{equation}
\mathcal K^{(\triangle)}
=
\frac{g^3\rho_\triangle}{N^2}
\sum_{i,j,k}^{\rm distinct}
\mathcal B_{ij}\mathcal B_{jk}\mathcal B_{ik}.
\end{equation}
Here the $3!$ permutations of the three edges cancel the factor $1/3!$
in Eq.~\eqref{eq:supp_cumulant_expansion}.

Collecting the retained connectivity cumulants gives
\begin{equation}
\begin{aligned}
\mathcal K[\mathcal B]
={}&
\frac{\sigma^2}{2N}
\sum_{i\ne j}\mathcal B_{ij}^2\\
&+\frac{g^2\rho_{\rm conv}}{2N}
\sum_i
\left(\sum_{j\ne i}\mathcal B_{ij}\right)^2\\
&+\frac{g^2\rho_{\rm div}}{2N}
\sum_j
\left(\sum_{i\ne j}\mathcal B_{ij}\right)^2\\
&+\frac{g^3\rho_\triangle}{N^2}
\sum_{i,j,k}^{\rm distinct}
\mathcal B_{ij}\mathcal B_{jk}\mathcal B_{ik}\\
&+\sum_{\alpha\ge2}
\frac{g^\alpha\rho_{(\alpha,\circ)}}
{\alpha N^{\alpha-1}}
\sum_{i_1,\ldots,i_\alpha}^{\rm distinct}
\prod_{a=1}^{\alpha}
\mathcal B_{i_a i_{a+1}},
\end{aligned}
\label{eq:supp_expanded_cumulant_functional}
\end{equation}
where $i_{\alpha+1}=i_1$. The factor $1/\alpha$ accounts for
the $\alpha$ choices of starting vertex for the same directed
cycle. We assume that the omitted cumulant contributions are
collectively negligible at the orders retained below. We define
\begin{equation}
\sigma^2
\equiv
g^2(1-\rho_{\rm conv}-\rho_{\rm div}).
\end{equation}

Thus, the disorder average can be written as follows
\begin{equation}
e^{-\mathcal S_0}
\left\langle
e^{\sum_{i\ne j}W_{ij}\mathcal B_{ij}}
\right\rangle_W
=
e^{-\mathcal S_0+\mathcal K[\mathcal B]},
\end{equation}
where the disorder-averaged action is
\begin{equation}
\mathcal S_{\rm av}
=
\mathcal S_0-\mathcal K[\mathcal B].
\label{eq:supp_average_action_definition}
\end{equation}
For compactness, we define the motif action functionals by
\begin{equation}
\begin{aligned}
\mathcal S_{\rm i.i.d.}
&=-\frac{1}{2N}\sum_{i\ne j}\mathcal B_{ij}^2,\\
\mathcal S_{\rm conv}
&=-\frac{1}{2N}\sum_i
\left(\sum_{j\ne i}\mathcal B_{ij}\right)^2,\\
\mathcal S_{\rm div}
&=-\frac{1}{2N}\sum_j
\left(\sum_{i\ne j}\mathcal B_{ij}\right)^2,\\
\mathcal S_\triangle
&=-\frac{1}{N^2}
\sum_{i,j,k}^{\rm distinct}
\mathcal B_{ij}\mathcal B_{jk}\mathcal B_{ik},\\
\mathcal S_{(\alpha,\circ)}
&=-\frac{1}{\alpha N^{\alpha-1}}
\sum_{i_1,\ldots,i_\alpha}^{\rm distinct}
\prod_{a=1}^{\alpha}
\mathcal B_{i_a i_{a+1}} .
\end{aligned}
\label{eq:supp_motif_action_functionals}
\end{equation}
Using these definitions, we express the average action as 
\begin{equation}
\begin{aligned}
\mathcal S_{\mathrm{av}}
={}&\mathcal S_0+\sigma^2\mathcal S_{\mathrm{i.i.d.}}\\
&+g^2\rho_{\mathrm{conv}}\mathcal S_{\mathrm{conv}}
+g^2\rho_{\mathrm{div}}\mathcal S_{\mathrm{div}}\\
&+g^3\rho_\triangle\mathcal S_\triangle
+\sum_{\alpha\ge2}g^\alpha\rho_{(\alpha,\circ)}
\mathcal S_{(\alpha,\circ)} .
\end{aligned}
\label{eq:supp_unified_connectivity_action}
\end{equation}
The same-edge terms contained in the convergent and divergent squares
contribute to the single-edge variance. With the definition of
$\sigma^2$ above, their combined contribution gives
\[
\frac{\sigma^2+g^2\rho_{\rm conv}+g^2\rho_{\rm div}}{N}
=
\frac{g^2}{N},
\]
so the total variance of every off-diagonal coupling remains $g^2/N$.



Note that Eq.~\eqref{eq:supp_expanded_cumulant_functional} also makes
the universality of the large-$N$ theory explicit. The connectivity
distribution enters the dynamical action only through its cumulants.
Consequently, the leading large-$N$ dynamics are determined by those
connectivity cumulants whose contracted contributions survive in the action as $N\to\infty$. Different connectivity ensembles sharing these leading cumulants
therefore generate the same leading DMFT, provided that the aggregate
contribution of all remaining cumulants is negligible at the orders retained. We highlight that universality here has two levels: Without open motifs, self-averaging population observables have the same deterministic limits across such ensembles. With open motifs, collective fluctuations can persist, so the corresponding population observables have the same limiting distributions across these ensembles, even though their values can differ between realizations.





Before taking the large-$N$ limit, we make the shared open-motif
components explicit by rewriting the squared row and column sums
in $\mathcal S_{\rm conv}$ and $\mathcal S_{\rm div}$ as Gaussian
averages.
With the covariance normalization used here, covariance
positivity requires
$\rho_{\rm conv},\rho_{\rm div}\geq-1/(N-2)$.
This lower bound approaches zero as $N\to\infty$, so fixed open-motif
strengths must be nonnegative in the large-$N$ limit. Define
\begin{equation}
A=g\sqrt{\rho_{\rm conv}},
\qquad
B=g\sqrt{\rho_{\rm div}}.
\end{equation}
Introducing independent standard Gaussian coefficients $U_i$ and
$V_j$ gives
\begin{equation}
\begin{aligned}
e^{-A^2\mathcal S_{\rm conv}}
&=\left\langle
\exp\left[
\frac{A}{\sqrt N}\sum_{i\ne j}U_i\mathcal B_{ij}
\right]\right\rangle_U,\\
e^{-B^2\mathcal S_{\rm div}}
&=\left\langle
\exp\left[
\frac{B}{\sqrt N}\sum_{i\ne j}V_j\mathcal B_{ij}
\right]\right\rangle_V.
\end{aligned}
\label{eq:supp_open_gaussian_identity}
\end{equation}
Thus, averaging the random coefficients $U_i$ and $V_j$ recovers the open-motif
action terms defined above.

In this representation, the off-diagonal connectivity is
\begin{equation}
W_{ij}=J_{ij}+
\begin{cases}
AU_i/\sqrt N, & \text{convergent structure},\\
BV_j/\sqrt N, & \text{divergent structure},
\end{cases}
\qquad i\ne j.
\label{eq:supp_open_representation}
\end{equation}
The coefficients are fixed throughout the dynamics: $U_i$ is shared
by all incoming connections of neuron $i$, whereas $V_j$ is shared
by all outgoing connections of neuron $j$. The matrix $J$ is
independent of these coefficients and carries the residual variance
$\sigma^2/N$ and the retained transitive and cyclic cumulants.
The Gaussian components introduce no higher connected cumulants.
When the off-diagonal entries of $J$ are i.i.d.\ Gaussian, the
resulting pure open-motif ensemble is jointly Gaussian and is
therefore uniquely specified by its zero mean and covariance.

The shared connectivity components generate the collective fields
\begin{equation}
Y_N(t)=\frac{1}{\sqrt N}\sum_j\phi_j(t),
\qquad
S_N(t)=\frac{1}{\sqrt N}\sum_jV_j\phi_j(t).
\end{equation}
The convergent input is therefore $AU_iY_N(t)$, with a
neuron-dependent coefficient, whereas the divergent input is
$BS_N(t)$, common to all neurons, where the self-coupling
correction will be addressed below. In the finite-size networks, these fields are computed from the evolving
network activity. Their initial values and subsequent histories are
determined by the realization of the connectivities and the initial
conditions.

For the unified derivation, we compactly write both cases as
\begin{equation}
\begin{aligned}
W_{ij}&=J_{ij}+\frac{u_iv_j}{\sqrt N},\qquad i\ne j,\\
H_N(t)&=\frac{1}{\sqrt N}\sum_jv_j\phi_j(t).
\end{aligned}
\label{eq:supp_open_field_definition}
\end{equation}
with
\begin{equation}
(u_i,v_i,H_N)=
\begin{cases}
(AU_i,1,Y_N), & \text{convergence},\\
(B,V_i,S_N), & \text{divergence}.
\end{cases}
\label{eq:supp_open_coefficients}
\end{equation}
Both coupling amplitudes enter through $u_i$, so the leading structured
input $u_iH_N$ is $AU_iY_N$ for convergence and $BS_N$ for divergence.
In the present single-population closure, we retain at most one open
family, $\rho_{\rm conv}\rho_{\rm div}=0$. When
$\rho_{\rm conv}=\rho_{\rm div}=0$, we recover $W=J$.
This restriction avoids a scaling issue. A common divergent input
can generate an order-one population-mean output $\bar\phi_N(t)$.
Since $Y_N(t)=\sqrt N\,\bar\phi_N(t)$, the convergent input would
then grow as $\sqrt N$ for fixed $A$, see discussion in Sec.~\ref{sec:supp_open_scaling}. Possible resolutions allowing coexistence include weaker
motif scaling or a multi-population architecture whose coupling
structure avoids this amplification.


The absence of self-coupling requires particular care for open motifs.
Since $H_N$ includes the contribution from neuron $i$, enforcing
$W_{ii}=0$ requires subtracting the self-term contained in $u_iH_N$:
\begin{equation}
\begin{aligned}
\sum_{j\ne i}W_{ij}\phi_j
={}&\sum_{j\ne i}J_{ij}\phi_j
+u_iH_N\\
&-\frac{u_iv_i}{\sqrt N}\phi_i.
\end{aligned}
\label{eq:supp_open_input_exact}
\end{equation}
At fixed collective history, the last term is $O(N^{-1/2})$ and
vanishes from the leading single-neuron equation. Its collective
effect, however, need not vanish. The chain rule gives
\[
\dot H_N
=\frac1{\sqrt N}\sum_i v_i\phi'(x_i)\dot x_i.
\]
Thus, at the same instantaneous network state, removing the structured
diagonal changes the collective drift by
\begin{equation}
\begin{aligned}
\Delta_{\mathrm{diag}}\dot H_N
&=\frac1{\sqrt N}\sum_i v_i\phi'(x_i)
\left(-\frac{u_iv_i}{\sqrt N}\phi_i\right)\\
&=-\frac1N\sum_i
u_iv_i^2\phi'(x_i)\phi_i.
\end{aligned}
\label{eq:supp_diagonal_collective_contribution}
\end{equation}
In the stationary chaotic regime, this term can remain $O(1)$, and alter the collective dynamics,
therefore, modifying neuronal dynamics through the self-consistent
feedback $u_iH_N$. By contrast, the corresponding diagonal
corrections in the cyclic and transitive terms are negligible.


\subsection{Order parameters and saddle-point derivation}
\label{sec:supp_large_N_closure}
Here, we identify the order parameters of the dynamics so that we can decouple the neuronal path integrals and then evaluate the resulting extensive action
at its large-$N$ saddle.
For open motifs, we retain the collective-field integral, whose
fluctuations are determined in the next subsection. Using the motif functionals in
Eq.~\eqref{eq:supp_motif_action_functionals}, we start from
\begin{equation}
\begin{aligned}
\overline Z[\psi,h]
=&\int\mathcal D[x,\widetilde x]\,
\exp\Bigg\{-\mathcal S_0
-\sigma^2\mathcal S_{\rm i.i.d.}\\
&-A^2\mathcal S_{\rm conv}
-B^2\mathcal S_{\rm div}\\
&-g^3\rho_\triangle\mathcal S_\triangle
-\sum_{\alpha\ge2}g^\alpha\rho_{(\alpha,\circ)}
\mathcal S_{(\alpha,\circ)}\\
&+\sum_i\int dt\,\psi_i(t)\phi_i(t)\Bigg\},
\end{aligned}
\label{eq:supp_saddle_starting_functional}
\end{equation}
where $\overline Z=\langle Z_W\rangle_W$.

Using Eq.~\eqref{eq:supp_open_gaussian_identity}, we first
express the open-motif factors as averages over the
coefficients $u_i,v_i$.
The open-motif input $u_iH_N$ couples each neuron to the population
output. To separate the neuronal integrals, we impose $H=H_N$ using the Fourier representation of the functional delta, with $\widehat H$ integrated along the imaginary axis and normalization absorbed into the measure:
\begin{equation}
\begin{aligned}
1={}&\int\mathcal DH\,\mathcal D\widehat H\,
\exp\Bigg\{-\int_0^Tdt\,\widehat H(t)\\
&\qquad\times\left[H(t)-\frac1{\sqrt N}
\sum_i v_i\phi_i(t)\right]\Bigg\}.
\end{aligned}
\label{eq:supp_collective_constraint}
\end{equation}
This identity replaces
$u_iH_N$ by the specified input $u_iH$ while retaining the
self-coupling subtraction in Eq.~\eqref{eq:supp_open_input_exact}.
At fixed \(H\), we evaluate the integral over the order parameters and their conjugate fields by the saddle-point method. We retain the integral over \(H\) and \(\widehat H\) to enforce collective self-consistency.
Without open motifs, the structured input vanishes and this
collective-field integral can be omitted.

At fixed $H$, the interactions are built from
$\mathcal B_{ij}=\int_0^Tdt\,\widetilde x_i(t)\phi_j(t)$.
To expose their population dependence, we expand the edge factors
and collect fields with the same neuron index. At leading order
in the extensive action, the distinct-vertex sums can be extended
to unrestricted sums, where the added terms are negligible in the large $N$ limit. The transitive term then contains
\begin{equation}
\begin{aligned}
&\sum_{i,j,k}\mathcal B_{ij}\mathcal B_{jk}\mathcal B_{ik}\\
&=\int dt\,ds\,dr\,
\Big[\sum_i\widetilde x_i(t)\widetilde x_i(r)\Big]\\
&\qquad\times\Big[\sum_j\phi_j(t)\widetilde x_j(s)\Big]
\Big[\sum_k\phi_k(s)\phi_k(r)\Big].
\end{aligned}
\label{eq:supp_transitive_index_example}
\end{equation}
The target contributes two response fields, the intermediate
neuron an output and a response field, and the source two outputs.
In a cycle, every vertex contributes one output and one response
field. For three vertices one can reorganize the fields as follows
\begin{equation}
\begin{aligned}
&\sum_{i,j,k}\mathcal B_{ij}\mathcal B_{jk}\mathcal B_{ki}\\
&=\int dt\,ds\,dr\,
\Big[\sum_i\phi_i(r)\widetilde x_i(t)\Big]\\
&\qquad\times\Big[\sum_j\phi_j(t)\widetilde x_j(s)\Big]
\Big[\sum_k\phi_k(s)\widetilde x_k(r)\Big].
\end{aligned}
\label{eq:supp_cycle_index_example}
\end{equation}
The independent-edge term $\mathcal B_{ij}^2$ involves the same
two-response and two-output sums. Thus the leading residual
motif action depends only on three types of population sum, which we
normalize to define the empirical order parameters
\begin{equation}
\begin{aligned}
C_N(t,s)&=\frac1N\sum_i\phi_i(t)\phi_i(s),\\
D_N(t,s)&=\frac1N\sum_i\widetilde x_i(t)\widetilde x_i(s),\\
\mathcal R_N(t,s)&=\frac1N\sum_i
\phi_i(t)\widetilde x_i(s).
\end{aligned}
\label{eq:supp_collective_kernels}
\end{equation}
We introduce independent integration variables $C,D,\mathcal R$
constrained to equal these empirical kernels through delta
insertions, as for $H$ in Eq.~\eqref{eq:supp_collective_constraint}.
The kernels $C,D$ are symmetric, whereas $\mathcal R$ is varied without
imposing causality until the physical saddle is selected.
For the resulting kernel products, we use
\begin{equation}
\begin{aligned}
(KL)(t,s)&=\int_0^Tdr\,K(t,r)L(r,s),\\
K^{\mathsf T}(t,s)&=K(s,t),\\
\operatorname{Tr}\mathcal R^\alpha
&=\int_0^T\!dt_1\cdots\int_0^T\!dt_\alpha\,
\prod_{a=1}^{\alpha}\mathcal R(t_a,t_{a+1}),
\end{aligned}
\label{eq:supp_kernel_operations}
\end{equation}
where $t_{\alpha+1}=t_1$ and the trace is over time arguments.
Each bracket in the contractions above is $N$ times one of the
empirical kernels. Combining these factors with the motif
prefactors gives the extensive contributions
\begin{equation}
\begin{aligned}
\mathcal S_{\rm i.i.d.}
&=-\frac N2\int dt\,ds\,D_N(t,s)C_N(t,s),\\
\mathcal S_\triangle
&=-N\int dt\,ds\,dr\,D_N(t,r)\\
&\qquad\times\mathcal R_N(t,s)C_N(s,r),\\
\mathcal S_{(\alpha,\circ)}
&=-\frac N\alpha\operatorname{Tr}
\!\left[(\mathcal R_N)^\alpha\right],
\end{aligned}
\label{eq:supp_motif_contractions}
\end{equation}
where subleading terms in $N$ have been neglected.

Let $\gamma_\triangle=g^3\rho_\triangle$ and
$\gamma_\alpha=g^\alpha\rho_{(\alpha,\circ)}$.
The independent-edge, transitive, and cyclic contractions in
\cref{eq:supp_motif_contractions} each carry an overall factor
of $N$. Factoring out $N$, we write their combined contribution
to the exponent as $N\mathcal F[C_N,D_N,\mathcal R_N]$, where
\begin{equation}
\begin{aligned}
\mathcal F[C,D,\mathcal R]={}&
\frac{\sigma^2}{2}\int dt\,ds\,D(t,s)C(t,s)\\
&+\gamma_\triangle\int dt\,ds\,dr\,
D(t,r)\mathcal R(t,s)C(s,r)\\
&+\sum_{\alpha\ge2}\frac{\gamma_\alpha}{\alpha}
\operatorname{Tr}\mathcal R^\alpha.
\end{aligned}
\label{eq:supp_collective_action}
\end{equation}
The generating functional therefore becomes
\begin{equation}
\begin{aligned}
\overline Z[\psi,h]
\simeq{}&\int\mathcal DH\,\mathcal D\widehat H\,
e^{-\int dt\,\widehat H(t)H(t)}\\
&\times\mathbb E_{\mathbf u,\mathbf v}
\int\mathcal D[x,\widetilde x]\\
&\times\exp\Bigg\{-\mathcal S_0
+N\mathcal F[C_N,D_N,\mathcal R_N]\\
&\quad+\sum_i\int dt\,
\Big[\psi_i(t)\phi_i(t)+u_iH(t)\widetilde x_i(t)\\
&\qquad+\frac{v_i\phi_i(t)}{\sqrt N}
\big[\widehat H(t)-u_i\widetilde x_i(t)\big]\Big]\Bigg\}.
\end{aligned}
\label{eq:supp_empirical_kernel_functional}
\end{equation}
Here $\mathbb E_{\mathbf u,\mathbf v}$ averages the local quenched
coefficients of all neurons. At fixed $H,\widehat H$, all terms
except $\mathcal F[C_N,D_N,\mathcal R_N]$ separate over neurons.
To remove this remaining coupling, we enforce the empirical
kernel constraints using the conjugate kernels
$\widehat C,\widehat D,\widehat{\mathcal R}$, with the first two
symmetric. Write $\mathcal X=(C,D,\mathcal R)$,
$\mathcal X_N=(C_N,D_N,\mathcal R_N)$, and
$\widehat{\mathcal X}=(\widehat C,\widehat D,\widehat{\mathcal R})$.
Their pairing is
\begin{equation}
\begin{aligned}
\widehat{\mathcal X}\mathbin{\cdot}\mathcal X
={}&\frac12\int dt\,ds\,
\big[\widehat C(t,s)C(t,s)+\widehat D(t,s)D(t,s)\big]\\
&+\int dt\,ds\,\widehat{\mathcal R}(t,s)\mathcal R(s,t),
\end{aligned}
\label{eq:supp_constraint_pairing}
\end{equation}
where the factor $1/2$ accounts for the symmetry of $C$ and $D$. Using the Fourier representation
with all normalization factors absorbed into the measures, we insert
\begin{equation}
1=\int\mathcal D\mathcal X\,\mathcal D\widehat{\mathcal X}\,
\exp\!\left[-N\widehat{\mathcal X}\mathbin{\cdot}
(\mathcal X-\mathcal X_N)\right]
\label{eq:supp_constraint_insertion}
\end{equation}
with the integration contours chosen to enforce the three
functional delta constraints.


With the constraints inserted, the retained exponent separates into the
path-independent term $N(\mathcal F-\widehat{\mathcal X}\cdot\mathcal X)$
and a sum of single-neuron terms. At fixed collective fields and
kernels, the neuronal path integrals therefore factorize.
Suppressing the neuron index and separating the explicit
$N^{-1/2}$ term, the leading single-neuron factor is
\begin{equation}
\begin{aligned}
&Z_1[\widehat{\mathcal X};H,\psi,h]\\
&=\mathbb E_{u,v}\int\mathcal D[x,\widetilde x]\,
\exp\Bigg\{-\mathcal S_{0,H}
+\int dt\,\psi(t)\phi(t)\\
&\quad+\frac12\int dt\,ds\,
\widehat C(t,s)\phi(t)\phi(s)\\
&\quad+\frac12\int dt\,ds\,
\widehat D(t,s)\widetilde x(t)\widetilde x(s)\\
&\quad+\int dt\,ds\,
\widehat{\mathcal R}(t,s)\widetilde x(t)\phi(s)\Bigg\},
\end{aligned}
\label{eq:supp_single_site_factor}
\end{equation}
where
\begin{equation}
\mathcal S_{0,H}
=\int dt\,\widetilde x(t)
\left[(\partial_t+1)x(t)-uH(t)-h(t)\right].
\label{eq:supp_clamped_free_action}
\end{equation}
The $N^{-1/2}$ term in
Eq.~\eqref{eq:supp_empirical_kernel_functional} combines the collective
constraint with the structured self-coupling subtraction.
Including this term gives
\begin{equation}
\begin{aligned}
Z_{1,N}&=Z_1\left\langle
e^{\mathcal V[\widehat H]/\sqrt N}\right\rangle_1,\\
\mathcal V[\widehat H]
&=\int dt\,v\phi(t)
\left[\widehat H(t)-u\widetilde x(t)\right],
\end{aligned}
\label{eq:supp_collective_source_vertex}
\end{equation}
where $\langle\cdot\rangle_1$ is the normalized average over neuronal
paths and local coefficients defined by $Z_1$. The dependence of
$Z_{1,N}$ on $\widehat H$ is carried entirely by $\mathcal V$.


The neuronal path integrals factorize for arbitrary observation
sources $\psi_i$ and probes $h_i$, giving
\begin{equation}
\begin{aligned}
\overline Z[\psi,h]
&\simeq\int\mathcal DH\,\mathcal D\widehat H\,
e^{-\int dt\,\widehat H(t)H(t)}\\
&\quad\times\int\mathcal D\mathcal X\,\mathcal D\widehat{\mathcal X}\,
e^{N(\mathcal F-\widehat{\mathcal X}\cdot\mathcal X)}\\
&\quad\times\prod_{i=1}^N Z_{1,N}[\psi_i,h_i].
\end{aligned}
\label{eq:supp_factorized_generating_functional}
\end{equation}
The shared kernel and collective-field arguments of $Z_{1,N}$
are suppressed. The sources $\psi_i$ generate output moments,
whereas the probes $h_i$ generate responses. To determine the
unperturbed saddle, we set $\psi_i=h_i=0$. The fields $H,\widehat H$ remain in the collective
integral. The single-neuron factors now coincide, so
\begin{equation}
\begin{aligned}
\overline Z[0,0]
&\simeq\int\mathcal DH\,\mathcal D\widehat H\,
e^{-\int dt\,\widehat H(t)H(t)}\,
\mathcal I_N[H,\widehat H],\\
\mathcal I_N[H,\widehat H]
&\simeq\int\mathcal D\mathcal X\,\mathcal D\widehat{\mathcal X}\,
e^{N(\mathcal F-\widehat{\mathcal X}\cdot\mathcal X)}
\bigl(Z_{1,N}[0,0]\bigr)^N.
\end{aligned}
\label{eq:supp_constrained_kernel_integral}
\end{equation}
Using Eq.~\eqref{eq:supp_collective_source_vertex}, the integrand
of $\mathcal I_N$ can be written as
$e^{N\Psi}\langle e^{\mathcal V/\sqrt N}\rangle_1^N$, where
\begin{equation}
\Psi[\mathcal X,\widehat{\mathcal X};H]
=\mathcal F-\widehat{\mathcal X}\mathbin{\cdot}\mathcal X+\log Z_1.
\label{eq:supp_saddle_action}
\end{equation}
The explicit
$N^{-1/2}$ single-neuron term is subextensive and does not enter
the leading saddle equations. Its centering and surviving
order-one contribution are derived in
Sec.~\ref{sec:supp_collective_histories}. We therefore find
the stationary point of $\Psi$ with respect to
$\mathcal X,\widehat{\mathcal X}$ at fixed $H$, retaining the
integral over $H,\widehat H$.

We first vary $\Psi$ with respect to the conjugate kernels,
holding $\mathcal X$ and $H$ fixed, and denote this variation
by $\delta_{\widehat{\mathcal X}}$.
Using $\delta\log Z_1=\delta Z_1/Z_1$, the variation of the
single-neuron contribution is
\begin{equation}
\begin{aligned}
\delta_{\widehat{\mathcal X}}\log Z_1
={}&\frac12\int dt\,ds\,
\langle\phi(t)\phi(s)\rangle_1\,\delta\widehat C(t,s)\\
&+\frac12\int dt\,ds\,
\langle\widetilde x(t)\widetilde x(s)\rangle_1\,
\delta\widehat D(t,s)\\
&+\int dt\,ds\,
\langle\widetilde x(t)\phi(s)\rangle_1\,
\delta\widehat{\mathcal R}(t,s).
\end{aligned}
\label{eq:supp_log_single_site_variation}
\end{equation}
Subtracting the variation of
$\widehat{\mathcal X}\cdot\mathcal X$ and setting
$\delta_{\widehat{\mathcal X}}\Psi=0$ gives
\begin{equation}
\begin{aligned}
C(t,s)&=\langle\phi(t)\phi(s)\rangle_1,\\
D(t,s)&=\langle\widetilde x(t)\widetilde x(s)\rangle_1,\\
\mathcal R(t,s)&=\langle\phi(t)\widetilde x(s)\rangle_1.
\end{aligned}
\label{eq:supp_order_parameter_stationarity}
\end{equation}
Variation with respect to $\widehat{\mathcal R}(t,s)$ gives
$\mathcal R(s,t)=\langle\widetilde x(t)\phi(s)\rangle_1$.
Exchanging the time labels $t$ and $s$ gives the last equation.

At fixed conjugate kernels, $Z_1$ has no explicit dependence on
$C,D,\mathcal R$. The other saddle condition is therefore
$\delta_{\mathcal X}\Psi
=\delta\mathcal F-\widehat{\mathcal X}\cdot\delta\mathcal X=0$.
The variations of $C$ and $D$ must respect their symmetry.
For the transitive contribution, varying $D$ gives
\begin{equation}
\begin{aligned}
\delta_D\mathcal F_\triangle
&=\gamma_\triangle\int dt\,ds\,
(\mathcal R C)(t,s)\,\delta D(t,s)\\
&=\frac{\gamma_\triangle}{2}\int dt\,ds\,
\big[\mathcal R C+C\mathcal R^{\mathsf T}\big](t,s)
\,\delta D(t,s).
\end{aligned}
\label{eq:supp_transitive_kernel_variation}
\end{equation}
The second line follows by exchanging $t,s$ and using the symmetry
of $C$ and $\delta D$. For a cyclic contribution, cyclicity of
the trace gives
\begin{equation}
\begin{aligned}
\delta\!\left(\frac1\alpha\operatorname{Tr}\mathcal R^\alpha\right)
&=\frac1\alpha\sum_{k=0}^{\alpha-1}
\operatorname{Tr}\!\left(\mathcal R^k\delta\mathcal R\,
\mathcal R^{\alpha-1-k}\right)\\
&=\int dt\,ds\,
\mathcal R^{\alpha-1}(t,s)\,\delta\mathcal R(s,t).
\end{aligned}
\label{eq:supp_cycle_variation}
\end{equation}
Collecting all contributions yields
\begin{equation}
\begin{aligned}
\delta\mathcal F
={}&\frac12\int dt\,ds\,
\mathcal A(t,s)\,\delta C(t,s)\\
&+\frac12\int dt\,ds\,
\mathcal Q(t,s)\,\delta D(t,s)\\
&+\int dt\,ds\,
\mathcal L(t,s)\,\delta\mathcal R(s,t),\\
\mathcal A&=\sigma^2D+
\gamma_\triangle(\mathcal R^{\mathsf T}D+D\mathcal R),\\
\mathcal Q&=\sigma^2C+
\gamma_\triangle(\mathcal R C+C\mathcal R^{\mathsf T}),\\
\mathcal L&=\gamma_\triangle CD+
\sum_{\alpha\ge2}\gamma_\alpha\mathcal R^{\alpha-1}.
\end{aligned}
\label{eq:supp_common_variation}
\end{equation}
Matching these coefficients to the constraint pairing gives
\begin{equation}
\widehat C=\mathcal A,\qquad
\widehat D=\mathcal Q,\qquad
\widehat{\mathcal R}=\mathcal L.
\label{eq:supp_conjugate_stationarity}
\end{equation}

The physical saddle must inherit normalization and causality
from the underlying neuronal dynamics. At prescribed collective
input $H$, the microscopic generating functional equals one at
zero observation source for every local probe. Derivatives with
respect to the input $h$ alone therefore vanish. Differentiating
with respect to $\psi(t)$ and then setting $\psi=0$ gives the
mean output at time $t$. Its derivative with respect to the input
$h(s)$ gives the response $R(t,s)$, as in
\cref{eq:supp_response_insertion}. At the physical saddle,
denoted by $*$, these identities give
\begin{equation}
\begin{aligned}
D(t,s)
&=\left.\frac1{Z_{1,*}}
\frac{\delta^2 Z_{1,*}}{\delta h(t)\delta h(s)}
\right|_{\psi=h=0}=0,\\
\mathcal R(t,s)
&=\left.\frac{\delta\langle\phi(t)\rangle_{*,H}}
{\delta h(s)}\right|_{h=0}
\equiv R(t,s).
\end{aligned}
\label{eq:supp_physical_saddle}
\end{equation}
Here $Z_{1,*}$ and $\langle\cdot\rangle_{*,H}$ denote the
single-neuron functional and its normalized average at that saddle.
The probe derivatives hold $H$ and the saddle kernels fixed;
a local probe does not change the population kernels at leading
order. We first vary $\mathcal R$ without imposing causality and then
select the physical saddle with $D=0$ and $\mathcal R=R$, where
$R(t,s)=0$ for $t\le s$ under the convention specified above.

Substituting $D=0$ and $\mathcal R=R$ into the conjugate equations
gives
\begin{equation}
\begin{aligned}
\widehat C&=0,\\
\widehat D=Q&=\sigma^2C+
\gamma_\triangle(RC+CR^{\mathsf T}),\\
\widehat{\mathcal R}=M&=\sum_{\alpha\ge2}
\gamma_\alpha R^{\alpha-1}.
\end{aligned}
\label{eq:supp_operator_closure}
\end{equation}
 The transitive term contributes to the noise covariance $Q$, whereas
the cyclic terms generate $M$ through Eq.~\eqref{eq:supp_cycle_variation}.
Although the cycle trace vanishes at the causal saddle, varying
$\operatorname{Tr}(\mathcal R^\alpha)/\alpha$ before imposing
causality gives the term $R^{\alpha-1}$ in the memory kernel.


For positive-semidefinite $Q$, introduce a centered Gaussian
field $\eta$ with covariance $Q$. Its characteristic functional
reproduces the quadratic response-field term:
\begin{equation}
\begin{aligned}
&\exp\!\left[\frac12\int dt\,ds\,
\widetilde x(t)Q(t,s)\widetilde x(s)\right]\\
&\qquad=\left\langle
e^{\int dt\,\widetilde x(t)\eta(t)}\right\rangle_\eta.
\end{aligned}
\label{eq:supp_gaussian_decoupling}
\end{equation}
Substituting the saddle conjugates into
Eq.~\eqref{eq:supp_single_site_factor} then gives
\begin{equation}
\begin{aligned}
&Z_{1,*}[H,\psi,h]\\
&=\mathbb E_{u,v,\eta}\int\mathcal D[x,\widetilde x]\,
\exp\Bigg\{\int dt\,\psi(t)\phi(t)\\
&\quad-\int dt\,\widetilde x(t)
\Big[(\partial_t+1)x(t)-uH(t)-h(t)-\eta(t)\\
&\hspace{38mm}-\int_0^t ds\,M(t,s)\phi(s)\Big]\Bigg\}.
\end{aligned}
\label{eq:supp_effective_single_site_functional}
\end{equation}
Integrating over the response field $\widetilde x$ produces
a functional delta enforcing the effective equation of motion.
At zero probe, $h=0$, this gives
\begin{equation}
(\partial_t+1)x_u(t)
=\eta(t)+uH(t)+\int_0^t ds\,M(t,s)\phi(x_u(s)),
\label{eq:supp_unified_effective_process}
\end{equation}
with $x_u(0)$ drawn from $p_0$. At fixed $H$, the Gaussian field
is independent of the local coefficients and initial state.
The causal dynamics and normalized input measures give
$Z_{1,*}[H,0,h]=1$ for arbitrary local $h$, verifying the
normalization used above. Probes are set to zero only after
taking response derivatives.

Writing out the operator products in
Eq.~\eqref{eq:supp_operator_closure} gives
\begin{equation}
\begin{aligned}
Q(t,t')={}&\sigma^2C(t,t')\\
&+\gamma_\triangle\int_0^t ds\,R(t,s)C(s,t')\\
&+\gamma_\triangle\int_0^{t'} ds\,R(t',s)C(t,s),\\
M(t,s)={}&\sum_{\alpha\ge2}
\gamma_\alpha R^{\star(\alpha-1)}(t,s).
\end{aligned}
\label{eq:supp_unified_kernels}
\end{equation}
Here $(K\star L)(t,s)=\int_s^t dr\,K(t,r)L(r,s)$ and
$R^{\star1}=R$. The upper integration limits follow from
causality. All kernels and the neuronal process depend implicitly on the
specified input $H$.

The saddle equations for $C,R$, together with the output mean,
take the form
\begin{equation}
\begin{aligned}
m(t)&=\langle\phi(x_u(t))\rangle_{*,H},\\
C(t,s)&=\langle\phi(x_u(t))\phi(x_u(s))\rangle_{*,H},\\
R(t,s)&=\langle\phi'(x_u(t))G_u(t,s)\rangle_{*,H}.
\end{aligned}
\label{eq:supp_single_neuron_consistency}
\end{equation}
For neuronal observables, $\langle\cdot\rangle_{*,H}$ is now the
ordinary average over the local coefficients, initial state, and
Gaussian field in this process. The covariance closure uses the
uncentered output moment $C$, including when $m\ne0$.

To evaluate the response, we restore the additive probe $h(t)$
on the right-hand side of \cref{eq:supp_unified_effective_process}.
We define $G_u(t,s)=\delta x_u(t)/\delta h(s)$ at fixed
$H,Q,M$, local coefficient $u$, initial state, and realization
of $\eta$. Differentiating and then setting $h=0$ gives
\begin{equation}
\begin{aligned}
(\partial_t+1)G_u(t,s)
={}&\delta(t-s)+\int_s^t dr\,M(t,r)\\
&\qquad\times\phi'(x_u(r))G_u(r,s),
\end{aligned}
\label{eq:supp_effective_tangent_equation}
\end{equation}
with $G_u(t,s)=0$ for $t<s$ and $G_u(s^+,s)=1$.
The chain rule gives the last line of
Eq.~\eqref{eq:supp_single_neuron_consistency} and
$R(s^+,s)=\langle\phi'(x_u(s))\rangle_{*,H}$.
 These equations close the neuronal
dynamics at specified $H$, whereas the remaining collective-field
integral determines the physical law of $H$.


\subsection{Collective fluctuations and conditional self-averaging}
\label{sec:supp_collective_histories}

The preceding saddle determines the neuronal process and its
kernels at a prescribed collective history $H(t)$, including
the open-motif input $uH$. We now evaluate the surviving
order-one contribution to the remaining $H,\widehat H$
integral, which determines the collective-history law.
We then distinguish population concentration at prescribed
input from conditional self-averaging along the physical history.

For fixed disorder and initial state, let $x_i[H]$ denote the
zero-probe neuronal solution with input $u_iH$, including the
structured diagonal subtraction. Its collective output is
\begin{equation}
F_N[H](t)=\frac1{\sqrt N}\sum_i v_i\phi(x_i[H](t)).
\label{eq:supp_collective_functional}
\end{equation}
The physical history satisfies
\begin{equation}
H_N=F_N[H_N].
\label{eq:supp_quenched_history_consistency}
\end{equation}
On the forward time grid, $F_N[H](t_n)$ depends only on
$H(t_m)$ with $m<n$. The constraint therefore determines
the physical history successively, starting from
$H_N(0)=N^{-1/2}\sum_i v_i\phi(x_i^0)$.
Its Jacobian is unity by this strict causality, so the
averaged history measure is
\begin{equation}
\mathcal P_N[H]
=\left\langle\delta[H-F_N[H]]\right\rangle_{\mathrm{av}}.
\label{eq:supp_finite_collective_history_measure}
\end{equation}
Here $\langle\cdot\rangle_{\mathrm{av}}$ denotes the joint average
over initial conditions and quenched disorder,
$\langle A\rangle_{\mathrm{av}}
=\langle\langle A\rangle\rangle_{J,\mathbf u,\mathbf v}$,
with the inner average taken at fixed disorder.

Writing the constraint $H=F_N[H]$ in its Fourier representation
separates the factor $e^{-\int dt\,\widehat H(t)H(t)}$ from the
neuronal integral. Inside that integral, $\widehat H$ couples
to $N^{-1/2}\sum_i v_i\phi_i(t)$. This is the neuronal factor
$\mathcal I_N[H,\widehat H]$ whose kernel representation appears
in \cref{eq:supp_constrained_kernel_integral}.

Before the large-$N$ approximation, this integral can also be
evaluated at fixed disorder and initial conditions. Integrating
over the neuronal response fields enforces the trajectories
$x_i[H]$, so $N^{-1/2}\sum_i v_i\phi_i(t)$ becomes $F_N[H](t)$.
Averaging over realizations therefore gives
\begin{equation}
\begin{aligned}
\mathcal I_N[H,\widehat H]
&=\left\langle
e^{\int dt\,\widehat H(t)F_N[H](t)}
\right\rangle_{\mathrm{av}},\\
\mathcal I_N[H,0]&=1.
\end{aligned}
\label{eq:supp_collective_output_generator}
\end{equation}
Thus $\mathcal I_N$ generates the statistics of the collective
output at prescribed $H$. Restoring the factor outside the
neuronal integral and integrating over $\widehat H$ enforces
self-consistency and gives the physical history measure
\begin{equation}
\begin{aligned}
\mathcal P_N[H]
&=\int\mathcal D\widehat H\,
\left\langle
e^{-\int dt\,\widehat H(t)[H(t)-F_N[H](t)]}
\right\rangle_{\mathrm{av}}\\
&=\int\mathcal D\widehat H\,
e^{-\int dt\,\widehat H(t)H(t)}
\mathcal I_N[H,\widehat H].
\end{aligned}
\end{equation}
We next determine the cumulants of $F_N[H]$ from derivatives
of $\log\mathcal I_N$ at $\widehat H=0$.

Averaging the connectivity and introducing the population
kernels instead gives the representation derived above,
\begin{equation}
\begin{aligned}
\mathcal I_N[H,\widehat H]
\simeq{}&\int\mathcal D\mathcal X\,
\mathcal D\widehat{\mathcal X}\,
\exp\Bigg\{N\Psi\\
&\qquad+N\log\left\langle
e^{\mathcal V[\widehat H]/\sqrt N}
\right\rangle_1\Bigg\},
\end{aligned}
\label{eq:supp_collective_bulk_integrand}
\end{equation}
where
\begin{equation}
\mathcal V[\widehat H]
=\int dt\,v\phi(t)
\big[\widehat H(t)-u\widetilde x(t)\big].
\end{equation}
Here $\langle\cdot\rangle_1$ is the normalized leading
single-neuron average at zero observation source and probe,
before taking the saddle.
The first term in $\mathcal V$ comes from the collective
constraint, and the second comes from removing the structured
diagonal.

The order-one calculation requires more than control of the
extensive action. On the fixed time interval, we assume a
regular neuronal saddle, a controlled vertex cumulant expansion,
and negligible $\widehat H$-dependent contributions from the
omitted motif cumulants and coincident-vertex corrections.
We also assume that these controls permit taking the limit
under the remaining collective-field integral.

The cumulant expansion gives
\begin{equation}
\begin{aligned}
N\log\left\langle e^{\mathcal V/\sqrt N}\right\rangle_1
={}&\sqrt N\,\langle\mathcal V\rangle_1\\
&+\frac12\left[
\langle\mathcal V^2\rangle_1
-\langle\mathcal V\rangle_1^2\right]\\
&+\sum_{n\ge3}\frac{N^{1-n/2}}{n!}
\langle\mathcal V^n\rangle_{1,c},
\end{aligned}
\label{eq:supp_collective_cumulant_expansion}
\end{equation}
where $c$ denotes a connected cumulant.
The order-$\sqrt N$ term vanishes by symmetry.
For convergence, $u=AU$ and $v=1$. With an odd transfer function,
symmetric initial distribution, and centered Gaussian $U$,
the transformation
\[
(x,\widetilde x,u,x^0)\mapsto
(-x,-\widetilde x,-u,-x^0)
\]
preserves the leading single-neuron action at fixed $H$ and
reverses the sign of $\mathcal V$.
For divergence, $u=B$ and $v=V$; the leading action is
independent of the centered Gaussian $V$, while $\mathcal V$
is linear in $V$. Hence, for both families,
\begin{equation}
\langle v\phi(t)\rangle_1=0,
\qquad
\langle\mathcal V[\widehat H]\rangle_1=0.
\label{eq:supp_collective_centering}
\end{equation}
These identities hold for arbitrary bulk kernels and their
conjugates, so centering applies before taking the saddle.
Under the stated cumulant control, the higher terms vanish,
leaving
\begin{equation}
N\log\left\langle
e^{\mathcal V[\widehat H]/\sqrt N}\right\rangle_1
\longrightarrow
\frac12\left\langle\mathcal V[\widehat H]^2\right\rangle_1.
\label{eq:supp_collective_vertex_expansion}
\end{equation}
Thus, although $\mathcal V$ enters the single-neuron exponent
at order $N^{-1/2}$, its second cumulant contributes at order
$N^{-1}$ per neuron and at order one across the population.

At fixed $H$, the term $N\Psi$ determines the neuronal saddle
independently of $\widehat H$.
Evaluating the order-one term at this saddle gives
$\frac12\langle\mathcal V[\widehat H]^2\rangle_{*,H}$.
At $\widehat H=0$, the corresponding term is
$\frac12\langle\mathcal V[0]^2\rangle_{*,H}$.
Taking the difference and using $\mathcal I_N[H,0]=1$ gives
\begin{equation}
\begin{aligned}
&\lim_{N\to\infty}\log\mathcal I_N[H,\widehat H]\\
&\quad=\frac12\left\langle
\mathcal V[\widehat H]^2-\mathcal V[0]^2
\right\rangle_{*,H}\\
&\quad=\frac12\int dt\,dt'\,
\widehat H(t)\widehat H(t')
\left\langle v^2\phi(t)\phi(t')\right\rangle_{*,H}\\
&\qquad-\int dt\,ds\,\widehat H(t)
\left\langle
uv^2\phi(t)\phi(s)\widetilde x(s)
\right\rangle_{*,H}.
\end{aligned}
\label{eq:supp_collective_characteristic_functional}
\end{equation}
At prescribed $H$, the quadratic term gives the covariance
$K[H]$ of the collective output. The term linear in $\widehat H$
arises from the cross term between the collective source and
the diagonal subtraction and gives the mean
\[
\mu_F[H](t)
=-\int_0^T ds\,
\left\langle
uv^2\phi(t)\phi(s)\widetilde x(s)
\right\rangle_{*,H}.
\]
We now express this mean in terms of the neuronal trajectory
and its response to the local probe $h$.

Write $\langle\cdot\rangle_{*,H;h}$ for the single-neuron
average with probe $h$, holding $H,Q,M$ fixed.
Since $h$ enters the exponent as
$+\int dt\,\widetilde x(t)h(t)$, differentiating the weight
inserts $\widetilde x(s)$. The neuronal functional is
normalized for every $h$, so its normalization contributes
no derivative. Hence
\begin{equation}
\begin{aligned}
&\left\langle
uv^2\phi(t)\phi(s)\widetilde x(s)
\right\rangle_{*,H}\\
&\quad=
\left.\frac{\delta}{\delta h(s)}
\left\langle uv^2\phi(t)\phi(s)\right\rangle_{*,H;h}
\right|_{h=0}.
\end{aligned}
\label{eq:supp_collective_mean_response}
\end{equation}

In the effective process, this same derivative acts through
the probe-dependent trajectory $x_u^h$.
Writing $x_u=x_u^{h=0}$ and
$G_u(t,s)=\left.\delta x_u^h(t)/\delta h(s)\right|_{h=0}$,
we get
\begin{equation}
\begin{aligned}
&\left.
\frac{\delta[\phi(x_u^h(t))\phi(x_u^h(s))]}
{\delta h(s)}
\right|_{h=0}\\
&\quad=
\phi'(x_u(t))G_u(t,s)\phi(x_u(s))\\
&\qquad+
\phi(x_u(t))\phi'(x_u(s))G_u(s,s).
\end{aligned}
\label{eq:supp_collective_response_product}
\end{equation}
In the forward convention, a probe at time $s$ changes the
state only at later times, so $G_u(s,s)=0$, with
$G_u(s^+,s)=1$. The second term therefore vanishes, and
causality restricts the first to $s<t$.
Substituting into the mean above, and reading the covariance
directly from the quadratic source term, gives
\begin{equation}
\begin{aligned}
\mu_F[H](t)
={}&-\int_0^t ds\,
\big\langle uv^2\phi(x_u(s))\\
&\hspace{17mm}\times
\phi'(x_u(t))G_u(t,s)\big\rangle_{*,H},\\
K[H](t,t')
={}&\left\langle
v^2\phi(x_u(t))\phi(x_u(t'))
\right\rangle_{*,H}.
\end{aligned}
\label{eq:supp_quenched_functional_law}
\end{equation}
For convergence, $v=1$. For divergence, $v=V$ is independent
of the leading neuronal process and has unit second moment.
Thus $K[H]=C[H]$ for both open families.

The mean $\mu_F[H]$ is the collective effect of removing the
structured diagonal. The order-$N^{-1/2}$ change in each
neuronal output can accumulate into an order-one shift of
$F_N[H]$. This is consistent with the vanishing leading
weighted mean in Eq.~\eqref{eq:supp_collective_centering}.
Retaining the structured diagonal removes this mean contribution.

Combining the limiting output cumulant generator with the
collective constraint gives
\begin{equation}
\begin{aligned}
\mathcal P[H]
&=\int\mathcal D\widehat H\,\exp\Bigg\{
-\int dt\,\widehat H(t)\big[H(t)-\mu_F[H](t)\big]\\
&\qquad+\frac12\int dt\,dt'\,
\widehat H(t)K[H](t,t')\widehat H(t')
\Bigg\}.
\end{aligned}
\label{eq:supp_collective_history_measure}
\end{equation}
The remaining exponent has no factor of $N$, allowing
collective fluctuations to remain finite as $N\to\infty$.
The collective-history law is causal, i.e., the output statistics through time
$t_n$ depend only on the prescribed values $H(t_m)$ with $m<n$. Although the collective output $F_N[H]$
at each prescribed input $H$ has a Gaussian limiting
distribution, its mean $\mu_F[H]$ and covariance $K[H]$
depend on that input. The self-consistent physical history need not be Gaussian.

Because the causal constraint has unit Jacobian,
\cref{eq:supp_finite_collective_history_measure} requires only
the joint distribution over time of $F_N[H]$ at each prescribed
$H$ to determine the law of a single physical history.
Characterizing the full random map $H\mapsto F_N[H]$ would
additionally require joint statistics across distinct prescribed
inputs under the same disorder and initial state.

To determine how a population average varies across realizations
at prescribed $H$, we expand the extensive action around its saddle.
On a finite time grid, let $\mathbf z$ collect the kernels and
their conjugates. Taylor expansion gives
\[
\begin{aligned}
\Psi(\mathbf z_*+\delta\mathbf z;H)
={}&\Psi(\mathbf z_*;H)
+\nabla\Psi_*\mathbin{\cdot}\delta\mathbf z\\
&+\frac12\delta\mathbf z^{\mathsf T}
\Psi''_*\delta\mathbf z+\cdots,
\end{aligned}
\]
where $\Psi''_*$ is the Hessian at the saddle.
Stationarity sets $\nabla\Psi_*=0$.
At a regular saddle, the curvature along each direction of steepest
descent is finite and nonzero, so the quadratic decrease in the
real part of $N\Psi$ scales as $N\|\delta\mathbf z\|^2$.
The magnitude of the integrand therefore falls by a fixed factor
when $N\|\delta\mathbf z\|^2\sim 1$, giving a width of order
$N^{-1/2}$. Writing
$\delta\mathbf z=\boldsymbol\zeta/\sqrt N$ therefore gives
\begin{equation}
\begin{aligned}
&N\Psi\!\left(\mathbf z_*+N^{-1/2}\boldsymbol\zeta;H\right)\\
&\qquad\simeq N\Psi(\mathbf z_*;H)
+\frac12\boldsymbol\zeta^{\mathsf T}
\Psi''_*\boldsymbol\zeta.
\end{aligned}
\label{eq:supp_conditional_saddle_expansion}
\end{equation}
Including the population
observable $O_N=N^{-1}\sum_i f(x_i)$ as an empirical variable
gives $\operatorname{Var}(O_N)=O(N^{-1})$ at prescribed $H$,
provided the extended saddle is regular and the relevant
moments are finite.

The preceding fluctuation estimate holds for a prescribed
input $H$. In the physical network, however, $H_N$ is generated
by the same disorder and initial conditions as the population
observable $O_N$. We additionally assume that concentration
persists along these self-consistently selected histories:
\[
\left\langle
\big(O_N-O_*[H_N]\big)^2
\right\rangle_{\mathrm{av}}\longrightarrow0,
\qquad
O_*[H]=\langle f(x_u)\rangle_{*,H}.
\]
Thus the population observable approaches, in mean square over
realizations, the saddle prediction evaluated at its own
collective history.

The total-variance identity separates fluctuations remaining
at a given history from variation between histories,
\begin{equation}
\begin{aligned}
\operatorname{Var}_{\mathrm{av}}(O_N)
={}&\left\langle
\operatorname{Var}_{\mathrm{av}}(O_N\mid H_N)
\right\rangle_{\mathrm{av}}\\
&+\operatorname{Var}_{\mathrm{av}}\!\left(
\langle O_N\mid H_N\rangle_{\mathrm{av}}\right).
\end{aligned}
\label{eq:supp_conditional_variance}
\end{equation}
To see why the first term vanishes, we add and subtract the
conditional mean in $O_N-O_*[H_N]$. Upon squaring, the cross
term averages to zero at fixed $H_N$, giving
\[
\begin{aligned}
&\left\langle \big(O_N-O_*[H_N]\big)^2 \right\rangle_{\mathrm{av}}\\
&\quad=\left\langle
\operatorname{Var}_{\mathrm{av}}(O_N\mid H_N)
\right\rangle_{\mathrm{av}}\\
&\qquad+\left\langle
\big(\langle O_N\mid H_N\rangle_{\mathrm{av}}-O_*[H_N]\big)^2
\right\rangle_{\mathrm{av}}.
\end{aligned}
\]
By the concentration assumption, the mean-square deviation on
the left tends to zero. Both nonnegative terms on the right
therefore vanish. Thus the averaged conditional variance tends
to zero, and the conditional mean approaches $O_*[H_N]$ in
mean square. This is conditional self-averaging. The conditional
mean itself can still vary across histories, so its variance
$\operatorname{Var}_{\mathrm{av}}(
\langle O_N\mid H_N\rangle_{\mathrm{av}})$ in
\cref{eq:supp_conditional_variance} can remain nonzero.

For example, consider divergent motifs with nonzero residual
connectivity $J$ and no closed motifs. For the population mean
$O_N(t)=N^{-1}\sum_i x_i(t)$, averaging the finite-$N$
equations gives
\[
(\partial_t+1)O_N(t)
=B\left(1-\frac1N\right)S_N(t)
+\frac1N\sum_{i\ne j}J_{ij}\phi_j(t).
\]
At prescribed input $S$, averaging the effective neuronal
equation gives, for centered initial states,
\[
O_*[S](t)=B\int_0^t ds\,e^{-(t-s)}S(s),
\]
since the Gaussian bath has zero mean.
Writing $\epsilon_N(t)=O_N(t)-O_*[S_N](t)$, the concentration
assumption above gives
$\langle\epsilon_N(t)^2\rangle_{\mathrm{av}}\to0$.
At fixed $S_N$, $O_N(t)$ and $\epsilon_N(t)$ differ by the
fixed quantity $O_*[S_N](t)$ and therefore have the same
conditional variance. Averaging over histories gives
\[
\begin{aligned}
&\left\langle
\operatorname{Var}_{\mathrm{av}}(O_N(t)\mid S_N)
\right\rangle_{\mathrm{av}}\\
&\quad=
\left\langle
\operatorname{Var}_{\mathrm{av}}(\epsilon_N(t)\mid S_N)
\right\rangle_{\mathrm{av}}
\leq\langle\epsilon_N(t)^2\rangle_{\mathrm{av}}
\longrightarrow0.
\end{aligned}
\]
Across histories, however,
\[
\operatorname{Var}_{\mathrm{av}}(O_*[S_N](t))
=B^2\operatorname{Var}_{\mathrm{av}}\!\left(
\int_0^t ds\,e^{-(t-s)}S_N(s)\right)
\]
can remain of order one. Under the same concentration assumption
and uniformly bounded second moments of $O_*[S_N](t)$, the
unconditional variance of $O_N(t)$ approaches that of the
filtered common input $O_*[S_N](t)$. Thus, the residual variance
vanishes on average over histories, while variation driven by
the common input can persist.

The same collective field can also affect the population variance through weaker secondary interactions (see \cref{fig:fig4}(e)).
For a prescribed input $S$, Eq.~\eqref{eq:open_population_statistics}
gives $V_x^{\mathrm{div}}(t)
=\operatorname{Var}_{*,S}[z_{\mathrm{div}}(t)]$, where
$z_{\mathrm{div}}$ is the filtered Gaussian input. Filtering the bath
covariance $Q_{\mathrm{div}}=\sigma^2 C_{\mathrm{div}}$ yields
\[
\begin{aligned}
V_x^{\mathrm{div}}(t)
&=\sigma^2\big\langle\widetilde\phi(t)^2\big\rangle_{*,S},\\
\widetilde\phi(t)
&=\int_{-\infty}^{t}dr\,e^{-(t-r)}
  \phi(x^{\mathrm{div}}(r)),
\end{aligned}
\]
where $\sigma^2=g^2(1-\rho_{\mathrm{div}})$. Thus the common
input can change the population variance through the temporal
correlations of the neuronal output. We expect this indirect
effect for a broad range of time-dependent fields. In the following example, we use a
strong prescribed field because saturation makes the change
in variance explicit.

Start from the centered stationary chaotic state at $S=0$, with
$V_x^{\mathrm{div}}(t_0)=V_0>0$. At time $t_0$, switch to a
constant field $S=s>0$. The filtered common input at elapsed
time $\tau>0$ is then $B\widetilde S(t_0+\tau)=Bs(1-e^{-\tau})$.
At each fixed $\tau>0$, this shift grows without bound as
$s\to\infty$, while the variance of $z_{\mathrm{div}}$ remains
bounded by $\sigma^2$ because $|\widetilde\phi|\leq1$.
Hence $\tanh(x^{\mathrm{div}}(t_0+r))$ approaches one in
probability for every $r>0$. Splitting the filtered output
at the switching time gives
\[
\begin{aligned}
\widetilde\phi(t_0+\tau)
={}&e^{-\tau}\widetilde\phi(t_0)\\
&+\int_0^\tau dr\,e^{-(\tau-r)}
  \tanh\!\big(x^{\mathrm{div}}(t_0+r)\big).
\end{aligned}
\]
Since the output is bounded, the integral approaches
$1-e^{-\tau}$ in mean square. The pre-switch filtered output
has zero mean, so when $s\rightarrow \infty$, the cross term vanishes upon squaring
and averaging. Using
$\sigma^2\langle\widetilde\phi(t_0)^2\rangle_{*,S=0}=V_0$,
we obtain
\[
\begin{aligned}
\lim_{s\to\infty}V_x^{\mathrm{div}}(t_0+\tau)
&=e^{-2\tau}V_0+\sigma^2(1-e^{-\tau})^2\\
&=V_0-2V_0\tau+O(\tau^2).
\end{aligned}
\]
For sufficiently small fixed $\tau>0$, this limit lies
strictly below $V_0$. Thus, for every
sufficiently large finite $s$,
$V_x^{\mathrm{div}}(t_0+\tau)<V_0$. Thus, the population variance can change along a single prescribed
history. Under the concentration assumption
above, the population variance in a physical network follows the
value predicted for its own collective history. The amount of
fluctuation, therefore, depends on the history sampled by the network.

\subsection{Summary of the unified closure}
\label{sec:supp_unified_closure_summary}

The closure consists of the effective neuronal process at
specified collective input $H$, its moment and response equations,
and, for open motifs, the physical history law of $H$.
The neuronal process is
\begin{equation}
\begin{aligned}
(\partial_t+1)x_u(t)
&=\eta(t)+uH(t)
+\int_0^t ds\,M(t,s)\phi(x_u(s)),\\
x_u(0)&=x^0,\qquad x^0\sim p_0.
\end{aligned}
\label{eq:supp_summary_process}
\end{equation}
For convergence, $(u,v,H)=(AU,1,Y)$; for divergence,
$(u,v,H)=(B,V,S)$, where $U,V$ are standard Gaussian variables,
$A=g\sqrt{\rho_{\mathrm{conv}}}$, and
$B=g\sqrt{\rho_{\mathrm{div}}}$.
We retain at most one open family per population, so
$\rho_{\mathrm{conv}}\rho_{\mathrm{div}}=0$. With both histories
$Y$ and $S$ prescribed, the common input $BS$ can break the
symmetry that enforces $\langle\phi(t)\rangle_1=0$ for convergence
alone. The order-$\sqrt N$ term can then survive in the two-field
counterpart of \cref{eq:supp_collective_cumulant_expansion}.
Without open motifs, we set $uH=0$.

At specified $H$, the field $\eta$ is centered Gaussian and
independent of the local coefficients and initial state.
Its covariance $\langle\eta(t)\eta(t')\rangle_\eta=Q(t,t')$
and the memory kernel are
\begin{equation}
\begin{aligned}
Q(t,t')
={}&g^2(1-\rho_{\mathrm{conv}}-\rho_{\mathrm{div}})
C(t,t')\\
&+g^3\rho_\triangle
\int_0^t ds\,R(t,s)C(s,t')\\
&+g^3\rho_\triangle
\int_0^{t'} ds\,R(t',s)C(t,s),\\
M(t,s)
={}&\sum_{\alpha\ge2}g^\alpha\rho_{(\alpha,\circ)}
R^{\star(\alpha-1)}(t,s).
\end{aligned}
\label{eq:supp_summary_kernels}
\end{equation}
These kernels are determined self-consistently by
\begin{equation}
\begin{aligned}
C(t,t')&=\left\langle
\phi(x_u(t))\phi(x_u(t'))
\right\rangle_{*,H},\\
R(t,s)&=\left\langle
\phi'(x_u(t))G_u(t,s)
\right\rangle_{*,H}.
\end{aligned}
\label{eq:supp_summary_moments}
\end{equation}
The average includes the local coefficients, initial state,
and Gaussian bath at specified $H$.
The trajectory response $G_u$ obeys
Eq.~\eqref{eq:supp_effective_tangent_equation}, with $H,Q,M$
held fixed when taking the probe derivative.
The kernel $R$ is causal, and $Q$
must be positive semidefinite.

For an active open family, the centering identities and
fluctuation assumptions of Sec.~\ref{sec:supp_collective_histories}
give a Gaussian limiting collective output at prescribed
input $H$, with mean and covariance
\begin{equation}
\begin{aligned}
\mu_F[H](t)
={}&-\int_0^t ds\,
\big\langle uv^2\phi(x_u(s))\\
&\hspace{17mm}\times
\phi'(x_u(t))G_u(t,s)\big\rangle_{*,H},\\
K[H](t,t')
={}&\left\langle
v^2\phi(x_u(t))\phi(x_u(t'))
\right\rangle_{*,H}\\
={}&C[H](t,t').
\end{aligned}
\label{eq:supp_summary_collective_coefficients}
\end{equation}
Collective self-consistency gives the physical history measure
\begin{equation}
\begin{aligned}
\mathcal P[H]
&=\int\mathcal D\widehat H\,\exp\Bigg\{
-\int dt\,\widehat H(t)\big[H(t)-\mu_F[H](t)\big]\\
&\qquad+\frac12\int dt\,dt'\,
\widehat H(t)K[H](t,t')\widehat H(t')
\Bigg\}.
\end{aligned}
\label{eq:supp_summary_collective_law}
\end{equation}
The mean $\mu_F[H]$ accounts for removing the structured diagonal
under the convention $W_{ii}=0$.
Both $\mu_F[H]$ and $K[H]$ are evaluated at prescribed input;
the resulting physical history need not be Gaussian.
The identification of fixed-input neuronal averages with
physical population statistics uses the selected-history
concentration assumption stated in
Sec.~\ref{sec:supp_collective_histories}.
Without open motifs, the collective-history law is absent.

Thus, setting all motif coefficients to zero gives $Q=g^2C$
and $M=0$. Reciprocity contributes $g^2\rho_{(2,\circ)}R$ to $M$,
and the third-order cycle contributes
$g^3\rho_{(3,\circ)}R\star R$.
Transitivity changes $Q$ directly, and when cyclic motifs are present, it can also change $M$ through
the self-consistent response $R$. When cyclic and open motifs coexist, $M$ is deterministic for each prescribed collective history $H$ but can vary across histories because the response $R$ depends on $H$.
All motif contributions are therefore coupled through the same
neuronal moments, response, and, when present, collective history.


\section{Numerical solution of the DMFT}
\label{sec:supp_numerical_algorithm}

We numerically solved the DMFT using coupled bath and cavity
populations, inspired by the theoretical setup of the cavity method. This procedure was
used for the DMFT results throughout the paper, except
Fig.~\ref{fig:transitive_frequency_redistribution}, which used
a deterministic numerical solution of the DMFT closure.

The bath contains $P$ units with states $z_j$, and the cavity
population contains $N_{\mathrm c}$ units with states $y_a$.
Fixed Gaussian projections of the bath outputs $\phi(z_j)$
drive both populations, approximating the Gaussian inputs
of the effective process.
The bath outputs supply the temporal correlations of these
inputs, while the cavity population provides response estimates
and, for open motifs, the collective field.
Both populations evolve according to the effective dynamics
with the same memory kernel and filter.
Agreement between their output correlations therefore provides
a numerical check of covariance self-consistency.

Cyclic motifs contribute causal memory. To implement transitivity,
we apply a causal filter to the projected inputs to reproduce the
temporal covariance $Q$ in \cref{eq:supp_summary_kernels}.
For models with cyclic motifs, we estimate the response $R$ from
local tangent equations along the cavity trajectories. For isolated
transitivity, $R$ has the exponential form in
\cref{eq:pure_transitive_response}. We estimate its amplitude
$\mu$ by averaging $\phi'(z_j)$ over bath units and time steps
within each estimation window.
For mixtures of cyclic and transitive motifs, the cyclic contributions
are summed in $M$, and the transitive filter is constructed from the
same estimated response $R$. During adaptation, we update the memory
and filter coefficients using these estimates. We then hold the final
coefficients fixed during burn-in and measurement while the neuronal
states continue to evolve.

For open motifs, the collective field is computed from the
cavity outputs and fed back into both populations at every
time step, enforcing collective self-consistency.
Both populations receive the same field $H$, multiplied by
their respective local coefficients $u$.
This feedback remains active during measurement.
The local random coefficients remain fixed throughout each
realization.
The structured diagonal subtraction is retained in the cavity
population, whose outputs define the collective field.

The numerical sizes $P$ and $N_{\mathrm c}$ are distinct
from the physical network size $N$.
Increasing $P$ improves the bath approximation, while increasing
$N_{\mathrm c}$ reduces finite-population errors in the cavity
estimates.
Independent realizations reduce sampling uncertainty in
ensemble statistics.
For open motifs, physical variability across collective histories
can persist as these numerical and sampling errors decrease.

Algorithm~\ref{alg:supp_cavity_dmft} summarizes this procedure
for the stationary closed-motif models and the isolated open motifs
studied here. Its \texttt{cavity\_step} routine advances both
populations by one forward-Euler time step.
When the filter is implemented by a finite convolution,
$f_\ell$ acts on the projected input at lag $\ell\Delta t$,
with $L_f$ retained coefficients.

\begin{figure*}[!tp]
\small
\refstepcounter{algorithm}
\label{alg:supp_cavity_dmft}

\algrenewcommand{\algorithmicrequire}{\textbf{Input:}}
\algrenewcommand{\algorithmicensure}{\textbf{Output:}}

\hrule
\vspace{0.5em}
\noindent
\textbf{Algorithm \thealgorithm. Cavity solution of the DMFT}
\par
\vspace{0.3em}
\hrule
\vspace{0.5em}

\begin{algorithmic}[1]

\Require Model parameters; $P,N_{\mathrm c},\Delta t$;
memory and filter settings;
adaptation settings; burn-in and measurement durations;
number of realizations.

\Ensure Neuronal and collective statistics;
response estimates and numerical diagnostics.

\Statex

\For{each realization}

    \State Draw independent matrices
    $J^{\mathrm b}\in\mathbb R^{P\times P}$ and
    $J^{\mathrm c}\in\mathbb R^{N_{\mathrm c}\times P}$
    with i.i.d. $\mathcal N(0,1/P)$ entries;
    set $J^{\mathrm b}_{jj}=0$.

    \State Draw initial states and, for an active open family,
    the required standard Gaussian variables $U$ or $V$.
    Assign receiving coefficients $u$ in both populations
    and readout coefficients $v$ in the cavity according to
    $(u,v)=(AU,1)$ for convergence or $(B,V)$ for divergence,
    using the prescribed motif strengths.
    Keep the matrices and local coefficients fixed.

    \State Initialize the stored histories of neuronal outputs
    $\phi(z),\phi(y)$, projected inputs
    $\xi^{\mathrm b},\xi^{\mathrm c}$, and, when required,
    trajectory responses $G$.

    \State Initialize $M=0$ and the identity filter:
    $f_0=1$, $f_{\ell>0}=0$.

    \If{response estimation is required}

        \State Initialize a trial response $R$ and construct
        the corresponding memory kernel $M$ and causal filter
        through the closure equations.
        Require a nonnegative input spectrum.
        Without transitivity, retain the identity filter.

        \While{the stopping criterion is unmet and
               the adaptation limit is not reached}

            \State \Call{cavity\_step}{}

            \State Estimate $R$ by averaging
            $\phi'(y_a(t))G_a(t,s)$ over cavity neurons
            and response cohorts at equal lag $t-s$.

            \State For isolated transitivity, instead estimate the bath mean
derivative $\mu=\langle\phi'(z)\rangle$ and use $R_0=0$ and
$R_\ell=\mu(1-\Delta t)^{\ell-1}$ for $\ell\geq1$,
where $\ell\Delta t$ is the time elapsed since the perturbation.

            \State When an adaptation update is due, update $M$ and the
filter using the response estimates accumulated over the
estimation window.

        \EndWhile

        \State Construct the final $M$ and filter
        from the retained estimates and hold them fixed
        during subsequent burn-in and measurement.
        Record whether adaptation converged.

    \EndIf

    \For{each burn-in time step}
        \State \Call{cavity\_step}{}
    \EndFor

        \For{each measurement time step}
        \State \Call{cavity\_step}{}
        \State At the prescribed sampling times, record neuronal
        and collective observables. For open motifs, record the
        field $H^n$ used in the Euler update. The divergent runs
        store the cavity state $y^n$, and the convergent runs
        store $y^{n+1}$.
        \State Where applicable, measure $R$ without updating
        the memory kernel or filter.
    \EndFor

    \State Assess stationarity and consistency of the
    response, bath--cavity statistics, and input covariance.
    Record numerical diagnostics separately from
    dynamical-state classification.

\EndFor

\Statex

\Procedure{cavity\_step}{}

    \State
    $\xi^{\mathrm b,n}\gets
    J^{\mathrm b}\phi(z^n)$,
    \quad
    $\xi^{\mathrm c,n}\gets
    J^{\mathrm c}\phi(z^n)$.

    \If{an isolated open motif is active}

        \State
        $H^n\gets N_{\mathrm c}^{-1/2}
        \sum_a v_a\phi(y_a^n)$,
        \quad $M\gets0$.

        \State
        $\eta^{\nu,n}\gets\sigma\xi^{\nu,n}$,
        \quad $\nu\in\{\mathrm b,\mathrm c\}$.

    \Else

        \State $H^n\gets0$.

        \State Apply the current causal filter to
        $g\xi^\nu$ to obtain $\eta^{\nu,n}$,
        $\nu\in\{\mathrm b,\mathrm c\}$,
        using a finite convolution or a recursive implementation.

    \EndIf

\State When estimating $R$ from tangent equations, sample
$\phi'(y_a^n)G_a(t_n,s)$ at the current lag before advancing
the states and tangents. During adaptation, if $M$ is updated
at every step, use the updated kernel in the memory calculation below.

    \State Compute each population's memory input
    by causal quadrature over its stored output history.

    \State Advance both populations simultaneously by
    forward Euler from their pre-update states, including
    the Gaussian, memory, and collective inputs.
    For open motifs, include
    $-u_av_a\phi(y_a^n)/\sqrt{N_{\mathrm c}}$
    in the cavity drift.

    \State When estimating $R$ from tangent equations,
    advance $G_a(t,s)$ using the pre-update states and
    the same causal discretization.
    Treat the bath inputs, collective input, and current
    closure coefficients as unperturbed in this derivative.

    \State Update the stored histories.

\EndProcedure

\end{algorithmic}

\vspace{0.5em}
\hrule
\end{figure*}



\section{Finite-size connectivity ensembles}
\label{sec:supp_finite_ensembles}

Here, we describe the algorithms we used to generate the connectivity matrices for the finite-size simulations.
All constructions below apply to $i\ne j$, and all diagonal matrix elements are removed, unless stated otherwise.

\paragraph{Independent and open-motif ensembles.}
For independent connectivity, we used
\begin{equation}
W_{ij}=\frac{g}{\sqrt N}Z_{ij},
\end{equation}
where $Z_{ij}\sim\mathcal N(0,1)$.
Convergent and divergent motifs were generated by
\begin{equation}
\begin{aligned}
W_{ij}^{\mathrm{conv}}
&=\frac{g}{\sqrt N}
\left[
\sqrt{1-\rho_{\mathrm{conv}}}\,Z_{ij}
+\sqrt{\rho_{\mathrm{conv}}}\,U_i
\right],\\
W_{ij}^{\mathrm{div}}
&=\frac{g}{\sqrt N}
\left[
\sqrt{1-\rho_{\mathrm{div}}}\,Z_{ij}
+\sqrt{\rho_{\mathrm{div}}}\,V_j
\right],
\end{aligned}
\label{eq:supp_open_generators}
\end{equation}
where $U_i,V_j\sim\mathcal N(0,1)$.
For $0\leq\rho_{\mathrm{conv}},\rho_{\mathrm{div}}\leq1$,
these constructions give off-diagonal variance $g^2/N$ and,
for mutually distinct indices,
\begin{equation}
\begin{aligned}
\left\langle W_{ij}^{\mathrm{conv}}
W_{ik}^{\mathrm{conv}}\right\rangle_W
&=\frac{g^2}{N}\rho_{\mathrm{conv}},\\
\left\langle W_{ji}^{\mathrm{div}}
W_{ki}^{\mathrm{div}}\right\rangle_W
&=\frac{g^2}{N}\rho_{\mathrm{div}}.
\end{aligned}
\end{equation}
The two open families were simulated separately.
Removing the diagonal also removes the structured self-input,
as required by Eq.~\eqref{eq:supp_open_input_exact}.

\paragraph{Cyclic motifs.}
We used the following constructions for second-, third-, and
fourth-order cyclic motifs.

\smallskip
\noindent\textit{Second order.}
For each unordered pair $i<j$, we drew independent
$a_{ij},b_{ij}\sim\mathcal N(0,1)$ and set
\begin{equation}
\begin{aligned}
W_{ij}&=\frac{g}{\sqrt N}a_{ij},\\
W_{ji}&=\frac{g}{\sqrt N}
\left[
\rho_{(2,\circ)}a_{ij}
+\sqrt{1-\rho_{(2,\circ)}^2}\,b_{ij}
\right].
\end{aligned}
\label{eq:supp_reciprocal_generator}
\end{equation}
Different unordered pairs are independent.
This construction gives
$\langle W_{ij}^2\rangle_W=g^2/N$ and
$\langle W_{ij}W_{ji}\rangle_W
=g^2\rho_{(2,\circ)}/N$
exactly at finite $N$, for
$-1\leq\rho_{(2,\circ)}\leq1$.

When reciprocity is combined with either open family,
$J$ denotes the residual connectivity in
Eq.~\eqref{eq:supp_open_representation}, independent of the
Gaussian open-motif coefficients.
It has variance
$\sigma^2/N=g^2(1-\rho_{\mathrm{conv}}-\rho_{\mathrm{div}})/N$
and reciprocal covariance $g^2\rho_{(2,\circ)}/N$.
Consequently,
\begin{equation}
0\leq\left\langle(J_{ij}\pm J_{ji})^2\right\rangle_W
=\frac{2g^2}{N}
\left[1-\rho_{\mathrm{conv}}-\rho_{\mathrm{div}}
\pm\rho_{(2,\circ)}\right],
\end{equation}
which requires
\begin{equation}
|\rho_{(2,\circ)}|
\leq1-\rho_{\mathrm{conv}}-\rho_{\mathrm{div}}.
\label{eq:supp_reciprocal_compatibility}
\end{equation}

\smallskip
\noindent\textit{Third order.}
For  $Z_{ij}\sim\mathcal N(0,1)$, we used
\begin{equation}
\begin{aligned}
W_{ij}
&=\frac{g}{\sqrt N\,s_{3,N}}
\left[
Z_{ij}+\frac{b_3}{\sqrt N}(Z^2)_{ji}
\right],\\
s_{3,N}^2&=1+c_Nb_3^2,
\qquad c_N=\frac{N-2}{N}.
\end{aligned}
\label{eq:supp_third_cycle_generator}
\end{equation}
The normalization fixes the ensemble off-diagonal variance
at $g^2/N$. For mutually distinct indices,
\begin{equation}
\left\langle W_{ij}W_{jk}W_{ki}\right\rangle_W
=\frac{g^3}{N^2}
\frac{3b_3+b_3^3/N}{s_{3,N}^3}.
\end{equation}
We determine $b_3$ from
\begin{equation}
\rho_{(3,\circ)}
=\frac{3b_3+b_3^3/N}
{\left(1+c_Nb_3^2\right)^{3/2}},
\label{eq:supp_third_cycle_calibration}
\end{equation}
selecting the root closest to zero. This choice ensures
$b_3\to0$ as $\rho_{(3,\circ)}\to0$, continuously recovering
the i.i.d. Gaussian ensemble at zero motif strength.

\smallskip
\noindent\textit{Fourth order.}
The fourth-order generator combines a transposed three-step
path with correction terms that reduce unwanted diamond
and sixth-order motif correlations. Define
\begin{equation}
\begin{aligned}
(P_3)_{ij}
&=\sum_{k,l}^{\mathrm{distinct}}Z_{ik}Z_{kl}Z_{lj},\\
(Q_\diamond)_{ij}
&=\sum_{k,l}^{\mathrm{distinct}}Z_{ik}Z_{jl}Z_{kl},\\
(Q_6)_{ij}
&=\sum_{k,l,m,n}^{\mathrm{distinct}}\Big[
Z_{jk}Z_{kl}Z_{im}Z_{mn}Z_{nl}\\
&\qquad\qquad
+Z_{ki}Z_{jl}Z_{km}Z_{mn}Z_{nl}\\
&\qquad\qquad
+Z_{kl}Z_{li}Z_{km}Z_{mn}Z_{nj}
\Big].
\end{aligned}
\label{eq:supp_fourth_cycle_polynomials}
\end{equation}
All indices are mutually
distinct.
The generated matrix is
\begin{equation}
\begin{aligned}
\mathcal W
&=Z+\frac{b_4}{N}P_3^{\mathsf T}
-\frac{2b_4^2}{N}Q_\diamond
-\frac{3b_4^2}{2N^2}Q_6,\\
s_{4,N}^2
&=\frac{1}{N(N-1)}
\sum_{i\ne j}\mathcal W_{ij}^2,\\
W_{ij}
&=\frac{g}{\sqrt N\,s_{4,N}}\mathcal W_{ij}.
\end{aligned}
\label{eq:supp_fourth_cycle_generator}
\end{equation}
The normalization is computed separately for each realization,
fixing its off-diagonal second moment to $g^2/N$.

We calibrate $b_4$ numerically at the simulated network size
using the distinct-cycle statistic
\begin{equation}
\begin{aligned}
\widehat\rho_{(4,\circ)}
&=\frac{1}{Ng^4}
\sum_{i,j,k,l}^{\mathrm{distinct}}
W_{ij}W_{jk}W_{kl}W_{li}.
\end{aligned}
\label{eq:supp_fourth_cycle_estimator}
\end{equation}
We initialize $b_4$ with the root closest to zero of the
approximate relation $4b_4-34b_4^3=\rho_{(4,\circ)}$.
We then iteratively adjust $b_4$ using a linear approximation
based on the two most recent trial values, matching the
average $\widehat\rho_{(4,\circ)}$ over pilot matrices
constructed using \cref{eq:supp_fourth_cycle_generator}
to the target.


\paragraph{Third-order transitive motifs.}
We used two independent Gaussian base matrices
$Z^{(1)},Z^{(2)}$ and constructed
\begin{equation}
W_{ij}
=\frac{s}{\sqrt N}
\left[Z^{(1)}_{ij}+Z^{(2)}_{ij}\right]
+\frac{\beta}{N}
\left(Z^{(1)}Z^{(2)}\right)_{ij}.
\label{eq:supp_transitive_generator}
\end{equation}
With $c_N=(N-2)/N$ as above, Gaussian contractions give
\begin{equation}
\begin{aligned}
N\left\langle W_{ij}^2\right\rangle_W
&=2s^2+c_N\beta^2,\\
N^2\left\langle W_{ij}W_{jk}W_{ik}\right\rangle_W
&=s^2\beta,
\end{aligned}
\label{eq:supp_transitive_generator_moments}
\end{equation}
for mutually distinct $i,j,k$.
We therefore choose
\begin{equation}
2s^2+c_N\beta^2=g^2,
\qquad
s^2\beta=g^3\rho_\triangle.
\label{eq:supp_transitive_generator_calibration}
\end{equation}
The first condition fixes the variance and the second fixes
the transitive moment. We select the branch continuously
connected to $s=g/\sqrt2,\beta=0$ at $\rho_\triangle=0$.
This branch covers 
$|\rho_\triangle| \leq 1/(3\sqrt{3c_N})$.

\section{Finite-network simulations and measurements}
\label{sec:supp_finite_simulations}

\paragraph{Finite-size network dynamics.}
For each connectivity realization, we integrated the rate
equations with $\phi(x)=\tanh x$ using standard Euler method:
\begin{equation}
x_i^{n+1}
=(1-\Delta t)x_i^n
+\Delta t\sum_{j\ne i}W_{ij}\phi(x_j^n).
\label{eq:supp_finite_euler}
\end{equation}
All neuronal inputs are evaluated from the same pre-update
state. We impose a burn-in phase to avoid transient effects, and conduct 
analysis from the post-burn-in dynamics.

\paragraph{Measurements.}
We compute the output autocorrelation within each
realization by subtracting each neuron's temporal mean output
and averaging the lagged products over neurons and time.
The correlation time $\tau_{1/e}^{\phi}$ is its first crossing of
$e^{-1}$ after normalization by the zero-lag value. For isolated transitive and cyclic motifs, we report the mean
timescale across realizations.
For open motifs, we average the crossing times over accepted initial conditions within each realization and report the median and interquartile range across realizations. The median characterizes typical behavior because a few long correlation times can substantially raise the mean.

For each accepted convergent DMFT trajectory, we measured the population
variance $V_x(t)$ using eight independent draws of the Gaussian
bath-to-neuron connectivity, with the same bath activity and collective
field $Y(t)$ for all eight. We computed $\operatorname{Var}_t[V_x]$
for each draw and averaged the eight estimates.
For the inset in \cref{fig:fig4}(b), we compute the collective
output $Y_N(t)=N^{-1/2}\sum_j\phi(x_j(t))$ along each accepted
finite-network trajectory and solve
$(\partial_t+1)\widetilde Y_N=Y_N$. We linearly interpolate
between saved samples and initialize the filter at the first
post-burn-in value of $Y_N$. With $D=g^2\rho_{\mathrm{conv}}\widetilde Y_N^2$, the temporal
variance decomposes as
\[
\begin{aligned}
\operatorname{Var}_t[V_{x,N}]
&= \underbrace{\operatorname{Var}_t[D]}_{V_D}
 + \underbrace{\operatorname{Var}_t[V_{x,N}-D]}_{V_R} \\
&\quad + \underbrace{2\operatorname{Cov}_t(D,V_{x,N}-D)}_{2C_{DR}}.
\end{aligned}
\]
 Each term is averaged over accepted initial
conditions within each realization. Then, we take the median of each
term separately across realizations at each $N$.

\paragraph{Dynamical classification and realization selection.}
For the finite-network comparisons, the retained runs passed
stationarity tests and had a finite-time largest Lyapunov exponent
above $5\times10^{-3}$. For isolated transitivity, every run satisfied the bound of $0.10$
on the absolute time-averaged population mean. For open motifs, we applied the same Lyapunov cutoff
to finite networks and DMFT and required a positive exponent in at
least four of five equal-duration post-burn-in blocks. We also
required $|\langle\bar{x}\rangle_t|\leq 3\,\mathrm{SE}$, where
$\mathrm{SE}$ is the sample standard deviation of the five block
means of $\bar{x}$ divided by $\sqrt{5}$. To check stationarity in each open-motif trajectory, we required
the coefficient of variation across the five blocks to be below
$0.15$ for the block means of $V_x(t)$ and below $0.70$ for its
within-block temporal variances. We retained
an open-motif realization if at least two of its four initial
conditions passed. We averaged each observable over the accepted
runs within each realization and gave each retained realization
equal weight.

For finite networks, the finite-time largest Lyapunov exponent
was estimated by evolving the tangent equation,
\begin{equation}
\dot d_i(t)
=-d_i(t)+\sum_{j\ne i}
W_{ij}\phi'(x_j(t))d_j(t),
\label{eq:supp_finite_tangent}
\end{equation}
using the same Euler discretization as the neuronal dynamics.
The tangent vector was renormalized every ten time steps,
and the exponent was estimated from the accumulated logarithmic
norm growth after burn-in.
The same procedure was applied to the coupled bath--cavity
DMFT dynamics, including perturbations of both populations
and the resulting variations in the collective fields,
the inputs generated by the bath, and the memory terms.
The adapted closure coefficients were held fixed during
measurement.


\section{Deterministic solution of the stationary transitive DMFT}
\label{sec:supp_deterministic_transitive}
For Fig.~\ref{fig:transitive_frequency_redistribution}, we solved
the isolated-transitive stationary closure directly.
The effective neuronal equation and its stationary DMFT solution are 
\begin{equation}
\begin{aligned}
(\partial_t+1)x(t)&=\eta(t),\\
x(t)&=\int_0^\infty ds\,e^{-s}\eta(t-s).
\end{aligned}
\label{eq:supp_deterministic_stationary_solution}
\end{equation}
Since $\eta$ is a centered Gaussian field, $x$ is a centered Gaussian process. Its covariance $C_x$ determines the output covariance $C$ and the mean slope $\mu=\langle\phi'(x)\rangle$, where the brackets denote an average over the stationary effective process.

In stationarity, exchanging the two observation times reverses
the time lag, so the two integrals in \cref{eq:Dtriangle_subsection}
have Fourier transforms $\widehat R(\omega)S_\phi(\omega)$ and
$\widehat R(-\omega)S_\phi(\omega)$, respectively.
Their sum is $2S_\phi(\omega)\operatorname{Re}\widehat R(\omega)$,
where \cref{eq:pure_transitive_response} gives
$\widehat R(\omega)=\mu/(1+i\omega)$ and hence
$\operatorname{Re}\widehat R(\omega)=\mu/(1+\omega^2)$.

Combining \cref{eq:transitive_spectral_factor} with
$S_x(\omega)=S_\eta(\omega)/(1+\omega^2)$ gives
$S_x(\omega)=g^2S_\phi(\omega)K_\triangle(\omega^2)$.
Writing $u=\omega^2$, the spectral weighting and its derivative are
\[
K_\triangle(u)
=\frac{1}{1+u}+\frac{2g\rho_\triangle\mu}{(1+u)^2},
\qquad
\frac{\dd K_\triangle}{\dd u}
=-\frac{1+u+4g\rho_\triangle\mu}{(1+u)^3}.
\]
For positive $\rho_\triangle$, the weighting decreases with
frequency. For negative $\rho_\triangle$, its maximum remains
at zero frequency as long as $4g|\rho_\triangle|\mu\leq1$.
When $4g|\rho_\triangle|\mu>1$, the derivative is positive at
$u=0$ and changes sign at $u=4g|\rho_\triangle|\mu-1$.
The weighting therefore peaks at
$\omega_*=\sqrt{4g|\rho_\triangle|\mu-1}$.
This condition locates the maximum of $K_\triangle$.
The peak of the activity spectrum $S_x$ also depends on the
self-consistent output spectrum $S_\phi$.

We implemented the closure on a finite periodic time grid
using forward Euler,
$x^{n+1}=(1-\Delta t)x^n+\Delta t\,\eta^n$.
We used $N_{\mathrm t}=65\,536$ grid points, with an unscaled
forward discrete Fourier transform and an inverse normalized
by $1/N_{\mathrm t}$.
With the Fourier convention $e^{-i\omega n\Delta t}$,
\begin{equation}
\begin{aligned}
\left[e^{i\omega\Delta t}-(1-\Delta t)\right]\widehat x(\omega)
&=\Delta t\,\widehat\eta(\omega),\\
\mathcal G_{\Delta t}(\omega)
&=\frac{\Delta t}
{e^{i\omega\Delta t}-(1-\Delta t)}.
\end{aligned}
\label{eq:supp_deterministic_euler_response}
\end{equation}
Hence $\widehat x=\mathcal G_{\Delta t}\widehat\eta$.
The transfer function from an additive input perturbation to the mean neuronal output is $\mu\mathcal G_{\Delta t}$. Substituting this response into the transitive covariance closure gives
\begin{equation}
\begin{aligned}
\widehat Q(\omega)
&=\left[g^2+2g^3\rho_\triangle\mu\,
\operatorname{Re}\mathcal G_{\Delta t}(\omega)\right]
\widehat C(\omega),\\
\widehat C_x(\omega)
&=|\mathcal G_{\Delta t}(\omega)|^2\widehat Q(\omega).
\end{aligned}
\label{eq:supp_deterministic_spectral_closure}
\end{equation}

The filter $\mathcal G_{\Delta t}$ is computed once.
For each trial output covariance $C$, we determine
$q=C_x(0)$ by evaluating the inverse transform at zero lag:
\begin{equation}
\begin{aligned}
q={}&\frac{1}{N_{\mathrm t}}\sum_k
|\mathcal G_{\Delta t}(\omega_k)|^2\\
&\quad\times
\left[g^2+2g^3\rho_\triangle\mu(q)
\operatorname{Re}\mathcal G_{\Delta t}(\omega_k)\right]
\widehat C(\omega_k),\\
\mu(q)&=\left\langle
\operatorname{sech}^2(\sqrt q\,Z)\right\rangle_Z,
\end{aligned}
\label{eq:supp_deterministic_variance_consistency}
\end{equation}
where $N_{\mathrm t}$ is the number of time-grid points
and $Z$ is standard Gaussian.
Solving this scalar equation fixes $q$ and $\mu$.
We then compute $\widehat C_x$ from
Eq.~\eqref{eq:supp_deterministic_spectral_closure}
and inverse-transform it to obtain $C_x(\tau)$.

At each lag, the two neuronal states are jointly Gaussian
with variance $q$ and correlation coefficient
$r_\tau=C_x(\tau)/q$. The updated output covariance is therefore
\begin{equation}
\begin{aligned}
C_{\mathrm{new}}(\tau)
={}&\int Dz_1\,Dz_2\,\tanh(\sqrt q\,z_1)\\
&\quad\times\tanh\!\left(
\sqrt q\left[r_\tau z_1+\sqrt{1-r_\tau^2}\,z_2\right]
\right),
\end{aligned}
\label{eq:supp_deterministic_covariance_update}
\end{equation}
where $Dz=e^{-z^2/2}dz/\sqrt{2\pi}$.
In particular, $C_{\mathrm{new}}(0)=1-\mu(q)$.
We iterate this covariance map to numerical convergence
to the fixed point $C_{\mathrm{new}}=C$.


\section{Numerical parameters}
\label{sec:supp_numerical_parameters}

Table~\ref{tab:supp_simulation_parameters} summarizes the main
simulation settings.
Finite networks used $N=3200$, except for the open-motif size
scans, which used $N=100,200,400,800,1600,3200$ at motif
strengths $0$ and $0.10$.
The cavity solvers used $P=N_{\mathrm c}=3200$, except for
the open-motif strength scans, which used $P=25600$ and
$N_{\mathrm c}=3200$. Statistics were computed from post-burn-in samples
(sampling interval $0.50$ for open motifs and $\Delta t$
otherwise).
The deterministic scan in
Fig.~\ref{fig:transitive_frequency_redistribution} used
$g=2,3,\ldots,8$ and
$\rho_\triangle=-0.20,-0.15,\ldots,0.50$,
with $\Delta t=0.05$.
Panel (a) uses $g=5$; the low-frequency cutoff in panel (b)
is $\omega_c=0.1$. The connectome mixtures and transitivity scan used response, memory,
and filter horizons of $150$, $300.10$, and $300$, respectively. For these runs, the relative self-consistency tolerances were $3\%$
for the response, $6\%$ for the memory kernel and its components,
and $3\%$ for the transitive contribution to the input spectrum.
The stationarity check compared the two halves of the measurement
window with a tolerance of $15\%$.
The transitivity-only and i.i.d.\ controls in
\cref{fig:bio_context}(a,b) and the transitivity-only \textbf{O}
control in \cref{fig:bio_response_memory}(e--g) used response, memory, and filter horizons of 25, 50.10, and 50,
respectively.

\begin{table*}[t]
\centering
\caption{Standard numerical simulation parameters and retained realization counts.
$n_{\mathrm{ret}}$ is the number of retained realizations per
plotted point in finite networks / DMFT out of $200$ realizations for each set of parameters (except for the connectome simulations). 
$T_{\mathrm{pre}}^{\mathrm{fin}}$ and
$T_{\mathrm{pre}}^{\mathrm{DMFT}}$ denote burn-in durations,
followed by measurement for $T_{\mathrm{obs}}$.
$\tau_{\max}$ denotes the upper lag bound for correlation-time measurements.
For open motifs, observables are averaged over accepted initial
conditions within each connectivity realization. At every $N$,
the DMFT reference lines in the size scans use the same
185 convergent and 190 divergent realizations at motif strength
$0.10$.
Connectome realizations were matched by ID and seed within each
comparison after quality selection. The mixture count includes the
transitivity-only/i.i.d.\ insets. The listed connectome burn-in and
observation times apply to the runs with response horizon $150$. Connectome Lyapunov estimates used 600 time units for settling
and tangent alignment, followed by 1500--6000 time units
of measurement.
The \textbf{A/O} coefficients are specified in
Sec.~\ref{sec:supp_connectome_methods}; motif removal leaves the
remaining coefficients unchanged.}
\label{tab:supp_simulation_parameters}
\label{tab:supp_time_parameters}
\begingroup
\small
\setlength{\tabcolsep}{3pt}
\renewcommand{\arraystretch}{1.12}
\begin{tabular*}{\textwidth}{@{}l@{\extracolsep{\fill}}cccccccc@{}}
\hline
\rule{0pt}{2.6ex}Study & $g$ & Motif-strength grid & $\Delta t$
& $T_{\mathrm{pre}}^{\mathrm{fin}}$
& $T_{\mathrm{pre}}^{\mathrm{DMFT}}$
& $T_{\mathrm{obs}}$
& $\tau_{\max}$
& $n_{\mathrm{ret}}^{\mathrm{fin}}/n_{\mathrm{ret}}^{\mathrm{DMFT}}$\\
\hline
Convergent: strength scans & 2 & $0,0.02,\ldots,0.10$
& 0.10 & 150 & 150 & 1350 & 300 & See below\\
Divergent: strength scans & 2 & $0,0.02,\ldots,0.10$
& 0.10 & 150 & 150 & 1350 & 300 & See below\\
Open: size scans & 2 & $0,\ 0.10$
& 0.10 & 150 & -- & 1350 & 300 & See below\\
Reciprocal & 2 & $-0.20,-0.15,\ldots,0.10$
& 0.10 & 150 & 300 & 1350 & 150 & 197--200 / 188--200\\
Reciprocal: refined points & 2 & $0.15,\ 0.20$
& 0.10 & 200 & 400 & 1800 & 200 & 200 / 200\\
Third-order cyclic & 2 & $-0.20,-0.15,\ldots,0.20$
& 0.05 & 300 & 450 & 2700 & 450 & 198--200 / 198--200\\
Fourth-order cyclic & 2 & $-0.20,-0.15,\ldots,0.20$
& 0.05 & 300 & 450 & 2700 & 450 & 191--200 / 199--200\\
Transitive & 2 & $-0.10,-0.075,\ldots,0.10$
& 0.05 & 150 & 150 & 1350 & 150 & 200 / 199--200\\
Connectome mixtures & $1.5,2,\ldots,3.5$ & \textbf{A/O} mixtures
& 0.05 & -- & 301 & 5719 & 300 & -- / 26--30\\
Connectome transitivity scan & 2 & $0,0.10,\ldots,0.50$
& 0.05 & -- & 301 & 5719 & -- & -- / 20\\
\hline
\end{tabular*}

\par\medskip
\begin{tabular*}{\textwidth}{@{}l@{\extracolsep{\fill}}cccccc@{}}
\hline
\multicolumn{7}{@{}l@{}}{\rule{0pt}{2.6ex}\textit{Open motifs: retained finite-network realizations in the network size scans}}\\
\hline
$N$ & 100 & 200 & 400 & 800 & 1600 & 3200\\
\hline
i.i.d.\ ($\rho=0$) & 51 & 129 & 187 & 195 & 199 & 200\\
Convergent ($\rho_{\rm conv}=0.10$) & 44 & 103 & 160 & 182 & 190 & 194 \\
Divergent ($\rho_{\rm div}=0.10$)   & 48 & 109 & 161 & 178 & 188 & 186 \\
\hline
\end{tabular*}

\par\medskip
\begin{tabular*}{\textwidth}{@{}l@{\extracolsep{\fill}}cccccc@{}}
\hline
\multicolumn{7}{@{}l@{}}{\rule{0pt}{2.6ex}\textit{Open motifs: retained realizations in the motif strength scans}}\\
\hline
$\rho_{\mathrm{conv}}$ or $\rho_{\mathrm{div}}$
& 0 & 0.02 & 0.04 & 0.06 & 0.08 & 0.10\\
\hline
Convergent, finite & 200 & 200 & 198 & 199 & 196 & 194 \\
Convergent, DMFT   & 200 & 200 & 200 & 197 & 196 & 185 \\
Divergent, finite  & 200 & 200 & 198 & 196 & 191 & 186 \\
Divergent, DMFT    & 200 & 200 & 199 & 196 & 195 & 190 \\
\hline
\end{tabular*}
\par\smallskip
\endgroup
\end{table*}


\section{Connectome data and motif estimates}
\label{sec:supp_connectome_methods}

We used the publicly released larval zebrafish synapse table
associated with the circuit analyses in
Refs.~\cite{yang2023cyclic,vishwanathan2024predicting}.\footnote{
The data set is available at
\url{https://seunglab.org/zebrafish/data/}.}
After discarding records with missing or nonfinite neuron
identifiers, we retained neurons with more than 50 outgoing
and 100 incoming synapse records, counted over the full table.
 The resulting network contains 442 neurons,
6,336 directed connected pairs, and 10,873 synapses.

Following the degree-corrected two-block approach of
Ref.~\cite{yang2023cyclic}, we independently partitioned the
binary directed adjacency into two modules.
The number of modules was fixed at two, while their memberships
and sizes were inferred from the connectivity.
For each candidate partition, we maximized the log-likelihood
over the degree and block-connectivity parameters, obtaining
the profile log-likelihood $\ell_{\mathrm{prof}}$.
We minimized
\begin{equation}
\mathcal J
=-\ell_{\mathrm{prof}}
+\frac12\log\frac{442!}{n_1!n_2!},
\label{eq:supp_connectome_partition_objective}
\end{equation}
where $n_1,n_2$ are the module sizes.
The second term is a weighted partition-description penalty,
based on the number of assignments with those sizes.

We retained the lowest objective found over 20 annealing runs
with spectral, perturbed spectral, or random initialization,
each followed by greedy single-neuron reassignment.
Thirteen runs reached an objective within $10^{-7}$ of the
best value, with a mean pairwise Rand index of $1.000$.
The resulting modules contain 209 and 233 neurons, denoted
\textbf{A} and \textbf{O}, respectively. We verified their correspondence with
the axial and oculomotor modules by matching neuron identities
to the authors' publicly released SBM assignments
\cite{vishwanathan2024predicting}: 419 of 424 shared neurons
with an axial or oculomotor label agreed with our assignments
(98.8\%). All 442 neurons were retained in the module analysis,
and memberships were held fixed for the motif estimates below.

Within each module, let $w_{ij}$ be the number of synapses
from neuron $j$ to neuron $i$, and let $n$ be the module size.
We centered and normalized the counts over all off-diagonal
pairs, including absent connections:
\begin{equation}
\begin{aligned}
\bar w&=\frac{1}{n(n-1)}\sum_{i\ne j}w_{ij},\\
X_{ij}&=w_{ij}-\bar w\quad(i\ne j),\qquad X_{ii}=0,\\
s_w^2&=\frac{1}{n(n-1)}\sum_{i\ne j}X_{ij}^2.
\end{aligned}
\label{eq:supp_connectome_centering}
\end{equation}
The reciprocal, third-order cyclic, and transitive coefficients
are
\begin{equation}
\begin{aligned}
\rho_{(2,\circ)}
&=\frac{\sum_{i\ne j}X_{ij}X_{ji}}
{n(n-1)s_w^2},\\
\rho_{(3,\circ)}
&=\frac{\sqrt n\sum_{i,j,k}^{\mathrm{distinct}}
X_{ij}X_{jk}X_{ki}}
{n(n-1)(n-2)s_w^3},\\
\rho_\triangle
&=\frac{\sqrt n\sum_{i,j,k}^{\mathrm{distinct}}
X_{ij}X_{jk}X_{ik}}
{n(n-1)(n-2)s_w^3}.
\end{aligned}
\label{eq:supp_connectome_motif_estimators}
\end{equation}
The normalizations are chosen here to match the dense DMFT.

In the order $(\rho_{(2,\circ)},\rho_{(3,\circ)},\rho_\triangle)$,
the count-weighted estimates are approximately
$(0.178,0.303,0.456)$ for \textbf{A} and $(0.034,0.235,0.126)$ for \textbf{O}.
We use the count-weighted estimates without subtracting a null mean,
setting the weak reciprocal coefficient in \textbf{O} to zero.
We vary the overall gain $g$ independently.

\section{Open-motif scaling and spectral outliers}
\label{sec:supp_open_scaling}

The off-diagonal connectivity variance is
$\langle W_{ij}^2\rangle_W=g^2/N$ across motif families,
allowing their effects to be compared at fixed coupling variance. For an isolated open family, let $\kappa_N$
denote the covariance of distinct edges sharing a target
(convergence) or source (divergence). We choose $\kappa_N=g^2\rho/N$, with
$0\le\rho\le1$ independent of $N$.

The role of this scaling follows directly from the structured
input. The convergent and divergent components have entries
$\sqrt{\kappa_N}U_i$ and $\sqrt{\kappa_N}V_j$, respectively,
with standard Gaussian local coefficients. Apart from the
removed diagonal, their neuronal inputs are therefore
\begin{equation}
\sqrt{N\kappa_N}\,U_iY_N(t)
\qquad\text{or}\qquad
\sqrt{N\kappa_N}\,S_N(t).
\label{eq:supp_open_input_scaling}
\end{equation}
For the order-one collective fields considered in our closure,
the input amplitude scales as $\sqrt{N\kappa_N}$.
Representative weak, intermediate, and strong
scalings therefore give
\begin{equation}
\begin{array}{c|c|c}
 & \kappa_N & \sqrt{N\kappa_N}\\ \hline
\text{weak} & N^{-2} & N^{-1/2}\\
\text{intermediate (here)} & N^{-1} & 1\\
\text{strong} & N^{-1/2} & N^{1/4}
\end{array}
\label{eq:supp_open_scaling_regimes}
\end{equation}
where entries indicate scaling with $N$.
Weak scaling suppresses the feedback of these centered
fluctuations, whereas our scaling retains it at order one.
Further, the fixed marginal variance imposes
$|\kappa_N|\le g^2/N$ by Cauchy--Schwarz.
The strong regime therefore requires a different
weight-variance scaling. Hence, our choice is the largest admissible
covariance order under the common normalization.

For a fixed number $M$ of populations, with $N_a=f_aN$
neurons in population $a$ and fixed $f_a>0$, the same scaling
allows collective input contributions within each population
to remain $O(1)$, provided the corresponding normalized
collective fields remain $O(1)$.

Biologically, the intermediate scaling used here provides
an idealized description of shared-source or shared-target
organization within local circuits. For example, divergent
motifs could potentially generate shared input and nonvanishing cross-correlations, as in our model. Retaining these possible local
effects in the dense, large-$N$ limit motivates our scaling choice.


The open-motif construction contains a low-rank component. Consider $\rho=1$, where the independent random component vanishes
for either isolated open family. For convergence, before
removing the diagonal,
\begin{equation}
L=\frac{g}{\sqrt N}U\mathbf1^{\mathsf T},
\qquad
\lambda_L=gZ_N,\qquad
Z_N=\frac1{\sqrt N}\sum_iU_i.
\label{eq:supp_open_rank_one_endpoint}
\end{equation}
Thus $L$ is rank one, with one order-one eigenvalue;
$Z_N$ is standard Gaussian. The divergent construction is
its transpose. Under our convention $W_{ii}=0$, however,
$W=L-\operatorname{diag}(L)$ is generally full rank.
Writing $d_i=gU_i/\sqrt N$, the eigenvalue equation
$Wr=\lambda r$ gives
\[
(\lambda+d_i)r_i=d_i\sum_jr_j.
\]
Solving for $r_i$ and summing over $i$ yields, away from
the diagonal poles,
\begin{equation}
1=\sum_i\frac{d_i}{\lambda+d_i}
\simeq \frac{gZ_N}{\lambda}-\frac{g^2}{\lambda^2}.
\label{eq:supp_open_endpoint_secular}
\end{equation}
The expansion holds for $\lambda$ bounded away from zero
and uses $\sum_i d_i=gZ_N$ and
$\sum_i d_i^2\to g^2$; higher-order terms vanish as
$N\to\infty$.
Consequently, two eigenvalues approach the roots
\begin{equation}
\lambda_\pm\simeq
\frac g2\left(Z_N\pm\sqrt{Z_N^2-4}\right),
\label{eq:supp_open_endpoint_outliers}
\end{equation}
while the remaining eigenvalues approach zero in probability.
Although the removed diagonal has vanishing norm, its effect
on these outliers remains finite because the structured
matrix is nonnormal.

Coexisting convergence and divergence can produce a growing
spectral scale. To see this explicitly, consider the
structured matrix
\begin{equation}
L=\frac{AU\mathbf1^{\mathsf T}+B\mathbf1V^{\mathsf T}}{\sqrt N},
\qquad A^2+B^2=g^2,
\label{eq:supp_open_rank_two}
\end{equation}
with no residual random component and fixed $A,B>0$.
Its nonzero eigenvalues are exactly those of
\begin{equation}
\begin{pmatrix}
AZ_U & B\sqrt N\\
AT_N & BZ_V
\end{pmatrix},
\qquad
\begin{aligned}
Z_U&=N^{-1/2}\sum_iU_i,\\
Z_V&=N^{-1/2}\sum_iV_i,\\
T_N&=N^{-1/2}\sum_iU_iV_i.
\end{aligned}
\label{eq:supp_open_reduced_spectrum}
\end{equation}
The characteristic equation is
\[
(\lambda-AZ_U)(\lambda-BZ_V)=AB\sqrt N\,T_N.
\]
We denote the two roots of this equation by $\lambda_\pm$.
For independent standard Gaussian $U,V$, the variables
$Z_U,Z_V,T_N$ are of order one. The leading balance is
therefore $\lambda_\pm^2\simeq AB\sqrt N\,T_N$, so the
eigenvalues typically scale as $N^{1/4}$, despite zero
ensemble covariance for distinct-edge chain motifs. If instead the local coefficients have
$\langle U_iV_i\rangle=c\ne0$, independently across neurons,
then $\lambda_\pm^2\simeq ABcN$, giving a $\sqrt N$ scale
and introducing additional chain and reciprocal correlations.
Removing the diagonal leaves these leading growing scales
unchanged. Depending on the sign of the leading term in
$\lambda_\pm^2$, either the real or the imaginary parts grow
in magnitude. Growth of the eigenvalue modulus alone therefore
does not imply instability.
These examples motivate treating coexistence separately;
the open-motif closure studied here assumes
$\rho_{\mathrm{conv}}\rho_{\mathrm{div}}=0$.

\section{Stationary spectral and variance identities}
\label{sec:supp_stationary_spectral}

We derive the spectral identities used for cyclic motifs and
the connectome mixtures in the stationary regime. The effective equation is
\begin{equation}
\begin{aligned}
(\partial_t+1)x(t)&=u(t),\\
u(t)&=\eta(t)+\mathcal M_\circ(t),\\
\mathcal M_\circ(t)&=\int_0^\infty ds\,M(s)\phi(t-s).
\end{aligned}
\label{eq:supp_stationary_input}
\end{equation}
Here $\eta$ is centered Gaussian with covariance $Q$, and
$M$ and $Q$ are the self-consistent stationary kernels.

For real stationary processes $a,b$, our convention is
\begin{equation}
\begin{aligned}
C_{ab}(\tau)&=\langle a(t)b(t-\tau)\rangle,\\
S_{ab}(\omega)&=\int_{-\infty}^{\infty}d\tau\,
e^{-i\omega\tau}C_{ab}(\tau),
\end{aligned}
\label{eq:supp_cross_spectrum_convention}
\end{equation}
so $S_{ba}=S_{ab}^*$ and $S_a=S_{aa}$.
For a causal kernel $K$, we similarly write
$\widehat K(\omega)=\int_0^\infty d\tau\,
e^{-i\omega\tau}K(\tau)$.

The bath and memory input are correlated because the output
depends on the bath. To evaluate their cross term, Gaussian
integration by parts gives
\begin{equation}
\begin{aligned}
\langle\phi(t)\eta(t')\rangle
&=\int_{-\infty}^{\infty}ds\,Q(t'-s)
\left\langle\frac{\delta\phi(t)}{\delta\eta(s)}\right\rangle\\
&=\int_{-\infty}^{t}ds\,Q(t'-s)R(t-s).
\end{aligned}
\label{eq:supp_gaussian_output_cross}
\end{equation}
The derivative holds $Q,M$ fixed. Since $\eta$ and $h$ enter additively in the same place, their trajectory
derivatives coincide, and the averaged output derivative is
the response $R$. Using $Q(-\tau)=Q(\tau)$ therefore gives
\begin{equation}
\begin{aligned}
C_{\phi\eta}(\tau)
&=\int_0^\infty ds\,R(s)Q(\tau-s),\\
S_{\phi\eta}(\omega)
&=\widehat R(\omega)S_\eta(\omega).
\end{aligned}
\label{eq:supp_output_bath_spectrum}
\end{equation}

The bath power spectrum $S_\eta=\widehat Q$ is real and
nonnegative. Using $S_{\eta\phi}=S_{\phi\eta}^*$,
filtering the output through $M$ gives
\begin{equation}
\begin{aligned}
S_{\mathcal M_\circ}
&=|\widehat M|^2S_\phi,\\
S_{\eta,\mathcal M_\circ}
&=\widehat M^*S_{\eta\phi}
=(\widehat M\widehat R)^*S_\eta,\\
J_\circ
&\equiv2\operatorname{Re}S_{\eta,\mathcal M_\circ}
=2S_\eta\operatorname{Re}(\widehat M\widehat R).
\end{aligned}
\label{eq:supp_memory_spectral_terms}
\end{equation}
All quantities here are evaluated at the same frequency.
Combining these terms and using the leak filter gives
\begin{equation}
\begin{aligned}
S_x(\omega)
&=\frac{S_u(\omega)}{1+\omega^2}\\
&=\frac{S_\eta+|\widehat M|^2S_\phi
+2S_\eta\operatorname{Re}(\widehat M\widehat R)}
{1+\omega^2}.
\end{aligned}
\label{eq:supp_stationary_spectral_identity}
\end{equation}

For an isolated cyclic motif of order $\alpha$,
$S_\eta=g^2S_\phi$ and
$\widehat M=g^\alpha\rho_{(\alpha,\circ)}
\widehat R^{\alpha-1}$.
Writing $\widehat R=|\widehat R|e^{i\theta}$ and
$\lambda=g|\widehat R|$, substitution gives
\begin{equation}
\begin{aligned}
S_x(\omega)
={}&\frac{g^2S_\phi(\omega)}{1+\omega^2}
\Big[1+2\rho_{(\alpha,\circ)}
\lambda^\alpha\cos(\alpha\theta)\\
&\hspace{29mm}
+\rho_{(\alpha,\circ)}^2\lambda^{2\alpha-2}\Big],
\end{aligned}
\label{eq:supp_cyclic_spectral_identity}
\end{equation}
which establishes Eq.~\eqref{eq:cyclic_spectrum_compact}.
The phase $\alpha\theta$ arises from the product
$\widehat M\widehat R\propto\widehat R^\alpha$.

For the connectome mixtures, the same calculation applies with
\begin{equation}
\begin{aligned}
S_\eta
&=g^2S_\phi
\left[1+2g\rho_\triangle\operatorname{Re}\widehat R\right],\\
\widehat M
&=g^2\rho_{(2,\circ)}\widehat R
+g^3\rho_{(3,\circ)}\widehat R^2.
\end{aligned}
\label{eq:supp_mixed_spectral_kernels}
\end{equation}
At zero frequency, $r=\widehat R(0)$ is real, so
\begin{equation}
\begin{aligned}
J_\circ(0)
=2S_\eta(0)\Big[
g^2\rho_{(2,\circ)}r^2
+g^3\rho_{(3,\circ)}r^3
\Big].
\end{aligned}
\label{eq:supp_mixed_cross_power}
\end{equation}
For $S_\eta(0)>0$, division gives
Eq.~\eqref{eq:bio_cross_power}.

Two further identities connect this spectral decomposition
to the variance and correlation time. Multiplying
Eq.~\eqref{eq:supp_stationary_input} by $x(t)$ and using
stationarity gives
\begin{equation}
\begin{aligned}
0=\frac12\frac{d}{dt}\langle x(t)^2\rangle
={}&-V_x+C_{x\eta}(0)\\
&+\int_0^\infty ds\,M(s)C_{x\phi}(s),
\end{aligned}
\label{eq:supp_stationary_variance_balance}
\end{equation}
where $V_x=C_x(0)$ in the zero-mean state.
This is Eq.~\eqref{eq:Vx_connectome}.
Finally, the autocorrelation $C_x$ is even, and hence
\begin{equation}
S_x(0)=2\int_0^\infty d\tau\,C_x(\tau).
\end{equation}
Since the leak has unit gain at zero frequency,
$S_x(0)=S_u(0)$. For $V_x>0$ and integrable $C_x$,
\begin{equation}
\tau_{\mathrm{int}}^{x}
=\frac{1}{V_x}\int_0^\infty d\tau\,C_x(\tau)
=\frac{S_u(0)}{2V_x},
\label{eq:supp_stationary_integrated_time}
\end{equation}
as stated in Eq.~\eqref{eq:bio_tau_identity}.

\medskip
\noindent

\end{document}